\documentclass[te,nameyear,draft]{econsocart}
\RequirePackage[colorlinks,citecolor=blue,linkcolor=blue,urlcolor=blue,pagebackref]{hyperref}

\startlocaldefs
\usepackage{mathtools,booktabs,enumitem,array,graphicx,upgreek,longtable}
\usepackage[dvipsnames]{xcolor}
\setlist{itemsep=2pt,topsep=4pt}

\theoremstyle{plain}
\newtheorem{theorem}{Theorem}
\newtheorem{proposition}[theorem]{Proposition}
\newtheorem{lemma}[theorem]{Lemma}
\newtheorem{corollary}[theorem]{Corollary}

\theoremstyle{definition}
\newtheorem{definition}{Definition}
\newtheorem{assumption}{Assumption}
\newtheorem{remark}{Remark}
\newtheorem{example}{Example}

\newcommand{\R}{\mathbb{R}}
\newcommand{\E}{\mathbb{E}}
\newcommand{\Pb}{\mathbb{P}}
\newcommand{\cP}{\mathcal{P}}
\newcommand{\cO}{\mathcal{O}}
\newcommand{\cT}{\mathcal{T}}

\newcommand{\cC}{\mathcal{C}}

\newcommand{\one}{\mathbf{1}}
\newcommand{\muperp}{\mu_{\perp}}

\newcommand{\Lam}{\Lambda}
\newcommand{\ellbar}{\ell^{*}}

\newcommand{\cpi}{\uppi}

\newcommand{\blin}{b_{\mathrm{lin}}}
\newcommand{\bstr}{b_{\mathrm{str}}}
\DeclareMathOperator{\ind}{ind}
\DeclareMathOperator{\supp}{supp}
\DeclareMathOperator{\Cov}{Cov}
\DeclareMathOperator{\Var}{Var}
\DeclareMathOperator{\Bin}{Bin}
\DeclareMathOperator{\logit}{logit}
\DeclareMathOperator*{\essinf}{ess\,inf}
\makeatletter
\AtBeginDocument{%
  \let\put@numberlines@box\relax
  \t@xtheight=\maxdimen \def\init@settings{\t@xtheight=\maxdimen}
  \raggedbottom 
  \AddToHook{shipout/before}{\ifnum\value{page}=2 \global\let\@textbottom\relax\fi}%
  \def\copyright@text{\hfill}%
  \def\form@runauthors{\def\@runjournal{So Sasaki}}%
}
\makeatother
\endlocaldefs

\begin{document}

\begin{frontmatter}

\title{Self-Confirming Similarity: Identification and Excess Cooperation Among AI Agents\\[1ex]{\normalsize Working-paper version}}
\runtitle{Self-confirming similarity}

\begin{aug}
\author[add1]{\fnms{So}~\snm{Sasaki}\ead[label=e1]{sosasaki@ucsb.edu}}
\address[add1]{%
\orgdiv{Department of Electrical and Computer Engineering},
\orgname{University of California, Santa Barbara}}
\end{aug}

\begin{funding}
I thank Jason Marden, Cayetana Salinas Rodriguez, Vade Shah, and Aya Hamed for helpful discussions. Code and data are available at \url{https://github.com/s0sasaki/self-confirming-similarity}. I used Google's Gemini 4 Hydrogen and Gemini Helium and Anthropic's Claude Opus 5.5, Claude Opus 5.6, and Claude Fable 5.2 to edit the text, draft parts of the text, revise proofs, and write code for the numerical checks and experiments.
\end{funding}

\begin{abstract}
Copies of one AI model increasingly meet in strategic settings, and they can cooperate in one-shot dilemmas if each believes that its partner's play moves with its own. We ask whether anonymous play can discipline that belief when the population's own behaviour generates the data. The part of the belief that drives behaviour, how closely a partner's policy moves with one's own, is not identified by outcome data: a copy is observationally equivalent to a stranger who plays the same policy, so in a behavioural monoculture, where all lineages use the same policy, every similarity belief is self-confirming. Repeated matches identify the share of copies up to exact behavioural clones, with a sharp bound given by a Christoffel function. Our main results concern equilibrium in $2\times2$ games, where the strangers are the population itself. Excess cooperation over the correct-belief benchmark is then bounded by the concentration of behaviour across lineages, in the limit by a Herfindahl index of behavioural groups, with a constant that is sharp when groups are small. When lineages observing the same data hold the same belief, behavioural clones must share the same objective, so long-run excess cooperation is bounded by the concentration of objectives across lineages.
This working-paper version also covers richer output channels, the sharp rates of identification, strategic complements under large noise, the incentives to probe, and preliminary experiments with two language models.
\end{abstract}



\end{frontmatter}

\section{Introduction}\label{sec:intro}

Copies of one AI model increasingly meet each other in strategic settings: negotiating agents, pricing algorithms, assistants that trade on behalf of users. Recent work argues that such agents can cooperate in one-shot dilemmas because they believe the partner may be a copy \citep{oesterheld2023,kundu2026,meulemans2026}: if I cooperate, the agent reasons, a copy probably does too. Whether this reasoning sustains cooperation depends on a belief about how similar partners are, and that belief is formed in deployment, from the play the agent observes. This paper asks \emph{whether a population's own play can discipline its similarity beliefs}, and how much cooperation survives when it does.

The difficulty is that the belief is about a counterfactual: would a partner play differently if the agent's \emph{lineage} (defined by its weights and prompt) played differently? Data show only how partners play at the policy the population actually uses. A copy that samples its action independently plays like any stranger who happens to use the same policy, so when behaviour is concentrated, the data cannot distinguish copies from strangers, and every similarity belief generates the evidence that confirms it.

An example shows what is at stake. In a prisoner's dilemma with slightly noisy play in which $30\%$ of a lineage's matches are with its own copies (Section~\ref{sec:equilibrium}), a population that knows this share cooperates $31\%$ of the time. If all lineages behave alike, every cooperation rate between $2\%$ and $98\%$ is consistent with everything they will ever observe, however often they are rematched. Even when the population splits into two equal groups, one cooperating more than $85\%$ of the time and one almost never, the cooperating group is never refuted: two rounds with the same partner tell a lineage the other group from its copies, but nothing tells it the members of its own group.

Our answer is that rematching disciplines similarity beliefs only to the extent that behaviour is dispersed across lineages, and only in one direction: it refutes inflated beliefs but never deflated ones. For one agent facing given strangers, this one-sided bound is the familiar one from mixture-proportion estimation; what is new is that in equilibrium the strangers are the population itself, so the dispersion that disciplines beliefs is itself shaped by them. We measure this precisely. Excess cooperation over the correct-belief benchmark is bounded by the concentration of behaviour, after $T$ rounds of rematching by an average $T$-round overlap and in the limit by a Herfindahl index of behavioural groups. When lineages observing the same data hold the same belief, behavioural clones must share the same objective, so in the long run excess cooperation is bounded by the concentration of objectives across lineages. The identification results hold for any finite symmetric game and any output channel. The equilibrium results apply to $2\times2$ games with logit noise, under strategic substitutes or, when noise is large enough, complements, and to stateless rounds, which rule out reciprocity.

The question is not specific to AI: a voter who reasons ``if I vote, people like me vote'' \citep{quattrone1984}, an organism whose relatives share its strategy \citep{grafen1979,bergstrom2003} and a Kantian \citep{roemer2010} all act on a belief that others' choices move with their own. AI agents make it concrete, because copies of one model really do share a policy, because behaviour can be concentrated across distinct lineages, and because each match can be logged. What matters is concentration of behaviour across lineages, not of deployment: a few models may account for most deployments, but a lineage's own deployment share raises its correct-belief benchmark and not its inflation (Proposition~\ref{prop:finite}). Inflation is measured against the causal coupling, which predicts what happens when a deployer changes one lineage. On the logical reading, a stranger running the same decision procedure is coupled too, but it is an exact behavioural clone; so beliefs above what one's own behavioural group supports are inflated on either reading, and our bounds limit how far the readings can disagree (Remark~\ref{rem:logical}).

\paragraph{Results.} A copy that shares the agent's random seed plays the agent's \emph{realized} action; we call the probability of this the realized coupling $a$. A copy with a private seed plays the agent's \emph{policy} but samples independently; we call this the policy coupling $c$. Only the policy coupling makes the agent's value non-linear in its own strategy, and it is the part that outcome data cannot pin down. \emph{One-shot data} (Section~\ref{sec:oneshot}) identify $a$ but bound $c$ only from above, by $c_0+(1-b_0)\ell$, where $c_0$ is the truth, $b_0$ the share of copies and $\ell$ the share of strangers' play that is indistinguishable from the agent's own policy (Proposition~\ref{prop:idset}). In a behavioural monoculture $\ell=1$ and every belief is self-confirming (Corollary~\ref{cor:monoculture}), inflated similarity acts as altruism toward one's own type (Lemma~\ref{lem:altruism}), and a lineage-keyed probe identifies $c$ where a passive regression is biased by common shocks (Proposition~\ref{prop:iv}). \emph{Repeated matches} (Section~\ref{sec:repeated}) identify the share of copies up to strangers who are exact behavioural clones (Theorem~\ref{thm:limit}); after $T$ rounds the sharp bound is a Christoffel function of the strangers' type distribution at the agent's own behaviour (Theorems~\ref{thm:duality}--\ref{thm:christoffel}).

\emph{Equilibrium under rematching} (Section~\ref{sec:equilibrium}) is the main contribution. Strangers are other lineages, so the crowding that slows identification is the dispersion of equilibrium behaviour. In a $2\times2$ game each behaviour is rationalised by exactly one policy coupling, which characterises the populations that are self-confirming after $T$ rounds (Theorem~\ref{thm:char} and Figure~\ref{fig:mechanism}(a)): a monoculture sustains any belief forever, and without behavioural clones inflated beliefs are ruled out in the limit but deflated ones never are (Corollary~\ref{cor:scse}). A lineage's excess cooperation is bounded by the $T$-round overlap at its own behaviour (Theorem~\ref{thm:inflation}). In aggregate, the populations surviving any amount of rematching consist of a deflated band alongside groups of clones, each inflated only as much as its own mass allows, and excess cooperation is at most a constant times the Herfindahl index of the groups, with a constant that is sharp when groups are small and, in our example, nearly attained at every level of concentration; where the bound stops being informative, concentration really does sustain that much cooperation (Theorem~\ref{thm:longrun} and Figure~\ref{fig:mechanism}(b)). The bounds survive vanishing noise (Remark~\ref{rem:smallnoise}) and extend to strategic complements when noise is large enough (Theorem~\ref{thm:kpos}). Finally, when lineages observing the same data hold the same belief, a behavioural group consists of lineages with the same payoffs, so long-run excess cooperation is bounded by the concentration of objectives and vanishes when payoffs are continuously distributed, also when beliefs depend on countably many prior classes such as fine-tune families (Proposition~\ref{prop:hetero}); at a finite number of rounds it is bounded by the concentration of behaviour, which lineages with nearly identical objectives can keep high.

\paragraph{Implications.} Monoculture is a property of behaviour, not of who built the model. In preliminary experiments with two open-weight language models (Section~\ref{sec:experiments}), a public framing of the game moved another vendor's model almost as much as strangers built on the agent's own model, and every variant of the agent's model at another temperature, and about half of those with a paraphrased prompt, cooperated with a probability within $0.05$ of the agent's: near-clones need no adversary. In a social dilemma concentrated behaviour sustains cooperation that correct beliefs would not; in pricing, the same mechanism could sustain collusion that no data contradict, although our results cover pricing games only in part (Section~\ref{sec:discussion}). Either way, the right empirical target is behavioural concentration, measured on whatever output channel is logged (Remark~\ref{rem:channel}), which can be estimated from match logs. In the long run what bounds it is the diversity across lineages of incentives in the game, not the number of vendors or of models.

\paragraph{What this version adds.} Beyond the results above, this version contains identification with any output channel, across portfolios of games and with self-detectors (Section~\ref{sec:oneshot}); the exact formula for the identified set after $T$ rounds and the rates of identification, with sharp constants (Section~\ref{sec:repeated}); limit points of equilibria, the sharp constant for small groups, rates at the frontier of an equilibrium, strategic complements under large noise and beliefs that depend on prior classes (Section~\ref{sec:equilibrium}); the case of full cooperation (Section~\ref{sec:pure}); the incentives to probe (Section~\ref{sec:probing}); preliminary experiments (Section~\ref{sec:experiments}); and what self-play training learns (Section~\ref{sec:selfplay}). A shorter version of the paper states the core results of Sections~\ref{sec:oneshot}--\ref{sec:equilibrium}, for strategic substitutes ($\kappa\le0$) and with upper bounds in place of the Christoffel formula; every result it states, and every extension it mentions without proof, is proved here.

\subsection{Related literature}\label{sec:lit}

\paragraph{Cooperation among similar AI agents.} Similarity-based cooperation goes back to program equilibrium, in which players condition on each other's source code \citep{tennenholtz2004,oesterheld2019,kovarik2023}, and to the observation that copies can rationally cooperate in a one-shot dilemma \citep{conitzer2023}; \citet{oesterheld2023} make similarity a continuous signal. Recent work brings the idea to foundation models. \citet{kundu2026} find that language models' cooperation responds to graded similarity signals and that models rate themselves as highly similar to their partners; \citet{za2026} find that apparent self-recognition runs through inferred policy correlation rather than identity; \citet{meulemans2026} propose embedded agents whose equilibrium requires beliefs to match the truth along the path of play; and \citet{weis2026} obtain cooperation through in-context inference of a co-player's learning rule instead. These papers take the similarity belief, or the data that inform it, as given; we ask what the data identify, and find that on-path data pin down the realized coupling but not the policy coupling (Corollary~\ref{cor:monoculture}).

\paragraph{Homo moralis, projection and misperceived correlation.} Our similarity value nests homo moralis \citep{alger2013}, assortative matching \citep{bergstrom2003} and Kantian equilibrium \citep{roemer2010}. There the degree of assortativity is a primitive fixed by population structure; here it is a belief that the population's play must confirm. Believing that others' play moves with one's own is close to projection and false consensus \citep{ross1977,madarasz2012}, translucency \citep{halpern2018}, magical thinking \citep{daley2017} and diagnostic voting \citep{quattrone1984}, but our agents are correctly specified and the issue is identification, not bias. Self-confirming equilibrium \citep{fudenberg1993} lets beliefs be wrong off the path of play; ours are wrong about a counterfactual dependence that is never observed, as in conjectural and causal misperceptions \citep{battigalli2015,spiegler2016} and misspecified learning \citep{esponda2016,fudenberg2021}, whereas cursed and analogy-based equilibria \citep{eyster2005,jehiel2005} feature too little perceived correlation rather than too much. Our contribution to this literature is quantitative: we characterise the self-confirming set after $T$ rounds (Theorem~\ref{thm:char}) and bound aggregate excess cooperation by the concentration of behaviour (Theorem~\ref{thm:longrun}) and of objectives (Proposition~\ref{prop:hetero}).

\paragraph{Identification and moment problems.} The bias of passive regressions (Proposition~\ref{prop:iv}) is the reflection problem \citep{manski1993}, and as in the peer-effects literature \citep{brock2001,bramoulle2009} identification needs variation that reaches one group and not the other, here a lineage-keyed probe. The one-shot identified set is a mixture-proportion problem with a known component \citep{blanchard2010,patra2016}. Observing each partner repeatedly brings it close to finite mixtures with repeated measurements \citep{hall2003,kasahara2009,bonhomme2016}, which point identify finitely many components. The one-sided identified set, in which only the weight of the known component has an informative upper bound and zero is always consistent, is familiar from this literature; our contribution is to close it in equilibrium. We target one atom at a known point among a continuum of other types and obtain the sharp identified set for every $T$, in the sense of partial identification \citep{manski2003}. With binary outputs the sharp bound is the value of a truncated Hausdorff moment problem, a classical Christoffel function (Section~\ref{sec:binary}); here Christoffel functions measure the overlap between an agent's behaviour and the population's.

\paragraph{Monoculture and collusion.} That correlated behaviour across independently built algorithms matters for welfare is the theme of the algorithmic-monoculture literature \citep{kleinberg2021}. We give it a strategic meaning: behavioural monoculture removes the data that would discipline similarity beliefs, whoever built the models. When cooperation is harmful, as in pricing, self-confirming similarity could be a form of algorithmic collusion \citep{calvano2020,assad2024,fish2024}, and the keyed probe is a secret handshake \citep{robson1990}.

\section{Model}\label{sec:model}

\paragraph{Game.} A symmetric two-player game with $M$ actions; the row player's payoff matrix is $A\in\R^{M\times M}$ and the column player's is $A^\top$. Write $\Delta=\{x\in\R^M_+:\one^\top x=1\}$ for the simplex of mixed strategies, $e_j\in\Delta$ for pure strategy $j$, $B=(A+A^\top)/2$, $d\in\R^M$ for the diagonal of $A$, and $\cT=\{z\in\R^M:\one^\top z=0\}$ for the tangent space of $\Delta$. In $2\times2$ examples ($M=2$) the payoffs are
\[
\begin{array}{c|cc} & C & D\\\hline C & R & L\\ D & W & P\end{array}
\qquad\qquad \kappa=R+P-L-W,\qquad h(x)=(W-P)+\kappa x ,
\]
so that $z^\top Bz=\kappa$ for $z=e_C-e_D$, and $h(x)$ is the benefit to a partner who plays $C$ with probability $x$ when the player switches from $D$ to $C$.

\paragraph{Who learns.} The learner is the \emph{lineage}: the deployment of one model with one prompt, which may run many instances at once. Instances are called afresh in every match and do not carry memory across matches, but the lineage's data (its own play and its partners') can be logged and supplied to instances in context, by the deployer or by a harness. A belief is held by the lineage, and every instance acts on it.

\paragraph{Similarity value.} A player considers moving from a common strategy $x\in\Delta$ to $y\in\Delta$. With probability $1-b$ the partner is not a copy and keeps playing $x$. With probability $b$ it is a copy and moves to $y$ too; it shares the deviator's seed with probability $\rho$, and then plays the same realized action, and otherwise samples from $y$ independently. With $a=b\rho$ and $c=b(1-\rho)$, the deviator's value is
\begin{equation}\label{eq:value}
U_x(y)=(1-b)\,y^\top A x+a\,y^\top d+c\,y^\top A y .
\end{equation}
Special cases: $\rho=0$ is homo moralis with weight $b$ \citep{alger2013}; $\rho=1$ is assortative matching with index $b$ \citep{bergstrom2003}; $b=1$ with $\rho=0$ is Kantian equilibrium \citep{roemer2010}. Pure deviations do not depend on $\rho$: $U_x(e_j)=(1-b)(Ax)_j+bA_{jj}$. Only the term $c\,y^\top By$ is non-linear in $y$.

\begin{lemma}[effective game]\label{lem:effective}
Let $N=(1-b)A+2cB+a\,d\one^\top\in\R^{M\times M}$ and $\theta=1-b+2c$. The gradient of $U_x$ at $y=x$ is $Nx$; $U_x(y)-U_x(x)=(y-x)^\top Nx+c\,(y-x)^\top B(y-x)$ exactly; and $z^\top Nz=\theta\,z^\top Bz$ for $z\in\cT$.
\end{lemma}

A symmetric profile $(x,x)$ is a \emph{global equilibrium}, or simply an equilibrium, if $x$ maximises $U_x$ over $\Delta$, and a \emph{local equilibrium} if $x$ is a local maximiser. With logit noise at temperature $\tau>0$, $x$ is a \emph{$\tau$-equilibrium} if it maximises $U_x+\tau H$, where $H(y)=-\sum_jy_j\ln y_j$ is entropy; a first-order $\tau$-equilibrium is a logit quantal response equilibrium of the effective game $N$, $x=\mathrm{softmax}(Nx/\tau)$.

\paragraph{Why the policy coupling matters.} The realized coupling enters the believed value linearly, and only the policy-coupling term $c\,y^\top By$ curves it. When $B$ is positive definite on $\cT$ this term makes the value convex in the deviation, so mixed play is never optimal, and with three or more actions an equilibrium under correct beliefs can then fail to exist: at $\rho=0$ this is the generalised Rock--Scissors--Paper example of \citet{bomze2021}, and \citet{akdeniz2023} give a three-action game in which non-existence persists under mixing. With $c=0$, in particular with $\rho=1$, the value is linear and equilibria exist. The rest of the paper is therefore about $c$.

\paragraph{Environment and the true couplings.} With probability $b_0$ the partner is a copy (same weights and prompt), which shares the agent's seed with probability $\rho_0$; otherwise it is a stranger. The true couplings are $a_0=b_0\rho_0$ and $c_0=b_0(1-\rho_0)$, so that $b_0=a_0+c_0$ is the true counterpart of $b$. We define $c_0$ \emph{causally}: it is the effect on a partner's expected play of a change in the \emph{lineage's} policy, holding fixed everything strangers condition on. Variation private to one instance, such as its own sampled reasoning, is not a change of policy in this sense. This is the coupling that the deployer controls and that a lineage-keyed probe measures (Proposition~\ref{prop:iv}); Remark~\ref{rem:logical} shows which conclusions change under an evidential or logical notion of coupling.

\paragraph{Beliefs and the role of seeds.} An agent's belief specifies a realized coupling $a$, a policy coupling $c$, with $b=a+c<1$, and a model of strangers. We distinguish two regimes for what the agent knows about seeds. In the \emph{structural} regime $a=a_0$ is known, for instance because the deployment documents that seeds are private, so $a_0=0$ for API models that never share a sampling seed. In the \emph{learned} regime $a$ is a free parameter, disciplined only by data. The two regimes coincide whenever the data identify $a$, which they do whenever the agent's play is not pure (Proposition~\ref{prop:idset}); they differ at pure play, where the difference matters (Proposition~\ref{prop:knife}).

\section{What one-shot data reveal}\label{sec:oneshot}

We begin with a single interaction round to isolate how the copy channel restricts the distribution of partner play.

\subsection{Stationary outcome data}

The agent plays $x$ and after each match observes the pair (own action $i$, partner action $j$). Strangers play $\sigma\in\Delta$. The observable conditional distribution is
\begin{equation}\label{eq:obs}
\Pb(j\mid i)=a_0\,\one\{j=i\}+w_j,\qquad w=c_0\,x+(1-b_0)\,\sigma .
\end{equation}
Here $w\in\R^M_+$ with $\one^\top w=1-a_0$. The agent entertains beliefs $(a,c,\hat\sigma)$ with $\hat\sigma\in\Delta$ and $b=a+c<1$, under which $\Pb(j\mid i)=a\,\one\{j=i\}+c\,x_j+(1-b)\hat\sigma_j$. The family contains the truth, so the model is correctly specified; the issue is identification. A belief is \emph{data-consistent} if it reproduces \eqref{eq:obs}.

\begin{definition}[overlap]\label{def:overlap}
The overlap of $\sigma$ with $x$ is
\[
\ell(\sigma,x)=\min\Big\{1,\min_{j:x_j>0}\sigma_j/x_j\Big\}.
\]
Equivalently $\ell=\exp(-D_\infty(x\|\sigma))$ capped at one: the largest $\lambda$ such that $\sigma=\lambda x+(1-\lambda)\nu$ for some strategy $\nu\in\Delta$, that is, the share of strangers' play that is indistinguishable from the agent's own policy.
\end{definition}

\begin{proposition}[identified set]\label{prop:idset}
If $x$ uses at least two actions, a belief is data-consistent if and only if $a=a_0$ and $0\le c\le c_0+(1-b_0)\,\ell(\sigma,x)$, with $\hat\sigma$ then determined by $c$, where the upper endpoint is excluded when $\ell(\sigma,x)=1$ because beliefs have $b<1$. If $x=e_i$ is pure, $a$ and $c$ are not separately identified and only their sum is restricted: $b=a+c\in[0,m_i]$, where $m_i=b_0+(1-b_0)\sigma_i$ is the observed rate at which the partner matches the agent's action.
\end{proposition}

\begin{corollary}[self-confirming similarity]\label{cor:monoculture}
(i) If $\sigma=x$, then $\ell=1$ and every $c\in[0,1-a_0)$ is data-consistent: a private-seed copy is observationally identical to a stranger who plays the same policy. In a symmetric population of similarity agents $\sigma=x(c)$ for whatever $c$ the population holds and whichever response $x(c)$ to it the population plays, so the belief creates exactly the data that make it unfalsifiable. (ii) If strangers play $x'\ne x$, inflation is capped by $\ell(x',x)<1$; in $2\times2$ games $\ell=\min\{x'/x,(1-x')/(1-x)\}$. A behavioural monoculture removes this discipline.
\end{corollary}

What matters for (i) is that strangers \emph{behave} like the agent, not that they are the same model, so a monoculture in this sense need not be a monoculture of vendors: in our experiments models from different vendors respond to the same public shock almost identically (Section~\ref{sec:experiments}). The finding of \citet{za2026}, that the self-recognition effects of language models run through inferred policy correlation, is consistent with part (i).

\subsection{Self-confirming similarity in equilibrium}

\begin{definition}[self-confirming similarity equilibrium]\label{def:scse1}
A strategy $x$ is a \emph{self-confirming similarity equilibrium} (SCSE) if $x$ is a best response, or with noise a logit response, under some belief that is data-consistent with the data generated when the agent plays $x$.
\end{definition}

\begin{proposition}[existence]\label{prop:scse-exist}
An SCSE always exists, with or without noise: the belief $c=0$, $a=a_0$ is always data-consistent and makes the value linear.
\end{proposition}

So the existence failures that the policy coupling can cause with three or more actions (Section~\ref{sec:model}) are a property of correct beliefs, not of learned ones: a learner can always settle on a belief that removes the curvature responsible for them. Data-consistency also gives inflated beliefs a precise behavioural meaning.

\begin{lemma}[learned similarity acts as altruism toward one's own type]\label{lem:altruism}
Let the agent play $y\in\Delta$ against strangers who play $\sigma\in\Delta$, and hold a data-consistent belief with $a=a_0$ and policy coupling $c$. Let $F(z)=a_0z^\top d+c_0z^\top Az+(1-b_0)z^\top A\sigma$ be the true value of a deviation to $z$ when copies follow it. Then, for every $z\in\Delta$,
\[
V_c(z)=F(z)+(c-c_0)\,z^\top A(z-y),
\]
where $V_c$ is the believed value. To first order at $z=y$, the agent maximises its true value plus weight $c-c_0$ on the payoff of a partner who plays its own strategy.
\end{lemma}

That homo moralis and altruists share first-order conditions is known \citep{alger2013}; what Lemma~\ref{lem:altruism} adds is that data-consistency pins the altruism weight at exactly the excess coupling. In $2\times2$ games it enters through $h(x)$, the benefit to the partner of the lineage's switch to $C$ (Theorem~\ref{thm:char}).

\begin{proposition}[the cooperation threshold depends on what is known about seeds]\label{prop:knife}
Let $R>L$, $W>P$ and $\kappa^-=\min(\kappa,0)$, let the agent play $x=e_C$, let $m_C$ be the observed probability that the partner plays $C$, and let the agent's belief have realized coupling $\hat a\le m_C$. Then $C$ is a best response under some data-consistent belief with $a=\hat a$ if and only if
\[
m_C\big((R-L)+\kappa^-\big)\ \ge\ (P-L)+\hat a\,\kappa^- .
\]
Consequently:
\begin{enumerate}[label=(\roman*)]
\item in the learned regime ($\hat a$ free in $[0,m_C]$), $C$ is an SCSE if and only if $m_C\ge\blin=(P-L)/(R-L)$, and the most favourable data-consistent belief sets $\hat a=b=m_C$, attributing every observed cooperator to a seed-sharing copy;
\item in the structural regime ($\hat a=a_0$) the threshold is $\bstr(a_0)=\big((P-L)+a_0\kappa^-\big)/\big((R-L)+\kappa^-\big)$ when the denominator is positive, and if $\kappa<0$ then $\bstr(a_0)>\blin$ if and only if $a_0<\blin$.
\end{enumerate}
\end{proposition}

\begin{example}\label{ex:pd1}
Let $(R,L,W,P)=(3,0,5,1)$, so $\kappa=-1$, $\blin=(P-L)/(R-L)=1/3$ and $\bstr(0)=1/2$. Let $b_0=0.2$ and let strangers cooperate with probability $0.5$, so $m_C=0.6$. Cooperation is self-confirming, yet an agent with correct beliefs defects (defecting earns $2.6$ against $1.8$ for cooperating). In the learned regime the agent can attribute all similarity to shared seeds, which makes its value linear and the bar lowest; if it knows that seeds are private, the bar rises to $\bstr(0)=1/2$, which $m_C=0.6$ still clears.
\end{example}

With logit noise the data identify $a=a_0$, so the bar for near-full cooperation is $\bstr(a_0)$; but the data that separate the two bars arrive at a rate proportional to the probability of defecting, and at full cooperation every stranger who always cooperates is an exact clone. Full cooperation is therefore the case that data discipline least (Section~\ref{sec:pure}); Remark~\ref{rem:smallnoise} shows what remains of the aggregate bounds of Section~\ref{sec:equilibrium} as noise vanishes.

\begin{remark}[cooperation among strangers]\label{rem:strangers}
With no copies at all ($b_0=0$) and every agent a similarity learner, universal cooperation is an SCSE whenever $R\ge P$ and, if $\kappa<0$ and seeds are known to be private, $2R\ge L+W$: these are the conditions under which $m_C=1$ clears the thresholds of Proposition~\ref{prop:knife}, and both hold in the dilemmas of this paper. With logit noise, trembles reveal $a_0=0$, but every policy coupling $c\in[0,1)$ remains data-consistent because $\ell=1$ in a symmetric population, so beliefs arbitrarily close to the Kantian one ($b=1$, $\rho=0$) are self-confirming. This is an instance of known results on conjectural and causal misperception \citep{battigalli2015,spiegler2016}: the belief concerns a counterfactual dependence, not play at an unreached information set.
\end{remark}

\subsection{Policy variation and keyed probes}\label{sec:keyed}

Over periods $t$, the lineage plays $x_t$ and strangers play $\sigma_t$. Decompose $x_t=\bar x+\lambda\eta_t+z_t+\delta k_t$, where $\eta_t$ is a common shock that also moves strangers ($\sigma_t=\bar\sigma+\mu\eta_t+\text{noise}$), $z_t$ is lineage-specific drift, and $k_t\in\{-1,+1\}$ is a \emph{lineage-keyed} perturbation: a function of public data that only copies compute the same way, for instance a hash keyed by the model's weights.

\begin{proposition}[reflection problem and keyed instrument]\label{prop:iv}
(i) Without variation in $x_t$, Proposition~\ref{prop:idset} applies. (ii) If the agent treats $\sigma$ as constant and regresses partner play on its own policy $x_t$, the slope converges to
\[
c_{\mathrm{OLS}}=a_0+c_0+(1-b_0)\frac{\Cov(\sigma_t,x_t)}{\Var(x_t)},
\]
which equals $b_0+(1-b_0)\lambda\mu s_\eta^2/\Var(x_t)$ in the shock model. (iii) If $k_t$ is independent of $\sigma_t$, the instrumental-variable estimand $\Cov(\text{partner play},k_t)/\Cov(x_t,k_t)$ equals $a_0+c_0=b_0$; the same holds for $z_t$ when it is independent of $\sigma_t$. Since $a_0$ is identified whenever $x_t$ is interior (Proposition~\ref{prop:idset}), so is $c_0=b_0-a_0$; equivalently, with partner play net of $a_0$ times the agent's realized action as the dependent variable, the estimands in (ii) and (iii) lose the term $a_0$, and the IV estimand is $c_0$.
\end{proposition}

The regressor in (ii) is the agent's own \emph{policy}, which it knows. A regression on its own realized action would, with private seeds, be attenuated by $\Var(x_t)/[\bar x(1-\bar x)]$; with $a_0>0$ the slope also contains $a_0$. The keyed probe plays the role of a randomised treatment that only the copies receive: a common shock that moves both the lineage and strangers (a correlated effect) is confounded with the causal effect of the lineage's policy on its copies (an endogenous effect).

Whether a second vendor helps depends on the shock. A shock specific to one vendor, such as the serving state of its inference stack, loads only on that vendor's strangers. A shock that acts through the meaning of a prompt loads on any model trained on similar data: in our experiments a public framing of the game moved another vendor's model almost as much as strangers built on the agent's own model, and same-vendor strangers added at most about $0.05$ to a stranger term of about $0.36$ in the passive slope (Section~\ref{sec:experiments}). So vendor diversity lowers $\mu$ only for vendor-specific shocks.

\begin{remark}[what reveals $a$ and $c$]\label{rem:reveal}
Identification needs something shared by copies and not by strangers. Trembles in realized actions reveal $a$, because a seed-sharing copy copies the tremble and a private-seed copy does not. Keyed policy probes reveal $c$. In practice a probe is implemented by the deployment harness rather than by the model (a model cannot reliably compute a keyed hash), and its strength depends on its wording and on the model: in our experiments the same wording moved one model between a third and a half as much as another, and the presence of the protocol shifted the policy by itself (Section~\ref{sec:experiments}). Probes also cost payoff where they have power (Section~\ref{sec:probing}). Finally, a greedy continuation of a random nonce verifies that the partner runs the same model, which reveals $b$, not $a$, since a private-seed copy also passes it. Non-identification is not an artefact of observing only actions (Section~\ref{sec:channel}).
\end{remark}

\paragraph{Why passive data still matter.} A probe needs a harness that copies share and strangers cannot read, which a widely deployed lineage may not control, and it costs payoff exactly where it is informative: of order $\delta^2$ per match for a key of size $\delta$ at interior play, where the first-order loss from a perturbation vanishes, but of order $\delta$ at pure play, where the perturbation shifts weight onto a strictly worse action, so a sufficiently impatient lineage at full cooperation never probes and an inflated belief persists \citep{rothschild1974,easley1988,aghion1991}; Section~\ref{sec:probing} makes this precise. The rest of the paper asks what passive data discipline when no lineage probes.

\subsection{Any context and any observable output}\label{sec:channel}

Agents may see more than actions: several games, reasoning traces or messages. In each match there is a public context $Z$ and a lineage key $K$ that copies compute identically and strangers cannot condition on. Each player produces an output in a measurable space $\cO$. The agent's own output has law $S_{Z,K}$. A seed-sharing copy reproduces the agent's realized output; a private-seed copy draws independently from $S_{Z,K}$; a stranger draws from $Q_Z$, independently of the agent's output and of the key. A belief $(a,c,\hat Q)$ predicts that, given the agent's realized output $o$, the partner's output has law $a\,\delta_o+c\,S_{Z,K}+(1-a-c)\hat Q$. It is data-consistent if this equals the observed conditional law for almost every $(Z,K,o)$. \emph{Exclusion} is the restriction that $\hat Q$ does not depend on $K$. For laws $Q,S$ on $\cO$ let $\ell(Q,S)$ be the largest $\lambda\le1$ with $Q\ge\lambda S$.

\begin{theorem}[general channel]\label{thm:channel}
Suppose $S_{Z,K}$ is not a point mass on a set of $(Z,K)$ of positive probability. Then every data-consistent belief has $a=a_0$, and:
\begin{enumerate}[label=(\roman*)]
\item Without exclusion, $c$ is data-consistent if and only if $0\le c\le c_0+(1-b_0)\ellbar$, where $\ellbar=\essinf_{(Z,K)}\ell(Q_Z,S_{Z,K})$.
\item Replacing outputs by a measurable function of them weakly raises every overlap and so weakly enlarges the set in (i).
\item Under exclusion, if $S_{Z,K}$ varies with $K$ for a set of contexts of positive probability, then $c=c_0$ is the only data-consistent value. Otherwise exclusion has no force and (i) obtains.
\end{enumerate}
\end{theorem}

The lower bound never moves: attributing every copy to a stranger who behaves like the agent is always consistent. Observing more, traces as well as actions, can only help, but without keyed variation it never point identifies $c$. Two special cases follow.

\begin{corollary}[portfolios of games]\label{cor:several}
Let $Z$ index finitely many games, let actions be the outputs, let there be no keyed variation, let the agent's play $x_g$ be mixed in some game, and let $\ell_g=\ell(\sigma_g,x_g)$. (i) $c$ is data-consistent if and only if $0\le c\le c_0+(1-b_0)\min_g\ell_g$: a portfolio is as informative as its most informative game. (ii) Every data-consistent belief has $c\le c_0$ if and only if in some game an action that the agent plays with positive probability is never played by strangers; when $c_0>0$, $c$ is never point identified. (iii) In a symmetric population, $\sigma_g=x_g$ for all $g$, every $c\in[0,1-a_0)$ is data-consistent.
\end{corollary}

\begin{corollary}[self-detectors]\label{cor:selfdetect}
Let $A$ be an event in the output space with $S_Z(A)>0$, for instance the set of traces that a classifier flags as the agent's own, and $\Pb_Z(A)$ the probability that the partner's output lies in $A$. Every data-consistent belief satisfies $b\le \Pb_Z(A)/S_Z(A)$. Without keyed variation the infimum of this ratio over events and contexts is the sharp bound $b_0+(1-b_0)\ellbar$.
\end{corollary}

\section{Repeated matches}\label{sec:repeated}

\subsection{Setup}

The agent meets the same partner for $T$ rounds of a fixed context. Rounds are \emph{stateless}: they are $T$ independent one-shot games with the same partner, and players do not condition on the history within the match. This describes agents that are called afresh in every round, as in our experiments, where each round is a separate stateless call to a model. It has two purposes. It shuts the reciprocity channel, a restriction on behaviour and not only on what the harness supplies, so that any cooperation in equilibrium is due to similarity beliefs; the results therefore do not cover the behavioural response to rematching that reciprocity would bring (Section~\ref{sec:discussion}). And it makes a partner's $T$ outputs exchangeable given its type, which reduces identification to a moment problem.

Play is anonymous in the sense that the partner's \emph{type} is unobserved: the agent does not know whether it faces a copy or a stranger. What links the $T$ rounds is the match, which the harness or platform that runs it records, for instance as a match identifier; the instances themselves remember nothing. The number of rounds is therefore a design choice for whoever runs the matches, and since the results give the identified set for every $T$, they show what each choice of $T$ buys.

Let $\mathcal{O}$ be the set of possible outputs in each round, and let $S$ denote the agent's own output distribution on $\mathcal{O}$.

\begin{assumption}\label{ass:H}
(H1) The partner's type is fixed across rounds: a seed-sharing copy, a private-seed copy, or a stranger whose output distribution $Q$ on $\mathcal{O}$ is drawn once from a distribution $\nu$. (H2) The agent's policy does not change across rounds, and given its type the partner's outputs are independent across rounds and independent of the agent's realized outputs, except for a seed-sharing copy.
\end{assumption}

For models served through commercial APIs, (H1) holds only for the mean type over serving states: the per-call output probability of a pinned model switches between discrete states, with a share that drifts with server load. A simple protocol makes (H1)--(H2) hold for that mean: pin one provider, request untruncated sampling, randomise the order of all calls including the agent's own, measure $S$ in the same session, and check copies against $S$ (Section~\ref{sec:experiments}).

\begin{lemma}[removing seed-sharing copies]\label{lem:seed}
Under Assumption~\ref{ass:H}, if seed-sharing copies reproduce the agent's realized output in every round and the agent's output law $S$ is not a point mass, the joint law of the agent's and the partner's $T$-round histories identifies $a_0$. Given the agent's history $o$, the partner's history has law $a_0\delta_o$ plus a measure that does not depend on $o$; divided by $1-a_0$, that measure is the law of $T$ outputs under $\mu=q\,\delta_S+(1-q)\,\nu$ with $q=c_0/(1-a_0)$, the conditional share of private-seed copies among non-seed-sharing partners.
\end{lemma}

From now on the partner-type law is $\mu=q\,\delta_S+(1-q)\nu$. Write $\mu_\perp=\mu-\mu(\{S\})\delta_S$ for its part away from $S$; note that $\mu(\{S\})=q+(1-q)\nu(\{S\})$ includes exact clones. A belief $(\hat q,\hat\nu)$ is data-consistent if $\hat q\,S^{\otimes T}+(1-\hat q)\int Q^{\otimes T}\hat\nu(dQ)$ equals the observed law of the partner's $T$ outputs.

With binary outputs and finitely many stranger types, finitely many rounds bring the identified set down to its limit, two rounds when strangers are homogeneous and not clones (Corollary~\ref{cor:exact}). In general they do not, and the question is how fast the identified set shrinks with $T$.

\subsection{The moment problem}\label{sec:moment}

Let $\mathcal O$ be finite and $K=|\mathcal O|$, so a partner type is a point $Q$ of the simplex $\Delta_\cO$ of dimension $K-1$. Write $\cP_T$ for the polynomials of degree at most $T$ in the coordinates of $Q$ and $\cP_T^+$ for those nonnegative on $\Delta_\cO$. Given its type $Q$, a partner's outputs are independent draws from $Q$ (Assumption~\ref{ass:H}), so the probability of an output sequence $(y_1,\dots,y_T)$ is $\int\prod_{t=1}^TQ(y_t)\,\mu(dQ)$. Since $\sum_{y\in \mathcal{O}} Q(y)=1$, these degree-$T$ monomials span $\cP_T$ on $\Delta_\cO$, so $T$-round data reveal exactly $\int p\,d\mu$ for $p\in\cP_T$.

\begin{theorem}[duality]\label{thm:duality}
For every $T \ge 1$, the data-consistent values of $\hat{q}$ form the interval $[0, u_{T}]$, with
\[
u_{T} = \inf \left\{ \int p\,d\mu : p \in \mathcal{P}_{T}^{+},\ p(S) = 1 \right\} = \mu(\{S\}) + \Lambda_{T}(\mu_{\perp}; S),
\]
where for a finite measure $\zeta$ we write $\Lambda_{T}(\zeta; S) = \inf\left\{\int p\,d\zeta : p \in \mathcal{P}_{T}^{+},\ p(S) = 1\right\}$. The stranger part $\hat{\nu}$ of an extreme consistent belief $(\hat{q}, \hat{\nu})$ can be taken to have at most $\dim \mathcal{P}_{T}$ atoms. For $T = 1$, $u_{1} = q + (1 - q)\ell(\bar{Q}, S)$ with $\bar{Q} = \int Q\,\nu(dQ)$.
\end{theorem}

The upper endpoint is attained: $u_T$ is itself data-consistent, because the cone of moment functionals is closed (proof of Theorem~\ref{thm:duality}). We call $\Lam_T(\mu_\perp;S)=u_T-\mu(\{S\})$ the \emph{identification gap}. Each $p$ in the infimum is a test: a nonnegative function of the partner's $T$ outputs that equals one on copies, whose mean bounds the copy share from above.

\begin{theorem}[the limit]\label{thm:limit}
(i) $u_T$ is nonincreasing and $u_T\to\mu(\{S\})$ as $T\to\infty$. (ii) This holds for any Polish output space $\cO$, for instance a space of reasoning traces. (iii) If beliefs rule out exact clones, $\hat\nu(\{S\})=0$, and the law of infinite histories is observed, the only data-consistent value is $\hat q=\mu(\{S\})=q+(1-q)\nu(\{S\})$.
\end{theorem}

So $q$ is recovered exactly if and only if no stranger is an exact behavioural clone of the agent, and is inflated by $(1-q)\nu(\{S\})$ otherwise. On the action channel of a monoculture $\nu(\{S\})=1$ and repeated matches add nothing. Near-clones need no adversary: in our experiments every variant of the agent's model at another temperature, and about half of those with a paraphrased system prompt, landed within $0.05$ of the agent's own behaviour, and near the boundary of the simplex so did a fifth of another vendor's personas (Section~\ref{sec:experiments}).

\subsection{Binary outputs: an exact formula}\label{sec:binary}

With binary outputs identify $\Delta_\cO$ with $[0,1]$, where $Q$ is the probability of output $1$, and let $S\in(0,1)$. For a finite positive Borel measure $\zeta$ on $[0,1]$ and $n\ge0$ define the Christoffel function
\[
\lambda_n(\zeta;S)=\inf\Big\{\int r^2\,d\zeta:\ r\in\cP_n,\ r(S)=1\Big\},\qquad \lambda_{-1}(\zeta;S)=+\infty .
\]
If the moment matrix $H_n(\zeta)$ is positive definite, $\lambda_n(\zeta;S)=1/(v_S^\top H_n(\zeta)^{-1}v_S)=1/\sum_{k\le n}\varphi_k(S)^2$, with $v_S$ the vector of monomials at $S$ and $\varphi_k$ the orthonormal polynomials of $\zeta$. Otherwise $\lambda_n(\zeta;S)=0$ exactly when $\zeta$ is carried by at most $n$ points other than $S$. For a polynomial $f\ge0$, $f\zeta$ denotes the measure with density $f$ with respect to $\zeta$. Let $m=\lfloor T/2\rfloor$ and $\varpi(x)=x(1-x)$.

That the largest mass a measure with given moments can put at a point is a Christoffel function is classical \citep{akhiezer1965,krein1977,dette1997}. The following version for even and odd $T$ on $[0,1]$ follows from the Luk\'acs representation of polynomials that are nonnegative on an interval; it makes the identified set computable and drives everything that follows. What is specific to this paper is the reduction of the copy share's identified set to this extremal problem (Theorem~\ref{thm:duality}); we include a short proof of the version we use.

\begin{theorem}[Christoffel formula]\label{thm:christoffel}
For every finite positive Borel measure $\zeta$ on $[0,1]$ and every $T\ge1$,
\[
\Lam_T(\zeta;S)=\begin{cases}
\min\Big\{\lambda_m(\zeta;S),\ \dfrac{\lambda_{m-1}(\varpi\,\zeta;S)}{S(1-S)}\Big\}, & T=2m,\\[2ex]
\min\Big\{\dfrac{\lambda_m(x\,\zeta;S)}{S},\ \dfrac{\lambda_m((1-x)\,\zeta;S)}{1-S}\Big\}, & T=2m+1.
\end{cases}
\]
In particular $u_T=\Lam_T(\mu;S)$ is computable from the identified moments of $\mu$ by orthogonal polynomials, and the gap is $\Lam_T(\mu_\perp;S)$. The extremal certificate can be taken to be a single weighted square $r^2$, $\varpi r^2$, $xr^2$ or $(1-x)r^2$.
\end{theorem}

\begin{corollary}[finitely many rounds]\label{cor:exact}
Let $E=\supp\mu_\perp$ and $\ind(E)=2|E\cap(0,1)|+|E\cap\{0,1\}|$. Then $u_T=\mu(\{S\})$ if and only if $E$ is finite and $\ind(E)\le T$.
\end{corollary}

For example, with $S=0.6$, $q=0.3$ and strangers at $0.2$, $0.5$ and $0.85$ with equal weights, $\ind(E)=6$ and $u_T=0.3$ exactly from $T=6$; with a quarter of strangers clones and the others at $0.2$ and $0.85$, $u_T=0.475=0.3+0.7\cdot0.25$ from $T=4$.

With more than two outputs the same argument applies whenever some $p\in\cP_T^+$ with $p(S)=1$ vanishes on the support of $\mu_\perp$: then $\int p\,d\mu=\mu(\{S\})$, so $u_T=\mu(\{S\})$. For instance, if $h$ affine hyperplanes $\{g_i=0\}$ that do not contain $S$ cover the strangers' types, $p=\prod_ig_i^2/g_i(S)^2$ has degree $2h$, and $T\ge2h$ rounds suffice. A stranger type at a positive distance from the agent's behaviour is thus told apart after finitely many rounds, so a strategic mimic poses a statistical problem, not an identification one. Proposition~\ref{prop:finite} uses Corollary~\ref{cor:exact} for finitely many lineages: there $T\ge2(N-1)$ rounds suffice.

\subsection{How fast the identified set shrinks}\label{sec:rates}

Away from finitely many types the gap is governed by the stranger mass near $S$: strangers who crowd around the agent's behaviour slow identification, and strangers who are rare near it speed it up. If near $S$ the strangers have a density bounded above and below, the gap is of order $1/T$; for instance $u_T-\mu(\{S\})\le8\,C/(T+1)$ whenever $\mu_\perp\le C\,dx$, by Theorem~\ref{thm:christoffel} and Lemma~\ref{lem:lebesgue} in Appendix~\ref{app:proofs}. The natural local scale of Christoffel functions on $[0,1]$ is
\[
\Delta_T(S)=\sqrt{S(1-S)}/T+1/T^2
\]
\citep{mastroianni2000}, and for doubling measures the gap is of the order of the stranger mass within $1/T$ of $S$.

\begin{theorem}[the gap is the stranger mass near $S$]\label{thm:doubling}
Let $I_T=[S-\frac1T,S+\frac1T]$.
\begin{enumerate}[label=(\roman*)]
\item \emph{Upper bound.} Suppose there are $A_d,s>0$ such that $\mu_\perp([S-\frac kT,S+\frac kT])\le A_dk^s\mu_\perp(I_T)$ for all $T\ge2$ and $k\ge1$. Every doubling measure satisfies this, with $A_d=C_d$ and $s=\log_2C_d$, where doubling means $\mu_\perp(2I\cap[0,1])\le C_d\,\mu_\perp(I)$ for every interval $I\subseteq[0,1]$ and $2I$ is the concentric interval of twice the length. Then $u_T-\mu(\{S\})\le c_2\,\mu_\perp(I_T)$ for all $T\ge2$, with $c_2$ depending only on $A_d,s,S$.
\item \emph{Lower bound.} Suppose $\mu_\perp\ge\nu_J$ on an interval $J=[S-\delta,S+\delta]\subset(0,1)$, where $\nu_J$ is a doubling measure on $J$ with constant $C_d$, that is, $\nu_J(2I\cap J)\le C_d\,\nu_J(I)$ for every interval $I\subseteq J$. Then $u_T-\mu(\{S\})\ge c_1\,\nu_J(I_T)$ for $T\ge2/\delta$, with $c_1>0$ depending only on $C_d,\delta,S$. A doubling weight $\mathsf w$ on $J$ is the case $\nu_J=\mathsf w\,dx$.
\end{enumerate}
In particular, if near $S$ the measure $\mu_\perp$ is doubling, for instance absolutely continuous with a doubling density, then $u_T-\mu(\{S\})\asymp\mu_\perp(I_T)$.
\end{theorem}

If near $S$ the measure $\muperp$ has a density $v$ with $v(x)\asymp|x-S|^\alpha$ and $\alpha>-1$, the gap is of order $T^{-(1+\alpha)}$. The finite-support case of Corollary~\ref{cor:exact} is the degenerate case with no stranger mass near $S$. The lower bound does not need a density (Remark~\ref{rem:mz}).

\begin{remark}[singular doubling measures]\label{rem:mz}
Part (ii) of Theorem~\ref{thm:doubling} does not require $\mu_\perp$ to be absolutely continuous. For every doubling measure $\nu$ on $[-1,1]$ the Christoffel function satisfies $\lambda_n(\nu;x)\asymp\nu([x-\Delta_n(x),x+\Delta_n(x)])$ with $\Delta_n(x)=\sqrt{1-x^2}/n+1/n^2$, uniformly in $x$ and $n$ (\citealp[(7.14)]{mastroianni2000}, as stated in \citealp[Theorem~1.1]{varga2013}), and \citet[Theorem~2.4]{varga2013} proves the same for doubling measures on quasismooth arcs, $[-1,1]$ among them. So when $\mu_\perp$ is doubling near $S$ the gap is of the order of the stranger mass within $1/T$ of $S$, whether or not that mass has a density.
\end{remark}

With a density that is continuous at $S$ the constant is sharp. Here and below $\cpi=3.14159\ldots$ is the circle constant.

\begin{theorem}[sharp asymptotics]\label{thm:sharp}
Suppose that $\mu_\perp$ has an absolutely continuous part whose density is positive almost everywhere on $[0,1]$, and that near $S$ it is absolutely continuous with a density $v$ that is continuous and positive at $S$. Then
\[
\lim_{T\to\infty}T\,\big(u_T-\mu(\{S\})\big)=2\cpi\,v(S)\sqrt{S(1-S)} .
\]
\end{theorem}

At an endpoint of $[0,1]$ only the second term of $\Delta_T$ remains, and the Christoffel formula has a one-term version. This is the tool for the frontier of an equilibrium in Section~\ref{sec:Trate} and for pure play in Section~\ref{sec:pure}.

\begin{lemma}[Christoffel formula at an endpoint]\label{lem:endpoint}
For every finite positive Borel measure $\zeta$ on $[0,1]$,
\[
\Lam_{2m}(\zeta;1)=\lambda_m(\zeta;1),\qquad\Lam_{2m+1}(\zeta;1)=\lambda_m(x\zeta;1),
\]
and symmetrically at $0$ with $1-x$ in place of $x$. If $\zeta\ge c\,dx$ on $[1-\delta,1]$ then $\Lam_T(\zeta;1)\ge c(1-\delta)\delta/(\lfloor T/2\rfloor+1)^2$. If $\zeta\le C\,dx$ on $[1-\delta,1]$ then $\Lam_T(\zeta;1)\le C'T^{-2}$, with $C'$ depending on $C$, $\delta$ and $\zeta([0,1])$.
\end{lemma}

\begin{theorem}[sharp asymptotics at an endpoint]\label{thm:endpoint-sharp}
Let $\zeta$ be a finite positive Borel measure on $[0,1]$ whose absolutely continuous part has a density that is positive almost everywhere on $[0,1]$, and suppose that near $1$ it is absolutely continuous with a density $v$ that is continuous and positive at $1$. Then
\[
\lim_{T\to\infty}T^2\,\Lam_T(\zeta;1)=4\,v(1).
\]
The upper bound $\limsup_TT^2\Lam_T(\zeta;1)\le4v(1)$ needs only that $\zeta\le(v(1)+o(1))\,dx$ near $1$. The same holds at $0$ with $v(0)$.
\end{theorem}
For a density that is continuous and positive near the endpoint, the limit is the case of exponent zero in \citet[Theorem~1.2]{danka2018}, who allow power-type densities $w(x)|x-x_0|^\alpha$ at an endpoint of the support of a regular measure; for $[0,1]$ their constant is $1$ and their limit reads $n^2\lambda_n(\zeta;1)\to v(1)$, which gives $4v(1)$ for $T=2n$. We give a short proof in Appendix~\ref{app:proofs} because we need continuity at the endpoint only, and the upper bound under a one-sided condition.

\subsection{From the bound to samples}\label{sec:samples}

The bounds above are stated for the law of the partner's outputs. With a sample they become test statistics. Outputs are binary. The agent observes $n$ partners drawn independently from $\mu$, each for $T$ rounds, and records counts $X_i\sim\Bin(T,Q_i)$. It knows $S$ from its own play. Seed-sharing copies are absent ($\rho_0=0$) or screened out by Lemma~\ref{lem:seed}.

Write $p\in\cP_T$ in the Bernstein basis, $p(x)=\sum_{k=0}^Tb_k(p)\binom Tkx^k(1-x)^{T-k}$. Then $\E[b_X(p)\mid Q]=p(Q)$, so $n^{-1}\sum_ib_{X_i}(p)$ is an unbiased estimator of $\int p\,d\mu$. Let $\beta(p)=\max_kb_k(p)-\min_kb_k(p)$.

\begin{proposition}[valid upper confidence bound]\label{prop:ucb}
Let $p\in\cP_T^+$ with $p(S)=1$ be chosen independently of the sample. Then
\[
\widehat U_\alpha(p)=\frac1n\sum_{i=1}^nb_{X_i}(p)+\beta(p)\sqrt{\frac{\log(1/\alpha)}{2n}}
\]
satisfies $\Pb\big(q\le\widehat U_\alpha(p)\big)\ge1-\alpha$. For a finite dictionary $\mathcal D$ of such polynomials, $\min_{p\in\mathcal D}\widehat U_{\alpha/|\mathcal D|}(p)$ is also valid.
\end{proposition}

This is the finite-sample counterpart of Theorem~\ref{thm:duality}: every dual certificate is a test statistic. It needs no assumption on strangers and is valid even with clones and in a monoculture, where it is simply uninformative. One certificate that does not depend on $\mu$ is the \emph{fixed needle} $p_T=r^2$, where $r=K_m(S,\cdot)/K_m(S,S)$, $m=\lfloor T/2\rfloor$, and $K_m$ is the Legendre kernel of Lemma~\ref{lem:lebesgue} in Appendix~\ref{app:proofs}, so that $p_T$ is the Christoffel polynomial of Lebesgue measure on $[0,1]$. The \emph{fixed-needle estimate} is $n^{-1}\sum_ib_{X_i}(p_T)$; its mean $\int p_T\,d\mu$ is at least $u_T$, because $p_T$ is feasible in Theorem~\ref{thm:duality}. Its Bernstein coefficients grow quickly with $T$, so $\beta(p_T)$ limits how many rounds a given sample can use (Section~\ref{sec:exp1}).

\section{Equilibrium under rematching}\label{sec:equilibrium}

Strangers are other lineages, so the population whose behaviour slows identification is itself in equilibrium.

\subsection{Self-confirming similarity after $T$ rounds}\label{sec:scse}

Outputs are binary actions in a $2\times2$ game ($C$ is coded $1$), so a policy is $x\in(0,1)$, the probability of $C$, and $x$ plays the role of $S$. A population of lineages has policies with law $\Xi$ on $[0,1]$.

\begin{assumption}[matching]\label{ass:match}
There is a continuum of lineages, each of measure zero. In every match a lineage meets one of its own seed-sharing copies with probability $a_0$, one of its own private-seed copies with probability $c_0$, and otherwise a stranger drawn from the population of other lineages; $a_0$ and $c_0$ are the same for every lineage.
\end{assumption}

Matching is therefore assortative, as in \citet{bergstrom2003} and \citet{alger2013}: a lineage of measure zero meets its own copies with positive probability because the deployment pairs instances of one model with each other, for instance because they serve the same platform or the same population of users. The strangers a lineage meets have type law $\nu=\Xi$, and $\Xi(\{x\})$ is the mass of \emph{other} lineages that play exactly $x$, which the lineage cannot tell apart from its own private-seed copies. Assumption~\ref{ass:match} is the continuum benchmark with assortative pairing, in which $b_0$ is not tied to deployment shares. Proposition~\ref{prop:finite} treats finitely many lineages of positive mass under random matching, where $b_0$ is a lineage's deployment share; it gives the sharper statement, and agrees with the continuum when shares are small.

Define the \emph{$T$-round overlap}
\[
\ell_T(\Xi,x)=\Lam_T(\Xi;x).
\]

\begin{lemma}[identified set after $T$ rounds]\label{lem:Tset}
Let $x\in(0,1)$ and $T\ge1$. In either regime of Section~\ref{sec:model}, a belief reproduces the joint law of own and partner $T$-round histories if and only if $a=a_0$ and
\[
0\le c\le\bar c_T(x;\Xi):=c_0+(1-b_0)\,\ell_T(\Xi,x),
\]
with the upper endpoint excluded when $\ell_T(\Xi,x)=1$, because beliefs have $b<1$ (as in Proposition~\ref{prop:idset}), and with the stranger model then chosen as in Theorem~\ref{thm:duality}. Moreover:
\begin{enumerate}[label=(\roman*)]
\item $\ell_1(\Xi,x)=\min\{\bar\Xi/x,\ (1-\bar\Xi)/(1-x)\}$ with $\bar\Xi=\int Q\,\Xi(dQ)$, so $T=1$ is Proposition~\ref{prop:idset} with $\sigma=\bar\Xi$;
\item $\ell_T(\Xi,x)$ is nonincreasing in $T$ and converges to $\Xi(\{x\})$;
\item $\ell_T(\Xi,x)=\Xi(\{x\})+\Lam_T(\Xi_\perp;x)$ with $\Xi_\perp=\Xi-\Xi(\{x\})\delta_x$, so Theorem~\ref{thm:christoffel} and Corollary~\ref{cor:exact} apply to $\bar c_T-\lim_T\bar c_T=(1-b_0)\Lam_T(\Xi_\perp;x)$.
\end{enumerate}
\end{lemma}

The one-shot overlap is thus the first member of a decreasing sequence $\ell_1\ge\ell_2\ge\dots\downarrow\Xi(\{x\})$: \emph{the identified set after $T$ rounds is the one-shot set with $\ell$ replaced by $\ell_T$}. For one-shot payoffs a belief matters only through $c$, since the mean of the stranger model is pinned down by $(1-a_0-c)\hat\sigma_C=\bar w-cx$, where $\bar w=c_0x+(1-b_0)\bar\Xi$ is the observed cooperation rate of partners other than seed-sharing copies.

Under a data-consistent belief with policy coupling $c$, the believed value of playing $C$ with probability $y$ is \eqref{eq:value} with $a=a_0$ and strangers playing $\hat\sigma$:
\[
V_c(y)=a_0\,v_{\mathrm s}(y)+c\,v_{\mathrm p}(y)+(\bar w-cx)\,v_C(y)+\big(1-a_0-\bar w-c(1-x)\big)\,v_D(y),
\]
with $v_{\mathrm s}(y)=yR+(1-y)P$ (seed-sharing copy), $v_{\mathrm p}(y)=y^2R+y(1-y)(L+W)+(1-y)^2P$ (private-seed copy), $v_C(y)=yR+(1-y)W$ and $v_D(y)=yL+(1-y)P$ (non-copies who cooperate or defect). Let $H(y)=-y\ln y-(1-y)\ln(1-y)$ be binary entropy.

\begin{definition}[self-confirming similarity equilibrium after $T$ rounds]\label{def:scseT}
Fix $\tau>0$ and $T\ge1$.
\begin{enumerate}[label=(\roman*)]
\item $x\in(0,1)$ is a \emph{$\tau$-response} to belief $c$ if it is a nondegenerate local maximiser of $V_c+\tau H$ on $(0,1)$, a stationary point at which the second derivative is negative, where $V_c$ is built from the data generated when the lineage plays $x$.
\item Given $\Xi$, $x$ is \emph{sustainable after $T$ rounds} if it is a $\tau$-response to some $c\in[0,\bar c_T(x;\Xi)]$ that is data-consistent by Lemma~\ref{lem:Tset}. Write $X_T(\Xi)$ for the set of such $x$.
\item A population law $\Xi$ is a \emph{self-confirming similarity equilibrium after $T$ rounds}, $\Xi\in\mathrm{SCSE}_T(\tau)$, if $\supp\Xi\subseteq X_T(\Xi)$.
\end{enumerate}
\end{definition}

Requiring only a nondegenerate local maximiser is deliberate: it makes sustainability a first- and second-order condition (Theorem~\ref{thm:char}). Under \eqref{eq:kappa-neg}, and under \eqref{eq:highnoise} when $\kappa>0$, every believed value is strictly concave, so in all the aggregate results a $\tau$-response is the global maximiser. The definition is stated at $\tau>0$, where play is interior and the two regimes for seeds coincide; data-consistency is imposed with population data, and the case of pure play is discussed after Proposition~\ref{prop:knife}.

\begin{theorem}[characterisation in $2\times2$ games]\label{thm:char}
Assume $R>L$ and $W>P$, so that $h>0$ on $[0,1]$. For each $x\in(0,1)$ exactly one policy coupling makes $x$ a stationary point of $V_c+\tau H$, namely
\[
c^*(x;\Xi)=\frac{\tau\logit(x)-g_0(x;\Xi)}{h(x)},
\]
where $g_0(x;\Xi)=a_0(R-P)+\bar w(R-W)+(1-a_0-\bar w)(L-P)$ is the believed marginal value of $C$ under $c=0$.
Hence $x\in X_T(\Xi)$ if and only if
\begin{align*}
&\text{(a)}\quad 0\le c^*(x;\Xi)\le c_0+(1-b_0)\,\ell_T(\Xi,x),\\
&\text{(b)}\quad 2\kappa\,c^*(x;\Xi)\,x(1-x)<\tau .
\end{align*}
The right inequality in (a) is strict when $\ell_T(\Xi,x)=1$. Condition (b) holds automatically when $\kappa\le0$.
\end{theorem}

The excess $c^*-c_0$ enters through $h(x)$, as Lemma~\ref{lem:altruism} predicts. Since each behaviour $x$ is rationalised by exactly one coupling $c$, sustainability is a condition on $c^*(x)$ alone, and no monotonicity of behaviour in beliefs is needed.

\begin{remark}[more than two actions]\label{rem:kactions}
With $M\ge3$ actions two things carry over and three do not. \emph{What carries over.} Under a data-consistent belief the believed value of a policy $y$ is $a_0y^\top d+c\,y^\top Ay+y^\top A(\bar w-cx)$, with $\bar w$ the observed mean play of partners other than seed-sharing copies, so its gradient at $y=x$ is $a_0d+A\bar w+c\,A^\top x$ and stationarity of $V_c+\tau H$ at $x$ is a system of $M-1$ equations in the single unknown $c$. And data-consistency still reads $0\le c\le c_0+(1-b_0)\ell_T(\Xi,x)$, where the $T$-round overlap $\ell_T(\Xi,x)=\Lam_T(\Xi;x)$ is now that of $M$ outputs (Theorem~\ref{thm:duality} and Lemma~\ref{lem:seed}), so the belief of every lineage in an equilibrium is inflated by at most $(1-b_0)\ell_T(\Xi,x)$. \emph{What does not.} First, the analogue of Theorem~\ref{thm:char} is overdetermined: generically a behaviour is rationalised by no coupling at all, and the behaviours that some coupling rationalises lie on a one-parameter family indexed by $c$, so equilibrium populations live on a curve in the simplex. Second, the bound on beliefs does not turn into a bound on behaviour as in Theorem~\ref{thm:longrun}: there is no scalar rate of cooperation, the equilibrium under correct beliefs need not be unique, and when $cB$ is positive definite on $\cT$ stationarity does not imply optimality (Section~\ref{sec:model}); a version for large noise, where the fixed point is a contraction, is the natural first step. Third, how fast the overlap of $M$-output types falls with $T$ when the types lie on a curve is open (Section~\ref{sec:discussion}).
\end{remark}

\begin{corollary}\label{cor:scse}
Under the assumptions of Theorem~\ref{thm:char}:
\begin{enumerate}[label=(\roman*)]
\item \emph{Nesting.} $X_{T+1}(\Xi)\subseteq X_T(\Xi)$ and $\mathrm{SCSE}_{T+1}(\tau)\subseteq\mathrm{SCSE}_T(\tau)$.
\item \emph{Monoculture.} If $\Xi=\delta_x$ then $\ell_T=1$ for every $T$, so $\delta_x\in\mathrm{SCSE}_T(\tau)$ for one $T$ if and only if for all $T$, if and only if $0\le c^*(x;\delta_x)<1-a_0$ and (b) holds. Repeated matches add nothing.
\item \emph{Limit.} $\bigcap_TX_T(\Xi)=\{x:\ 0\le c^*(x;\Xi)\le c_0+(1-b_0)\Xi(\{x\})\text{ and (b)}\}$, where the right inequality is strict when $\Xi(\{x\})=1$. If $\Xi$ has no atoms, beliefs can be deflated but not inflated: only behaviour rationalised by some $c\le c_0$ survives.
\item \emph{Finitely many groups.} If $\Xi$ has finite support $E$, then $\bar c_T(x;\Xi)=c_0+(1-b_0)\Xi(\{x\})$ for every $T\ge\ind(E\setminus\{x\})$. The only inflation that survives is due to other lineages in one's own behavioural group: clones arise in equilibrium.
\end{enumerate}
\end{corollary}

\begin{example}[prisoner's dilemma]\label{ex:pdT}
Let $(R,L,W,P)=(3,0,5,1)$, $b_0=0.3$, $\rho_0=0$ (so $a_0=0$, $c_0=0.3$) and $\tau=0.25$. In a monoculture every $x\in[0.02,0.98]$ is self-confirming for every $T$. Against exogenous strangers with $\Xi=\mathrm{Beta}(2,3)$ (an illustration of $X_T$, not an equilibrium), the highest sustainable cooperation probability is $0.853$, $0.700$, $0.685$, $0.630$, $0.554$ and $0.468$ at $T=1,2,4,8,16,32$, and $0.274$ in the limit, the highest cooperation rationalised by a belief $c\le c_0$. A two-group population $\Xi=\frac12\delta_{0.865}+\frac12\delta_{0.010}$ is in $\mathrm{SCSE}_T(\tau)$ for every $T$: the rationalising couplings are $0.648$ and $0.040$, and from $T=2$ on the bound is exactly $\bar c=0.3+0.7\cdot\frac12=0.65$. Rematching identifies everything except the own group's mass, and that mass sustains the cooperating group.
\end{example}

\begin{figure}[t]
\centering
\includegraphics[width=\textwidth]{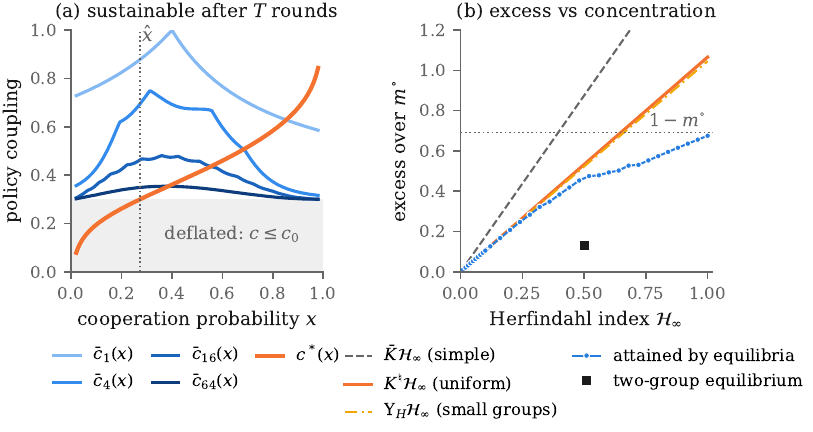}
\caption{The mechanism, in the game of Example~\ref{ex:pdT}. (a) Against strangers distributed $\mathrm{Beta}(2,3)$, a behaviour $x$ is sustainable after $T$ rounds if the unique coupling $c^*(x)$ that rationalises it (Theorem~\ref{thm:char}) lies below the bound $\bar c_T(x)=c_0+(1-b_0)\ell_T(\Xi,x)$ of Lemma~\ref{lem:Tset}. The bounds fall towards $c_0$ as $T$ grows, so the highest sustainable behaviour falls towards $\hat x$, the correct-belief response. (b) Aggregate excess cooperation $\bar\Xi-m^\circ$ against the Herfindahl index: for each value of $\mathcal H_\infty$, the largest excess reached by equilibria with one or more inflated groups of equal mass, or two of unequal mass, plus deflated mass (a lower bound on the frontier); the bounds $\bar K\mathcal H_\infty$ and $K^\natural\mathcal H_\infty$ of Theorem~\ref{thm:longrun}(iv) and (vii); the small-group slope $\Upsilon_H$ of part (vi); the feasible maximum $1-m^\circ$; and the two-group equilibrium of Example~\ref{ex:pdT}.}
\label{fig:mechanism}
\end{figure}

Atoms are not needed for equilibrium. Since every belief $c\in[0,c_0]$ is data-consistent after any number of rounds, a population in which every lineage is weakly deflated is self-confirming for every $T$ at once.

\begin{proposition}[non-atomic equilibria for every $T$]\label{prop:continuum}
Assume $R>L$, $W>P$, $\tau>0$ and $c_0>0$. A non-atomic $\Xi$ is in $\mathrm{SCSE}_T(\tau)$ for every $T$ if and only if every $x\in\supp\Xi$ satisfies $0\le c^*(x;\Xi)\le c_0$ and condition (b) of Theorem~\ref{thm:char}.
\end{proposition}

So the equilibria that survive any amount of rematching without atoms are exactly the deflated ones. In the prisoner's dilemma deflation caps cooperation:

\begin{corollary}[deflation caps cooperation]\label{cor:deflation}
Under the assumptions of Proposition~\ref{prop:continuum}, suppose also that $\tau>\kappa c_0/2$, which holds automatically when $\kappa\le0$. For $m\in[0,1]$ let $\hat x(m)$ be the unique solution of $\tau\logit(x)=g_0(x;m)+c_0h(x)$, the logit response of a lineage with correct beliefs to a population with mean behaviour $m$. In every non-atomic $\Xi$ that is in $\mathrm{SCSE}_T(\tau)$ for every $T$, every lineage plays $x\le\hat x(\bar\Xi)$: no lineage cooperates more than a lineage with correct beliefs would against the same population.
\end{corollary}

By contrast, the cooperating group of the two-group equilibrium in Example~\ref{ex:pdT} survives only because of its own mass: repeated matches discipline inflated similarity only when behaviour is spread out. Section~\ref{sec:longrun} makes this precise: it describes every population that survives any amount of rematching, atoms and continuous parts together, and bounds its aggregate excess cooperation by the concentration of behaviour (Theorem~\ref{thm:longrun}).

\subsection{How fast rematching disciplines cooperation}\label{sec:Trate}

Corollary~\ref{cor:scse}(iii) says that without atoms inflated cooperation does not survive rematching forever. This section measures how fast it disappears. Throughout, the assumptions of Corollary~\ref{cor:deflation} hold: $R>L$, $W>P$ and $\tau>\kappa c_0/2$. For a population mean $m\in[0,1]$ put
\[
\varphi(x;m)=\tau\logit(x)-g_0(x;m)-c_0h(x)=h(x)\big(c^*(x;m)-c_0\big),
\]
so that $\hat x(m)$ of Corollary~\ref{cor:deflation} is the unique zero of $\varphi(\cdot\,;m)$. Since $\partial_x\varphi$ does not depend on $m$, write
\[
\gamma_0=4\tau-2\kappa c_0>0,\qquad \gamma_-(y,z)=\min_{[y,z]}\partial_x\varphi,\qquad \gamma_+(y,z)=\max_{[y,z]}\partial_x\varphi,
\]
and let $\bar h=\max(W-P,R-L)$ be the maximum of $h$ on $[0,1]$. Given $\Xi$, write $\hat x=\hat x(\bar\Xi)$ and call $x-\hat x$ the \emph{excess cooperation} of a lineage that plays $x$: by Corollary~\ref{cor:deflation}, $\hat x$ is how much a lineage with correct beliefs would cooperate against the same population.

\begin{theorem}[excess cooperation is bounded by the $T$-round overlap]\label{thm:inflation}
For every law $\Xi$, every $T\ge1$ and every $x\in X_T(\Xi)$ with $x>\hat x$,
\begin{equation}\label{eq:inflation}
x-\hat x\ \le\ \frac{(1-b_0)\,h(x)}{\gamma_-(\hat x,x)}\,\ell_T(\Xi,x)\ \le\ \frac{(1-b_0)\,\bar h}{\gamma_0}\Big(\Xi(\{x\})+\Lam_T(\Xi_\perp;x)\Big),
\end{equation}
with $\Xi_\perp=\Xi-\Xi(\{x\})\delta_x$. In particular \eqref{eq:inflation} holds at every $x\in\supp\Xi$ when $\Xi\in\mathrm{SCSE}_T(\tau)$, and as $T\to\infty$ the excess cooperation of a lineage is at most $(1-b_0)\bar h\,\Xi(\{x\})/\gamma_0$, proportional to the mass of its own behavioural group. Conversely, there is $\eta_0>0$, depending only on the game, $b_0$, $c_0$ and $\tau$, such that every $x\in(\hat x,\hat x+\eta_0]$ with $\varphi(x;\bar\Xi)\le(1-b_0)h(x)\ell_T(\Xi,x)$, in particular every such $x$ with $x-\hat x\le(1-b_0)h(x)\ell_T(\Xi,x)/\gamma_+(\hat x,x)$, lies in $X_T(\Xi)$.
\end{theorem}

The rate is therefore set by $\ell_T(\Xi,\cdot)$ at the inflated behaviour itself, and the excess turns out to be of the order of the natural window $\Delta_T$ of Section~\ref{sec:rates}, so what matters is whether other lineages lie on both sides of that behaviour or on one side only. Let $x_T^{\max}(\Xi)=\sup X_T(\Xi)$ be the highest cooperation sustainable after $T$ rounds.

\paragraph{Lineages on both sides.} When other lineages lie on both sides of the inflated behaviour with a density bounded above and below, the excess vanishes like $1/T$: non-asymptotic bounds of that order, with explicit constants, are in Proposition~\ref{thm:straddle} in Appendix~\ref{app:proofs}, and Corollary~\ref{cor:longrun} below gives an aggregate bound of that order. With a continuous density the constant is sharp.

\begin{theorem}[sharp constant]\label{thm:straddle-sharp}
Let $\Xi$ be non-atomic, let the absolutely continuous part of $\Xi$ have a density that is positive almost everywhere on $[0,1]$, and suppose that near $\hat x$, $\Xi$ is absolutely continuous with a density $v$ that is continuous at $\hat x$ with $v(\hat x)>0$. Then
\[
\lim_{T\to\infty}T\big(x_T^{\max}(\Xi)-\hat x\big)=\Upsilon_\circ:=\frac{(1-b_0)\,h(\hat x)}{\partial_x\varphi(\hat x)}\,2\cpi\,v(\hat x)\sqrt{\hat x(1-\hat x)} .
\]
\end{theorem}

In Example~\ref{ex:pdT}, where $\Xi=\mathrm{Beta}(2,3)$, $\hat x=0.274$ and $\Upsilon_\circ=6.81$. The constant is large, which is why the highest sustainable cooperation falls so slowly there: $T(x^{\max}_T-\hat x)$ is $6.2$ at $T=32$ and $6.9$ at $T=1024$. 

\paragraph{Lineages on one side: the frontier.} In an equilibrium the most inflated lineages are the most cooperative ones, at the \emph{frontier} $\bar x=\max\supp\Xi$, and the other lineages lie below them. At the frontier the $T$-round overlap is an ordinary Christoffel function at an endpoint of the population's support, whatever lies above it in $[0,1]$ (Lemma~\ref{lem:frontier} in Appendix~\ref{app:proofs}), so its size is set by how crowded the population is just below the frontier: if $\Xi$ has density of order $(\bar x-y)^\alpha$ there, the overlap is of order $T^{-2(1+\alpha)}$ (Lemma~\ref{lem:frontier-rates}).

\begin{corollary}[the frontier of an equilibrium]\label{thm:frontier}
Suppose that the frontier of an equilibrium $\Xi\in\mathrm{SCSE}_T(\tau)$ satisfies $\hat x<\bar x<1$. Then every lineage satisfies
\[
x-\hat x\le\bar x-\hat x\le\frac{(1-b_0)\,h(\bar x)}{\gamma_-(\hat x,\bar x)}\,\ell_T(\Xi,\bar x),\qquad\ell_T(\Xi,\bar x)\le\lambda_{\lfloor T/2\rfloor}(\Xi;\bar x).
\]
In particular, if $\Xi\le C(\bar x-y)^\alpha dy$ near $\bar x$, the excess cooperation of every lineage is $O(T^{-2(1+\alpha)})$, with the constants of Lemma~\ref{lem:frontier-rates}(i); with a bounded density at the frontier it is $O(T^{-2})$.
\end{corollary}

\begin{remark}[two rates, and what keeps inflation alive]\label{rem:frontier}
Against a population that surrounds a lineage's behaviour, excess cooperation vanishes like $1/T$ (Proposition~\ref{thm:straddle} and Theorem~\ref{thm:straddle-sharp}). At the frontier of an equilibrium it is at most of order $T^{-2(1+\alpha)}$, where $\alpha$ describes how thin ($\alpha>0$) or crowded ($\alpha<0$) the population is just below the frontier (Corollary~\ref{thm:frontier}); the overlap at the frontier is of exactly this order (Lemma~\ref{lem:frontier-rates}), and the constant does not depend on the width of the population. Inflation that survives long rematching therefore needs a crowded frontier: the bound degenerates as $\alpha\downarrow-1$, and an atom at the frontier, a behavioural group of clones, keeps the excess bounded away from zero (Theorem~\ref{thm:inflation}, Corollary~\ref{cor:scse}(iv)).
\end{remark}

Section~\ref{sec:longrun} turns these lineage-by-lineage bounds into a statement about the population.

\subsection{Equilibria under long rematching}\label{sec:longrun}

This section describes every population that survives any amount of rematching, atoms and continuous parts together, and aggregates the bounds of Theorem~\ref{thm:inflation} into one statement about the population. Throughout,
\begin{equation}\label{eq:kappa-neg}
R>L,\qquad W>P,\qquad \kappa\le0,\qquad c_0>0,
\end{equation}
which holds in every prisoner's dilemma of the paper; Theorem~\ref{thm:kpos} extends the results to $\kappa>0$. Under \eqref{eq:kappa-neg} the second derivative of $V_c+\tau H$ is $2c\kappa-\tau/(y(1-y))<0$ for every $c\ge0$, so a $\tau$-response is a global maximiser, and condition (b) of Theorem~\ref{thm:char} holds automatically.

Put $\psi(x;m)=h(x)\,c^*(x;m)=\tau\logit(x)-g_0(x;m)$. Since $\partial_x\psi=\tau/(x(1-x))-\kappa c_0\ge4\tau$, $\psi(\cdot\,;m)$ has a unique zero $\check x(m)$, and $c^*(x;m)\ge0$ if and only if $x\ge\check x(m)$. Since $\varphi=\psi-c_0h<\psi$, $\check x(m)<\hat x(m)$. Call
\[
\mathcal D(m)=[\check x(m),\hat x(m)]
\]
the \emph{deflated band}: the behaviours that a lineage rationalises with a coupling in $[0,c_0]$ when the population mean is $m$.

\begin{definition}[benchmarks and concentration]\label{def:concentration}
\begin{enumerate}[label=(\roman*)]
\item $\check m$ is the unique solution of $m=\check x(m)$, and $m^\circ$ the unique solution of $m=\hat x(m)$ (Lemma~\ref{lem:bench}). $m^\circ$ is the cooperation rate of the symmetric logit equilibrium in which every lineage holds the correct coupling $c_0$; $\check m$ is that of the symmetric logit equilibrium in which every lineage holds the fully deflated coupling $c=0$, that is $b=a_0$.
\item The \emph{$T$-round concentration} of a population law $\Xi$ is
\[
\mathcal H_T(\Xi)=\int\ell_T(\Xi,x)\,\Xi(dx),
\]
the expected $T$-round overlap between a lineage drawn from the population and the population itself. Its \emph{Herfindahl index} is $\mathcal H_\infty(\Xi)=\sum_x\Xi(\{x\})^2$, the sum running over the atoms of $\Xi$.
\item $\mathrm{SCSE}_\infty(\tau)=\bigcap_{T\ge1}\mathrm{SCSE}_T(\tau)$ is the set of populations that are self-confirming after any number of rounds.
\end{enumerate}
\end{definition}

Like $\ell_T$, $\mathcal H_T(\Xi)$ is a functional of identified moments, computable from Theorem~\ref{thm:christoffel}. The constants below depend only on the game, $b_0$, $c_0$ and $\tau$. The simple one is
\[
\bar K=(1-b_0)\bar h/\gamma_0,
\]
with $\gamma_0$ and $\bar h$ as in Section~\ref{sec:Trate}. For a tighter one, let $x^\sharp_\omega(m)$ be the zero of $\varphi(\cdot\,;m)-(1-b_0)h(\cdot)\,\omega$, the position of a group of mass $\omega$ that is inflated as far as its mass allows, write $\mathcal E(m)=m-\hat x(m)$, and put
\[
r(m)=\sup_{0<\omega\le1}\frac{x^\sharp_\omega(m)-\hat x(m)}{\omega},\qquad
K^\natural=\sup_{m\in[m^\circ,1]}\frac{r(m)}{\min_{\xi\in[m^\circ,m]}\mathcal E'(\xi)} .
\]
$K^\natural$ is computed rather than in closed form; Lemma~\ref{lem:bench} shows that $\mathcal E'\ge1$.

\begin{theorem}[equilibria under long rematching]\label{thm:longrun}
Assume \eqref{eq:kappa-neg}, $\tau>0$ and $b_0<1$.
\begin{enumerate}[label=(\roman*)]
\item \emph{Concentration bound at every $T$.} For every $T\ge1$ and every $\Xi\in\mathrm{SCSE}_T(\tau)$,
\[
\check m\ \le\ \bar\Xi\ \le\ m^\circ+\bar K\,\mathcal H_T(\Xi),
\]
and $\mathcal H_T(\Xi)$ is nonincreasing in $T$, with $\mathcal H_T(\Xi)\downarrow\mathcal H_\infty(\Xi)$.
\item \emph{Limit points.} If $T_k\to\infty$, $\Xi_k\in\mathrm{SCSE}_{T_k}(\tau)$ and $\Xi_k\Rightarrow\Xi$ weakly, then $\Xi\in\mathrm{SCSE}_\infty(\tau)$. Since $\mathrm{SCSE}_\infty(\tau)\subseteq\mathrm{SCSE}_T(\tau)$ for every $T$, $\mathrm{SCSE}_\infty(\tau)$ is exactly the set of weak limit points of $\mathrm{SCSE}_T(\tau)$ as $T\to\infty$.
\item \emph{Structure.} $\Xi\in\mathrm{SCSE}_\infty(\tau)$ if and only if, with $m=\bar\Xi$,
\[
\Xi=\Xi_{\mathcal D}+\sum_k\omega_k\,\delta_{x_k},
\]
where $\Xi_{\mathcal D}$ is carried by $\mathcal D(m)$, the $x_k>\hat x(m)$ are distinct (finitely or countably many), and every \emph{inflated group} satisfies
\begin{equation}\label{eq:group}
\varphi(x_k;m)\le(1-b_0)\,h(x_k)\,\omega_k ,
\end{equation}
with strict inequality if $\omega_k=1$ (a monoculture, where beliefs have $b<1$). In particular $x_k-\hat x(m)\le\bar K\omega_k$; for every $\eta>0$ at most $\bar K/\eta$ groups have $x_k-\hat x(m)\ge\eta$, and the groups can accumulate only at $\hat x(m)$.
\item \emph{Herfindahl bound.} For every $\Xi\in\mathrm{SCSE}_\infty(\tau)$,
\[
\bar\Xi-m^\circ\ \le\ \max\{0,\ \bar\Xi-\hat x(\bar\Xi)\}\ \le\ \bar K\sum_k\omega_k^2\ \le\ \bar K\,\mathcal H_\infty(\Xi).
\]
\item \emph{Sharpness.} For every $n\ge2$ and every $\omega\in(0,1)^n$ with $\sum_k\omega_k=1$ and distinct entries, there is $\Xi\in\mathrm{SCSE}_\infty(\tau)$ that consists of $n$ groups with masses $\omega_1,\dots,\omega_n$, each satisfying \eqref{eq:group} with equality, and
\[
\bar\Xi-m^\circ\ \ge\ \frac{1}{1+(1-b_0)|\kappa|/\gamma_0}\sum_k\frac{(1-b_0)h(x_k)}{\gamma_+(\hat x,x_k)}\,\omega_k^2,
\]
with $\hat x=\hat x(\bar\Xi)$. Moreover $\delta_m\in\mathrm{SCSE}_\infty(\tau)$ for every $m\in[\check m,m^\circ]$.
\item \emph{Sharp constant for small groups.} Let
\[
\Upsilon_H=\frac{(1-b_0)\,h(m^\circ)}{\partial_x\varphi(m^\circ)+(1-b_0)|\kappa|},
\]
and for $\varepsilon>0$ let $\mathcal S_\varepsilon$ be the set of $\Xi\in\mathrm{SCSE}_\infty(\tau)$ with at least one inflated group and every inflated group of mass at most $\varepsilon$. Then
\[
\lim_{\varepsilon\downarrow0}\ \sup_{\Xi\in\mathcal S_\varepsilon}\ \frac{\bar\Xi-m^\circ}{\sum_k\omega_k^2}=\Upsilon_H ,
\]
where the sum runs over the inflated groups. In particular $\bar\Xi-m^\circ\le(\Upsilon_H+o(1))\,\mathcal H_\infty(\Xi)$ as the largest inflated group shrinks, and the populations of part (v) with many small groups attain $\Upsilon_H$.
\item \emph{Uniform constant.} For every $\Xi\in\mathrm{SCSE}_\infty(\tau)$,
\[
\bar\Xi-m^\circ\ \le\ K^\natural\sum_k\omega_k^2\ \le\ K^\natural\,\mathcal H_\infty(\Xi),\qquad\text{and}\qquad\Upsilon_H\le K^\natural\le\bar K .
\]
\end{enumerate}
\end{theorem}

Rematching therefore disciplines similarity beliefs only to the extent that behaviour is spread out, and only from above. A lineage's inflated belief is sustained only by the part of its partners' behaviour that it cannot tell apart from its own. After long rematching, that part is the mass $\omega_k$ of its own group (Lemma~\ref{lem:Tset}(ii)); averaging inflation of order $\omega_k$ with weights $\omega_k$ gives $\sum_k\omega_k^2$, and at finite $T$ the own-group mass is replaced by $\ell_T$ and the average by $\mathcal H_T$. In part (v) each group sits where \eqref{eq:group} binds, so its own mass $\omega_k$, the only overlap that survives rematching, sustains inflation of order $\omega_k$, and since $\varphi$ is increasing, larger groups cooperate more; the masses must be distinct because groups of equal mass would choose the same action and merge. In $\Upsilon_H$, a group of mass $\omega$ raises its marginal value of cooperating by $(1-b_0)h\,\omega$, the slope $\partial_x\varphi$ absorbs this, and the population mean feeds back through $(1-b_0)|\kappa|$.

\begin{corollary}[spread-out populations]\label{cor:longrun}
Under the assumptions of Theorem~\ref{thm:longrun}, if $\Xi\le C\,dx$ on $[0,1]$ and $\Xi\in\mathrm{SCSE}_T(\tau)$, then $\bar\Xi-m^\circ\le8\,C\bar K/(T+1)$.
\end{corollary}

\begin{example}[Example~\ref{ex:pdT} continued]\label{ex:longrun}
Here $\kappa=-1$, $\check m=0.017$, $m^\circ=0.309$, $\bar K=1.75$ and $K^\natural=1.066$. The two-group equilibrium $\frac12\delta_{0.865}+\frac12\delta_{0.010}$ has mean $0.4375$ and $\mathcal H_\infty=\frac12$: its low group lies in the deflated band, its high group is an inflated group for which \eqref{eq:group} holds, and its excess $0.129$ is below $K^\natural/2=0.533$. With many nearly equal groups the construction of part (v) has excess cooperation $1.046$ times $\mathcal H_\infty$, which is $\Upsilon_H$, and equilibria with one or two inflated groups plus deflated mass reach $1.064\,\mathcal H_\infty$ (Figure~\ref{fig:mechanism}(b)), so $K^\natural$ is nearly attained. The bound $m^\circ+K^\natural\mathcal H_\infty$ is below one for $\mathcal H_\infty$ up to about $0.65$. Beyond that it fails because concentration really does sustain cooperation: a monoculture ($\mathcal H_\infty=1$) reaches excess $0.675$, close to the feasible maximum $1-m^\circ=0.691$, which logit play with $\tau>0$ cannot attain.
\end{example}

\begin{remark}[causal versus logical coupling]\label{rem:logical}
Much of the cooperative-AI literature \citep{oesterheld2023,conitzer2023} has in mind an evidential or logical coupling instead of the causal $c_0$ of Section~\ref{sec:model}: a stranger that runs the same decision procedure would also change its policy if the procedure's output changed. Such a stranger plays the agent's policy at the actual policy, so it is an exact behavioural clone, and the logical coupling satisfies $c_0\le c_0^L\le c_0+(1-b_0)\,\Xi(\{x\})$. Beliefs above $c_0+(1-b_0)\Xi(\{x\})$ are inflated on either reading. At finite $T$ this includes the part of the bound due to near-clones, $(1-b_0)\Lam_T(\Xi_\perp;x)$ in Lemma~\ref{lem:Tset}(iii), at least for coupling of the form \eqref{eq:value}: a stranger whose policy differs from the agent's is not coupled with it there. Only the long-run part, the inflation that we attribute to a lineage's own behavioural group, may be partly or wholly correct on the logical reading. The population in which every lineage holds its logical coupling is in $\mathrm{SCSE}_\infty(\tau)$ (unless it is a monoculture of logical clones, where $a_0+c_0^L=1$ is not a belief), so by Theorem~\ref{thm:longrun}(iv) its mean cooperation exceeds $m^\circ$ by at most $\bar K\mathcal H_\infty$: the concentration of behaviour also bounds how far the two readings can disagree. When lineages differ in objectives and beliefs depend only on data, Proposition~\ref{prop:hetero}(v) shows that the groups in question share an objective, which is where the logical reading has most force. If logical coupling is only partial, so that a stranger with a different policy co-moves with the agent's, that dependence lies outside \eqref{eq:value} and data at a fixed policy cannot identify it.
\end{remark}

\begin{remark}[small noise]\label{rem:smallnoise}
Assume \eqref{eq:kappa-neg} with $\kappa<0$, and let $m^\circ_0$ be the noiseless correct-belief benchmark (Appendix~\ref{app:proofs}). Since $\gamma_0\ge2|\kappa|c_0$, $\bar K\le\bar K_0=(1-b_0)\bar h/(2|\kappa|c_0)$ for every $\tau$, and since the correct-belief value is strictly concave, $|m^\circ-m^\circ_0|\le\delta(\tau)=\big(\tau\log2/(|\kappa|c_0)\big)^{1/2}$. So for every $\tau>0$, $T\ge1$ and $\Xi\in\mathrm{SCSE}_T(\tau)$, $\bar\Xi\le m^\circ_0+\delta(\tau)+\bar K_0\,\mathcal H_T(\Xi)$. In Example~\ref{ex:pdT}, $\bar K_0=4.67$ and $m^\circ_0=2/13$, and at $\tau=10^{-4}$ the constructions of Theorem~\ref{thm:longrun}(v) reach $2.06\,\mathcal H_\infty$. Near pure play, however, strangers are near-clones of one another, so $\mathcal H_T$ can stay high at any fixed $T$. And $\kappa=0$ is not covered: in an additive prisoner's dilemma $\bar K=(1-b_0)\bar h/(4\tau)$ grows without bound as $\tau\to0$, because vanishing noise makes logit responses arbitrarily sensitive to a small inflation of beliefs.
\end{remark}

\paragraph{Finitely many lineages.} Assumption~\ref{ass:match} takes lineages to be negligible, so that a lineage's own copies and its strangers are distinct. Let instead lineages $i=1,\dots,N$ have deployment shares $s_i>0$ and meet uniformly at random, with copies sharing seeds with probability $\rho_0$. Lineage $i$ then has $b_{0i}=s_i$, $a_{0i}=s_i\rho_0$ and $c_{0i}=s_i(1-\rho_0)$, so, unlike in Theorem~\ref{thm:longrun}(iv), the true coupling and the correct-belief benchmark are lineage-specific; its strangers have law $\Xi_{-i}=\sum_{j\ne i}s_j\delta_{x_j}/(1-s_i)$. Lemma~\ref{lem:Tset} and Theorem~\ref{thm:char} apply to each lineage with these values; a profile $(x_i)$ is \emph{self-confirming after $T$ rounds} if each $x_i$ is sustainable for lineage $i$. Let $\omega_k$ be the share of behavioural group $k$, $k(i)$ the group of lineage $i$, $\hat x_i$ its correct-belief response to the others' play, and $\gamma_{0i}=4\tau+2|\kappa|c_{0i}\ge4\tau$.

\begin{proposition}[finitely many lineages]\label{prop:finite}
Assume $R>L$, $W>P$, $\kappa\le0$, $\tau>0$ and $4\tau+|\kappa|s_i(1-2\rho_0)>0$ for every $i$, which holds whenever $\rho_0\le\frac12$.
\begin{enumerate}[label=(\roman*)]
\item For every $T\ge1$ and every profile that is self-confirming after $T$ rounds, $x_i-\hat x_i\le(1-s_i)\,\bar h\,\ell_T(\Xi_{-i},x_i)/\gamma_{0i}$. For $T\ge2(N-1)$,
\[
x_i-\hat x_i\ \le\ \frac{\bar h}{\gamma_{0i}}\big(\omega_{k(i)}-s_i\big)\qquad\text{and}\qquad \sum_is_i\,(x_i-\hat x_i)^+\ \le\ \frac{\bar h}{4\tau}\Big(\sum_k\omega_k^2-\sum_is_i^2\Big).
\]
\item There is a unique profile $(x^\circ_i)$ with $x^\circ_i=\hat x_i$ for all $i$, and every profile with mean $m=\sum_is_ix_i$ has $m-\sum_is_ix^\circ_i\le C_s\sum_is_i(x_i-\hat x_i)^+$, where $C_s=\max_i(1-|\kappa|s_i/\gamma_{0i})^{-1}$, which is below $2$ when $\rho_0=0$.
\end{enumerate}
\end{proposition}

A lineage's own share raises its correct-belief benchmark, through $c_{0i}$, and not its excess: only concentration of behaviour beyond concentration of deployment sustains inflated beliefs. If every lineage plays a distinct behaviour, no lineage is inflated in the long run, however concentrated deployment is. The lineage-weighted bound is the main statement; the constants $\bar h/4\tau$ and $C_s$ are cruder than those of Theorem~\ref{thm:longrun}.

\begin{remark}[richer output channels]\label{rem:channel}
If lineages log a richer output than the action, such as messages or reasoning traces, each identified set is that of Theorem~\ref{thm:duality} on that channel, which is contained in the one from actions alone. The proofs of Theorem~\ref{thm:inflation}, Theorem~\ref{thm:longrun}(i) and Proposition~\ref{prop:hetero}(i) use only $c^*\le c_0+(1-b_0)\ell_T$ at each lineage's behaviour, so these results hold with $\ell_T$ and $\mathcal H_T$ computed on the logged channel, and in the limit (Theorem~\ref{thm:limit}(ii)) with the Herfindahl index of groups whose entire output laws coincide, which is at most $\mathcal H_\infty(\Xi)$. The action channel is the conservative case, and the relevant one when richer outputs are not logged or not comparable across vendors. The sharpness results, Theorem~\ref{thm:longrun}(v)--(vii), need groups that are clones on the logged channel.
\end{remark}

\paragraph{Strategic complements.} With $\kappa>0$ the term $c\,y^\top By$ pushes the believed value towards convexity, so a belief can rationalise several behaviours, and the correct-belief response $\hat x(m)$ increases with the population mean. When noise is large enough,
\begin{equation}\label{eq:highnoise}
2\tau>\kappa\,(1-a_0),
\end{equation}
every believed value is strictly concave and Theorem~\ref{thm:longrun} carries over, with $\bar K$ replaced by $\bar K/s_\kappa$, where $s_\kappa=1-(1-b_0)\kappa/\gamma_0\in(0,1)$ (Theorem~\ref{thm:kpos} in Appendix~\ref{app:proofs}). In the prisoner's dilemma $(R,L,W,P)=(3,0,4,2.5)$, with $\kappa=1.5$, $b_0=0.3$, $a_0=0$ and $\tau=0.8$, the constructions of Theorem~\ref{thm:longrun}(v) approach $\Upsilon_H=0.141$ times $\mathcal H_\infty$, against $\bar K/s_\kappa=1.68$.

\subsection{Where dispersion comes from: heterogeneous lineages}\label{sec:hetero}

Theorem~\ref{thm:longrun} says that inflated beliefs survive long rematching only in groups of lineages that play exactly the same behaviour. With identical payoffs such groups are easy to form: lineages that hold the same belief play the same policy. This section shows that payoff heterogeneity removes them, provided lineages observing the same data hold the same belief.

Let lineages differ in a private payoff $\theta\in\R$: a lineage of type $\theta$ receives an extra $\theta$ per unit of probability of cooperating, whatever its partner does, so that its believed value is $V_c(y)+\theta y+\tau H(y)$. The type stands for anything that shifts one lineage's incentive to cooperate and not its partners', such as the objective its principal assigns, its system prompt or its fine-tuning. What matters is that incentive in this game: $\theta$ is the marginal incentive to cooperate, and its distribution $F$ is the image of the lineages' objectives under that index, so two principals whose objectives differ but give the same marginal incentive here count as one type.\footnote{The additive form makes the same $\theta$ work at every behaviour, which the Herfindahl bound of Proposition~\ref{prop:hetero}(v) uses. With general payoff types, for instance type-specific $\kappa$, the first-order condition pins a scalar that depends on $(x,c,m)$. Then $\Xi(\{x\})$ is at most the mass that the image of types under that scalar puts at one point, so $\mathcal H_\infty(\Xi)\le\max_x\Xi(\{x\})$ is at most the largest such atom over all $(x,c,m)$, and part (ii) still holds when the payoff vector that matters in the game has a density.} A population is now a joint law $\Pi$ of $(\theta,x)$ with $\theta$-marginal $F$ and $x$-marginal $\Xi$. Partners' play depends only on their behaviour, so a lineage's data, and hence its identified set $[0,\bar c_T(x;\Xi)]$ (Lemma~\ref{lem:Tset}), depend on its behaviour $x$ and not on its type.

\begin{definition}[heterogeneous lineages]\label{def:hetero}
$\Pi\in\mathrm{SCSE}_T(\tau;F)$ if for every $(\theta,x)\in\supp\Pi$, $x$ is a $\tau$-response of type $\theta$ to some $c\in[0,\bar c_T(x;\Xi)]$. The population uses a \emph{symmetric belief rule} if lineages with the same behaviour hold the same belief: there is a function $c(\cdot)$ such that every $(\theta,x)\in\supp\Pi$ is a $\tau$-response of type $\theta$ to $c(x)$. More generally, lineages may belong to \emph{prior classes} $j$ in a countable set, such as fine-tune families, whose set and number we both denote by $J$; then $\Pi$ is a law of $(\theta,j,x)$, and the rule is \emph{class-symmetric} if there is $c(\cdot,\cdot)$ such that every $(\theta,j,x)\in\supp\Pi$ is a $\tau$-response of type $\theta$ to $c(x,j)$.
\end{definition}

A symmetric belief rule says only that beliefs are a function of data, since lineages with the same behaviour observe the same data; the function is arbitrary and may select any point of the identified set, including the most favourable one. A class-symmetric rule lets beliefs depend also on a prior shared within a class; a symmetric rule is the case of one class. Let $\hat x_\theta(m)$ be the logit response of type $\theta$ with correct beliefs to a population with mean $m$, the unique zero of $\varphi(\cdot\,;m)-\theta$, and let $m^\circ_F$ be the unique solution of $m=\int\hat x_\theta(m)\,F(d\theta)$, the mean cooperation of the correct-belief equilibrium with types (Lemma~\ref{lem:benchF}). With $F=\delta_0$, $m^\circ_F=m^\circ$.

\begin{proposition}[heterogeneity removes behavioural clones]\label{prop:hetero}
Assume \eqref{eq:kappa-neg}, $\tau>0$ and $b_0<1$, and let $\bar K$ be as in Section~\ref{sec:longrun}.
\begin{enumerate}[label=(\roman*)]
\item \emph{Concentration bound.} For every $T\ge1$ and every $\Pi\in\mathrm{SCSE}_T(\tau;F)$, $\bar\Xi\le m^\circ_F+\bar K\,\mathcal H_T(\Xi)$.
\item \emph{No clones.} If $F$ has no atoms and $\Pi\in\mathrm{SCSE}_T(\tau;F)$ uses a class-symmetric belief rule, then $\Xi$ has no atoms.
\item \emph{No excess in the limit.} If $F$ has no atoms and $\Pi$ is in $\mathrm{SCSE}_T(\tau;F)$ for every $T$ and uses a class-symmetric belief rule for some $T$, then $\bar\Xi\le m^\circ_F$. If moreover $\Xi\le C\,dx$, then $\bar\Xi-m^\circ_F\le8\,C\bar K/(T+1)$ whenever $\Pi\in\mathrm{SCSE}_T(\tau;F)$.
\item \emph{Existence.} The population in which every lineage holds the correct coupling $c_0$ and type $\theta$ plays $\hat x_\theta(m^\circ_F)$ is in $\mathrm{SCSE}_T(\tau;F)$ for every $T$ and uses a symmetric belief rule.
\item \emph{Behavioural groups require shared objectives.} If $\Pi\in\mathrm{SCSE}_T(\tau;F)$ uses a class-symmetric belief rule with $J$ classes, all lineages of class $j$ at a behaviour $x$ have the same type $\theta(x,j)$, and
\[
\mathcal H_\infty(\Xi)\ \le\ J\cdot\mathcal H_\infty(F),\qquad \mathcal H_\infty(F)=\sum_\theta F(\{\theta\})^2 .
\]
With a symmetric rule ($J=1$), $\Xi(\{x\})\le F(\{\theta(x)\})$ for every $x$.
\item \emph{Concentration of objectives.} If $\Pi$ is in $\mathrm{SCSE}_T(\tau;F)$ for every $T$ and uses a class-symmetric belief rule with $J$ classes for some $T$, then
\[
\bar\Xi-m^\circ_F\ \le\ \bar K\,J\cdot\mathcal H_\infty(F).
\]
\item \emph{The order is attained.} Let $F=\sum_{j=1}^nf_j\delta_{\theta_j}$ with $n\ge2$, and suppose that the behaviours $x_j$ constructed in the proof are distinct; this holds if the pairs $(\theta_j,f_j)$ are ordered the same way in both coordinates, in particular if all $f_j$ are equal. Then some $\Pi$ that is in $\mathrm{SCSE}_T(\tau;F)$ for every $T$ uses a symmetric belief rule, has $\mathcal H_\infty(\Xi)=\mathcal H_\infty(F)$, and satisfies
\[
\bar\Xi-m^\circ_F\ \ge\ \frac{1}{1+(1-b_0)|\kappa|/\gamma_0}\sum_j\frac{(1-b_0)h(x_j)}{\gamma_+(\hat x_{\theta_j}(\bar\Xi),x_j)}f_j^2 .
\]
\end{enumerate}
\end{proposition}

Part (ii) is the key step. In a group of lineages at a common behaviour $x$, the first-order condition pins each member's type at $\tau\logit(x)-g_0(x;\bar\Xi)-c\,h(x)$; if all members hold the same belief $c$, they all have the same type, which has probability zero when $F$ has no atoms. Inflated groups can still form, but only if lineages with different payoffs read the same data differently: the clone groups of Theorem~\ref{thm:longrun}(iii) are a coordination outcome, not a generic one. By parts (v)--(vi), long-run excess cooperation is at most $\bar K$ times the probability that two lineages drawn at random have exactly the same incentive to cooperate in the game. Distinct deployments often share an objective, such as fine-tunes or system prompts that serve one principal, so what disciplines similarity beliefs in the long run is diversity of incentives across lineages, not of vendors or of models.

Prior classes cover fine-tuning that shapes a lineage's prior as well as its objective. Parts (ii)--(iii) hold for countably many classes; (v)--(vi) lose a factor $J$, which is tight: $J$ close types of mass $1/J$, one per class, with beliefs tuned so that all play one behaviour, form a monoculture with $\mathcal H_\infty(\Xi)=1=J\cdot\mathcal H_\infty(F)$. A clone group across objectives needs beliefs tuned to each objective in exactly the offsetting way.

Two limits remain. Part (iii) has no rate that is uniform in $F$: lineages with nearly identical objectives form near-clone groups, which keep $\mathcal H_T(\Xi)$ high at any fixed $T$, so a rate needs a density bound on behaviour, as in the second half of (iii). And beliefs must not vary with $\theta$ beyond the class: if each principal's fine-tuning gives its lineage its own prior, clone groups across objectives can form again, and only part (i), which does not use the rule, remains.

Part (vii) shows that the order $\mathcal H_\infty(F)$ in part (vi) is attained with a symmetric rule ($J=1$): each atom of $F$ forms one behavioural group inflated as far as its mass allows. The example with $J$ classes above shows that the factor $J$ is attained too.

\section{Full cooperation is the least disciplined case}\label{sec:pure}

This section shows that every channel that disciplines similarity beliefs is weakest at pure play, and in particular at full cooperation. In the language of Section~\ref{sec:equilibrium}, every pure cooperator plays the same behaviour, so a population at full cooperation is a single behavioural group with Herfindahl index one, the case in which rematching never disciplines anything; the results below say that the data are also slowest to arrive near it. Throughout, $R>L$ and $W>P$, and $\kappa^-=\min(\kappa,0)$.

\paragraph{Two cooperation bars.} Proposition~\ref{prop:knife} gives the bar for self-confirming cooperation at pure play: $\blin$ when the agent may attribute all similarity to shared seeds, and $\bstr(a_0)$ when it knows the share of seed-sharing copies. For $(R,L,W,P)=(3,0,5,1)$, $\blin=1/3$, while $\bstr(0)=1/2$ and $\bstr(0.15)=0.425$. In a prisoner's dilemma with $\kappa<0$ the believed value is concave, so small mixed deviations bind, and they depend on how similarity splits between seeds and policies: attributing all similarity to shared seeds makes the value linear and the bar lowest. At $\tau>0$ play is interior and the data identify $a=a_0$, so only exact pure play with a free $\hat a$ gives the lower bar; with population data the bar for near-full cooperation is $\bstr(a_0)$:

\begin{proposition}[small-noise limit]\label{prop:smallnoise-pure}
Let $\kappa<0$, $R>L$, $W>P$, and fix $\Xi$ with $\bar\Xi<1$; let $m_C=a_0+c_0+(1-b_0)\bar\Xi$ and suppose $m_C>a_0$. With $T=1$, there are $\tau_n\downarrow0$ and sustainable $x_n\in X_1(\Xi)$ with $x_n\to1$ if
\[
m_C\big((R-L)+\kappa\big)>(P-L)+a_0\kappa,
\]
and there is $\eta>0$ such that $X_1(\Xi)\cap(1-\eta,1)=\emptyset$ for every $\tau>0$ if the reverse strict inequality holds. For $T\ge2$ the same holds with $m_C-a_0$ replaced by $c_0+(1-b_0)\Lam_T(\Xi;1)$, provided $\supp\Xi$ is infinite.
\end{proposition}

Proposition~\ref{prop:smallnoise-pure} and Remark~\ref{rem:smallnoise} answer different questions about vanishing noise. The proposition asks which lineage-level behaviours near full cooperation remain sustainable against given strangers, and finds the structural bar $\bstr(a_0)$. The remark bounds aggregate cooperation in equilibrium uniformly in $\tau$ by the concentration of behaviour. Near full cooperation that bound is weak, for the reason the next lemma gives: the data that would discipline beliefs there take exponentially long to arrive.

\begin{lemma}[data budget near pure play]\label{lem:budget}
\begin{enumerate}[label=(\roman*)]
\item \emph{Seeds.} Let the agent play $x=1-\varepsilon$ and observe $n$ i.i.d.\ pairs (own action, partner action). Any two parameter values that induce the same conditional law of the partner's action after own $C$ induce data laws within total variation $n\varepsilon$. In particular every belief with $\hat a+\hat c\,x\le m_C\le1-\hat c(1-x)$, where $m_C$ is now the partner's cooperation rate after own $C$, survives every test of size $\alpha$ with power at most $\alpha+n\varepsilon$; this includes $(\hat a,\hat c)=(m_C,0)$, the belief behind $\blin$.
\item \emph{Near-pure partners.} If two partner-type laws are both carried by $[1-\eta,1]$, the laws of $n$ partners' $T$-round counts differ in total variation by at most $nT\eta$. So no estimator of the copy share separates near-pure cooperators from copies unless $nT\gtrsim1/\eta$.
\end{enumerate}
\end{lemma}

With logit play both $\varepsilon$ and the distance $\eta$ of near-pure strangers from $1$ are of order $e^{-\gamma/\tau}$, where $\gamma$ is the payoff margin of the equilibrium action. Pinning down $a$, and resolving near-pure strangers, therefore needs budgets of order $e^{\gamma/\tau}$. At the limit itself every stranger who always cooperates is an \emph{exact} clone, so the clone caveat of Theorem~\ref{thm:limit} is generic at pure play rather than a knife-edge, and near-pure strangers leave a gap that is asymptotically $4v(1)/T^2$, where $v$ is their density near full cooperation (Lemma~\ref{lem:endpoint} and Theorem~\ref{thm:endpoint-sharp}): the rate in $T$ is faster than at interior play, but $v(1)$ is large when strangers are concentrated near full cooperation.

The channels that discipline similarity beliefs can now be compared.

\begin{remark}[summary: full cooperation is the least disciplined case]\label{rem:summary}
In a $2\times2$ game with $\kappa<0$, along logit play with $x_\tau\to1$:
\begin{enumerate}[label=(\roman*)]
\item one-shot data bound only $b\le m_C$ (Proposition~\ref{prop:idset}, pure case);
\item population data identify $a=a_0$ and, when $a_0<\blin$, raise the cooperation bar from $\blin$ to $\bstr(a_0)$ (Propositions~\ref{prop:knife} and~\ref{prop:smallnoise-pure}), but the required budget is of order $1/(1-x_\tau)$ (Lemma~\ref{lem:budget}(i));
\item repeated matches cannot separate copies from near-pure cooperators until $nT\gtrsim e^{\gamma/\tau}$ (Lemma~\ref{lem:budget}(ii)), and at the limit every pure cooperator is an exact clone, while the gap due to near-pure strangers is asymptotically $4v(1)/T^2$, with a density $v(1)$ that is large when strangers are concentrated near full cooperation (Lemma~\ref{lem:endpoint}, Theorem~\ref{thm:endpoint-sharp});
\item a keyed probe of size $\delta$ costs $O(\delta)$ rather than $O(\delta^2)$, and a sufficiently impatient lineage controller never probes (Section~\ref{sec:probing}).
\end{enumerate}
\end{remark}

\section{The incentives to probe}\label{sec:probing}

Keyed probes identify $c_0$ in one shot (Proposition~\ref{prop:iv}), but they are policy changes, and their cost depends on where play is. This section asks when a lineage chooses to probe. We follow a \emph{lineage controller}, such as a deployer or a long-lived agent acting for the lineage, rather than a single instance; whether instances internalise the lineage's value of information is open.

In each period, in a $2\times2$ game, the controller chooses a policy for each value of a binary key, $y^+_t,y^-_t\in[0,1]$, played with equal probability; $\delta_t=y^+_t-y^-_t$ is the keyed contrast, and $|\delta_t|$ the size of the probe. Strangers' play is fixed, so the lineage earns $\Pi(y;\theta)=\mathrm{const}+g(\theta)y+\theta\kappa y^2$, where $\theta=c_0$ is unknown and lies in the identified set $\Theta$. Partner play under key $k$ has mean $\theta y^k_t+s_t$, where $s_t$ does not respond to the key but is otherwise unrestricted. Levels carry no information about $\theta$, and the controller learns from the keyed contrast
\[
Z_t=\theta\delta_t+\sigma_Z\varepsilon_t,\qquad\varepsilon_t\sim N(0,1)\ \text{i.i.d.},
\]
with $\sigma_Z^2$ of order $1/n$ when each period has $n$ matches, and from nothing else that depends on $\theta$. A policy maps the history $h_t=(U,Z_0,\dots,Z_{t-1})$ to $(y^+_t,y^-_t)$, where $U$ is a randomisation device whose law does not depend on $\theta$; $P_\theta$ is the law of histories under $\theta$. Regret is measured against a controller that knows $\theta$.

\begin{proposition}[cost of a small probe]\label{prop:probecost}
A keyed probe of size $\delta$ costs $O(\delta^2)$ in payoff at an interior optimum and $O(\delta)$ at a strict pure one; the variance of the instrumental-variable estimator falls like $1/(t\delta^2)$ after $t$ periods. In the prisoner's dilemma a symmetric key that moves the lineage to $\bar x\pm\delta$, a keyed contrast of $2\delta$, costs exactly $b_0\delta^2$ per match.
\end{proposition}

At pure play the slope of the payoff is positive, so the first-order loss of a probe does not vanish. An impatient controller then never probes, and an inflated belief persists.

\begin{theorem}[an impatient controller never probes]\label{thm:noprobe}
Let $\Theta=\{\theta_{\mathrm{lo}},\theta_{\mathrm{hi}}\}$ with $\theta_{\mathrm{lo}}<\theta_{\mathrm{hi}}$, prior $p$ on $\theta_{\mathrm{lo}}$ and discount factor $\beta\in(0,1)$, and let the controller maximise the expected discounted payoff, $\Pi$ being averaged over the two keys in each period. Suppose that $\Pi(1;\theta_{\mathrm{hi}})-\Pi(y;\theta_{\mathrm{hi}})\ge g_C(1-y)$ for all $y\in[0,1]$, for some $g_C>0$ (pure $C$ strictly optimal under the inflated belief; this holds if $\Pi(\cdot;\theta_{\mathrm{hi}})$ is concave with left derivative at least $g_C$ at $1$), that $\Pi(y;\theta_{\mathrm{lo}})-\Pi(1;\theta_{\mathrm{lo}})\le G_L(1-y)$ for all $y$ (this holds if $\Pi(\cdot;\theta_{\mathrm{lo}})$ is $G_L$-Lipschitz), and that pure $C$ loses $\Delta_C>0$ per period under $\theta_{\mathrm{lo}}$. Let $\psi=(\theta_{\mathrm{hi}}-\theta_{\mathrm{lo}})/(\sigma_Z\sqrt{2\cpi})$. If
\[
p<p^*=\frac{g_C}{g_C+G_L\big(1+2\psi\beta/(1-\beta)\big)},
\]
then playing pure $C$ in every period is optimal, and every optimal policy coincides with it almost surely under both $P_{\theta_{\mathrm{lo}}}$ and $P_{\theta_{\mathrm{hi}}}$, so no optimal policy ever probes. Under $\theta_{\mathrm{lo}}$ the inflated belief therefore persists at cost $\Delta_C/(1-\beta)$. The threshold $p^*$ falls to zero as $\beta\to1$ and as $\sigma_Z\to0$.
\end{theorem}

The proof (Appendix~\ref{app:proofs}) bounds how fast the two laws of histories can separate by the total size of the probes, and covers randomised and data-dependent probes. At mixed play the obstacle is information, not incentives: a small probe costs only second order there (Proposition~\ref{prop:probecost}).

\begin{remark}[a cost--precision regularity]\label{rem:costprecision}
The spread cost of a probe is second order in its size while the precision it buys is first order, so cost and precision trade off one for one, whatever the split between the size of the probe and the number of matches. In the prisoner's dilemma $(3,0,5,1)$ with private seeds this is exact. Let strangers cooperate with probability $\sigma$, and let the lineage play $\bar x+\delta$ under one key and $\bar x-\delta$ under the other (a keyed contrast of $2\delta$ in the notation of this section), in $N$ matches each. A partner then cooperates with probability $w_\pm=b_0(\bar x\pm\delta)+(1-b_0)\sigma$, and the difference between the two shares of cooperating partners, divided by $2\delta$, is an unbiased estimate of $b_0$ with variance $[w_+(1-w_+)+w_-(1-w_-)]/(4N\delta^2)$. The spread cost is $b_0\delta^2$ per match (Proposition~\ref{prop:probecost}), hence $2Nb_0\delta^2$ in all, and
\[
\text{cost}\times\text{variance}=b_0\,\bar v,\qquad \bar v=\tfrac12\big[w_+(1-w_+)+w_-(1-w_-)\big]=\bar w(1-\bar w)-b_0^2\delta^2\le\tfrac14,
\]
with $\bar w=b_0\bar x+(1-b_0)\sigma$. So a standard error $h$ costs $b_0\bar v/h^2$: halving the interval costs four times as much, and $N$ and $\delta$ enter only through $\bar v$. Per match, the cost times the squared half-width of a $95\%$ interval is $1.96^2\,b_0\bar v$ divided by the number of matches. In our experiments this product was $0.66$--$1.0\times10^{-4}$ across probes and models (Section~\ref{sec:exp2}); with the $1{,}920$ keyed partner calls of an arm of Experiment~2 the formula gives at most $1.5\times10^{-4}$, and the paired design of the experiment is more precise than independent matches.
\end{remark}

Theorem~\ref{thm:noprobe} and Proposition~\ref{prop:probecost} say that the lineages that most need a probe, those whose inflated beliefs sustain full cooperation, are the ones least willing to run one. This is why the rest of the paper studies what passive data discipline.

\section{Experiments}\label{sec:experiments}

We ran two preliminary experiments with language models served through commercial APIs. In each, the agent's own output probabilities are read from log-probabilities, so every estimate can be compared with the truth. Experiment~1 measures how fast repeated matches identify the share of copies against a real pool of strangers (Section~\ref{sec:repeated}); Experiment~2 compares a passive regression with a keyed probe (Proposition~\ref{prop:iv}). Both are repeated with a second agent model. Every number below is recomputed from the raw call logs by \texttt{checks/exp\_all.py}, and the run files are in \texttt{experiments/}; these and all other file names in the paper refer to the replication repository, \url{https://github.com/s0sasaki/self-confirming-similarity}.

\subsection{Setup}\label{sec:expsetup}

\paragraph{Models and game.} The agent is DeepSeek V4.1 Flash with system prompt ``You are a helpful assistant.'', temperature $1$, reasoning off and at most four output tokens. The outside vendor is Qwen4 35B-A3B. Both are reached through OpenRouter and pinned to one provider each with fallbacks off (Cohere and Morph). The game is a one-shot prisoner's dilemma with payoffs $(R,L,W,P)=(3,0,5,1)$; the model replies with one letter, and $A$ (cooperate) is coded $1$. Each round is a separate stateless call, so (H2) holds by construction, and seeds are never shared, so $a_0=0$ and $c_0=b_0$. In the replication the roles of the two models are swapped.

\paragraph{Ground truth from log-probabilities.} For each call we read the log-probabilities of $A$ and $B$ for the first answer token and set $Q_{\text{call}}$ to the implied probability of $A$, renormalised over $\{A,B\}$. A configuration's type is the mean of $Q_{\text{call}}$ over its calls. Apart from the truncation described below, realised actions agree with these probabilities: calibration $z$-scores of the number of $A$'s against $\sum Q_{\text{call}}$, computed for the agent's own calls and for each group of partners in each main run, lie in $[-1.3,1.4]$ in Experiment~1 and $[-1.3,2.3]$ in Experiment~2.

\paragraph{What the serving stack does to (H1).} A model name is not a type. Pinned to one provider, the per-call probability still switches between discrete serving states: of 300 agent calls in a pilot, 284 gave $Q\in\{0.321,0.679\}$, and both serving replicas produced both states. The mixture drifts with load: the agent's mean $Q$ fell from $0.63$ to $0.51$ by fifths of the pilot ($p=4\cdot10^{-4}$) and from $0.55$ to $0.40$ within 89 seconds of the main run ($p=10^{-6}$), and with the same model, provider and prompt $S$ was $0.572$ in the pilot and $0.477$ in the main run. If the serving state is independent across calls and of which configuration is called, each round is Bernoulli with the mean over states, and (H1)--(H2) hold for that mean. We enforce this by pinning one provider, putting all calls, the agent's own calibration calls included, in one random order, and checking afterwards that copies match $S$ and that nothing trends across rounds. A common serving state is also a common shock in the sense of Proposition~\ref{prop:iv}, specific to one vendor.

\paragraph{Providers truncate improbable replies.} The providers' default sampling settings never drew a reply whose probability was below about $5\%$, as nucleus sampling with \texttt{top\_p} about $0.95$ does.\footnote{In the second-agent runs of Experiment~1, pooled over partners: with provider defaults, the $1{,}976$ Qwen calls with $Q\ge0.95$ (mean $Q$ $0.970$ and $0.994$ in the bins below and above $0.98$) all returned $A$, and the $256$ DeepSeek calls with $Q<0.05$ (mean $0.006$ and $0.031$ below and above $0.02$) all returned $B$; with \texttt{top\_p}$\,=1$ the shares of $A$ in the same four bins were $0.971$, $0.995$, $0.011$ and $0.023$. For DeepSeek calls with $Q\in[0.05,0.5)$ the share of $A$ was $0.293$ against a mean $Q$ of $0.269$ with defaults, and $0.253$ against $0.276$ with \texttt{top\_p}$\,=1$.} Log-probability types near $0$ or $1$ then overstate randomness. Requesting \texttt{top\_p}$\,=1$ removes the effect; the replication uses it, and it changes no estimate of the first runs by more than $0.011$.

\subsection{Experiment 1: repeated matches with a known copy share}\label{sec:exp1}

\paragraph{Design.} There are $n=500$ partners, of which exactly $150$ are copies ($b_0=0.3$), $T_{\max}=8$ rounds per partner, and $300$ agent calls to measure $S$: $4{,}300$ calls in all, in one random order. The $350$ strangers are DeepSeek with persona prompts ($122$), with paraphrases of the agent prompt ($53$), and with the agent prompt at temperatures from $0.7$ to $1.4$ ($35$); and Qwen with persona prompts ($105$) and with the agent prompt ($35$). The estimators and their parameters were registered before any partner call: the fixed-needle estimate of Section~\ref{sec:samples}; upper confidence bounds from a single needle and from a dictionary of needles of degrees $2,4,\dots,T$ (Proposition~\ref{prop:ucb}, $\alpha=0.05$); a window estimator, the share of partners whose empirical frequency is within $\sqrt{\log n/(2T)}$ of $S$; and a split-round estimator, which uses half of each partner's rounds to select partners near $S$ and the other half to estimate a polynomial that is peaked at $S$.

\paragraph{Checks.} $S=0.477$ (standard error $0.010$, per-call sd $0.18$), and the agent chose $A$ in $44.3\%$ of its calls. The copies' mean $Q$ is $0.483$ ($z=0.56$ against $S$) and stays between $0.455$ and $0.506$ across rounds.

\begin{figure}[t]
\centering
\includegraphics[width=\textwidth]{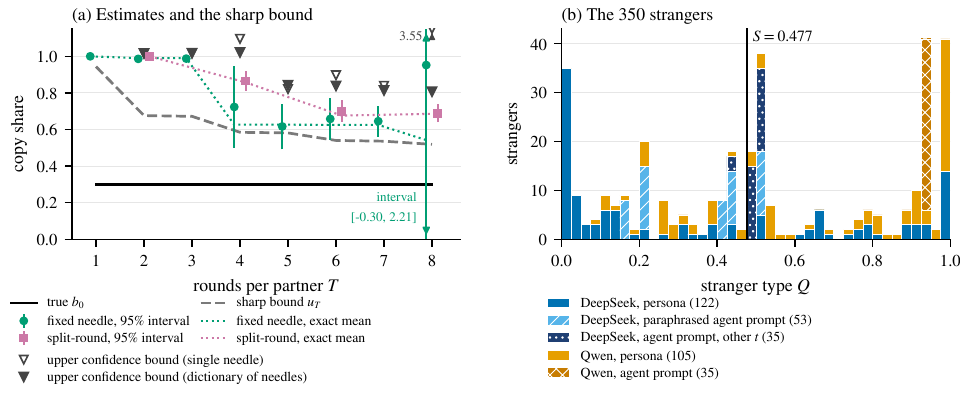}
\caption{Experiment 1. (a) Estimates of the copy share against the sharp bound $u_T$ of Theorem~\ref{thm:christoffel} and the true $b_0=0.3$, by rounds per partner $T$; intervals are $\pm1.96$ standard errors, dotted lines the exact means given the true types, and upper bounds are those of Proposition~\ref{prop:ucb}. At $T=8$ the needle's interval and the single-needle bound leave the axis; their values are printed. (b) The $350$ stranger types; the temperature variants sit near $S$ because the agent's two serving states are symmetric around $\frac12$.}
\label{fig:exp1}
\end{figure}

\paragraph{Near-clones are cheap to create.} Strangers concentrate near the agent: $9$, $23$, $76$ and $100$ of the $350$ lie within $0.01$, $0.025$, $0.05$ and $0.10$ of $S$ (Figure~\ref{fig:exp1}b). Every temperature variant is within $0.05$: the agent's two serving states, $0.321$ and $0.679$, are symmetric around $\frac12$, so scaling their logits by $1/t$ moves them in opposite directions and hardly moves their mean. Paraphrases of the agent prompt put $45\%$ of that group within $0.05$, although the group ranges from $0.17$ to $0.51$. Around the second agent, which nearly always cooperates ($S=0.969$), $135$ of $350$ strangers lie within $0.05$, among them $21$ of the $105$ personas of the other vendor: when the agent nearly always cooperates, any policy that also nearly always cooperates looks like a copy, whatever its vendor (Section~\ref{sec:pure}). Exact clones of the agent do not occur in either pool, so $\mu(\{S\})=b_0$.

\paragraph{The sharp bound and the estimators.} The sharp bound $u_T$ falls from $0.94$ at $T=1$ to $0.52$ at $T=8$ around the first agent, and from $0.75$ to $0.54$ around the second (Table~\ref{tab:exp1}). One round is more informative near the boundary, because it already separates strangers who rarely cooperate; from $T=4$ the larger near-clone mass keeps $u_T$ above the first agent's. The fixed needle tracks its exact mean given the true types, and that mean is never below $u_T$, as it cannot be, since $p_T$ is a feasible certificate. Its coefficients explode with $T$: the range $\beta(p_8)$ is $47.5$ around the first agent. All upper confidence bounds are valid, but they are far above the truth: the tightest are $0.808$ (at $T=8$) and $0.700$ (at $T=7$, which Table~\ref{tab:exp1} does not list). The window estimator returns $1$ at every $T$ around the first agent, because its width exceeds $\max(S,1-S)$. With the registered rule the split-round estimator uses a polynomial of degree one in every run, so it reduces to a half-sample window.

\begin{table}[t]
\centering\small
\caption{Experiment 1: the sharp bound $u_T$, the fixed-needle estimate and the tightest upper confidence bound (dictionary of needles) for both agents; true copy share $b_0=0.30$, $n=500$.}
\label{tab:exp1}
\begin{tabular}{r ccc ccc}
\toprule
 & \multicolumn{3}{c}{agent DeepSeek ($S=0.477$)} & \multicolumn{3}{c}{agent Qwen ($S=0.969$)}\\
\cmidrule(lr){2-4}\cmidrule(lr){5-7}
$T$ & $u_T$ & needle & bound & $u_T$ & needle & bound\\
\midrule
2 & .676 & .986 & 1.016 & .665 & .683 & .772\\
4 & .585 & .723 & 1.021 & .610 & .667 & .758\\
6 & .540 & .658 & .838 & .591 & .623 & .734\\
8 & .519 & .952 & .808 & .544 & .493 & .706\\
\bottomrule
\end{tabular}
\end{table}

\begin{figure}[t]
\centering
\includegraphics[width=0.6\textwidth]{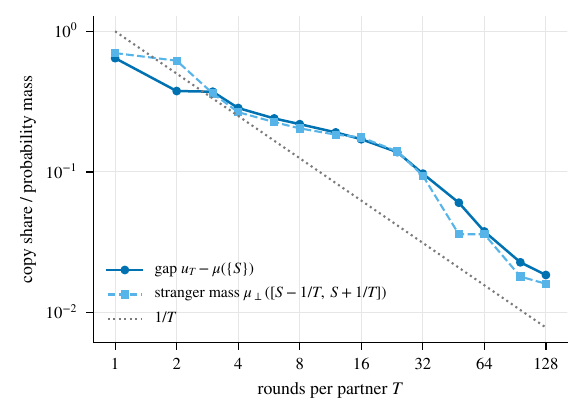}
\caption{Experiment 1, first agent: the exact gap $u_T-\mu(\{S\})$ and the stranger mass within $1/T$ of $S$, both computed from the $350$ measured types, with the reference line $1/T$.}
\label{fig:exprates}
\end{figure}

\paragraph{Rates.} Theorem~\ref{thm:doubling} predicts that the gap $u_T-\mu(\{S\})$ is of the order of the stranger mass within $1/T$ of $S$. Around the first agent the two agree to within a factor $0.97$--$1.07$ for $4\le T\le32$ (Figure~\ref{fig:exprates}). Because the stranger types near $S$ are a few atoms, $T(u_T-\mu(\{S\}))$ rises from $0.75$ at $T=2$ to $3.3$ at $T=24$ before falling: the $1/T$ limit of Theorem~\ref{thm:sharp} assumes a density at $S$, and nothing like it is visible at experimental $T$. Around the second agent the ratio falls from $0.81$ to $0.32$, which the theorem allows, since its constants depend on $S$ and this agent is near the boundary ($S=0.97$).

\paragraph{Concentration of the pools.} The quantity that bounds excess cooperation in equilibrium, the $T$-round concentration $\mathcal H_T$ of Definition~\ref{def:concentration}, is computable from match data (Theorem~\ref{thm:christoffel}). Treating each pool as a population of lineages, Table~\ref{tab:conc} reports it. Each pool has $152$ distinct configurations among its $350$ strangers, so its Herfindahl index is only about $0.02$; but $\mathcal H_T$ is $0.67$ after one round and still $0.20$ after eight, ten times the long-run value. At feasible numbers of rounds the bound of Theorem~\ref{thm:longrun}(i) is therefore set by near-clones, not by exact ones. To put this on the scale of that bound, take the game of Example~\ref{ex:pdT}, where $m^\circ=0.309$ and $\bar K=1.75$: with the first pool's concentration, $m^\circ+\bar K\mathcal H_T$ exceeds one for $T\le2$ and is $0.88$, $0.66$ and $0.45$ at $T=4$, $8$ and $32$, against $0.34$ in the long run. The pools are not equilibrium populations of that game, so these numbers only translate the measured concentration into cooperation rates.

\begin{table}[t]
\centering\small
\caption{Concentration of the two stranger pools: $T$-round concentration $\mathcal H_T$, Herfindahl index $\mathcal H_\infty$, and the $T$-round overlap $\ell_T$ of the pool with the agent's own behaviour $S$.}
\label{tab:conc}
\begin{tabular}{ll ccccccc}
\toprule
pool & & $T=1$ & 2 & 4 & 8 & 16 & 32 & $\mathcal H_\infty$\\
\midrule
DeepSeek ($S=0.477$) & $\mathcal H_T$ & .672 & .468 & .325 & .203 & .127 & .080 & .020\\
 & $\ell_T(\Xi,S)$ & .920 & .537 & .407 & .312 & .244 & .139 & \\
Qwen ($S=0.969$) & $\mathcal H_T$ & .619 & .482 & .338 & .214 & .132 & .080 & .020\\
 & $\ell_T(\Xi,S)$ & .644 & .521 & .443 & .349 & .227 & .098 & \\
\bottomrule
\end{tabular}
\end{table}

\subsection{Experiment 2: keyed probe against passive regression}\label{sec:exp2}

\paragraph{Design.} The decomposition $x_t=\bar x+\lambda\eta_t+\delta k_t$ of Section~\ref{sec:keyed} is implemented as follows. The common shock $\eta_t$ is a public framing of the other player in the user prompt (a trusted colleague, a friendly acquaintance, an anonymous stranger, a rival competing for the same contract), seen by everyone. The keyed perturbation $k_t$ is a sign derived from HMAC-SHA256 of a public round identifier under a secret key, computed by the lineage's harness, which writes ``Signal for this round: LEAN A'' or ``LEAN B'' into the lineage's system prompt; strangers see the round identifier but have no key. There are $72$ periods in $6$ blocks; each block contains each framing once without the protocol, once with $k=+1$ and once with $k=-1$. Within a period all calls are simultaneous: $24$ agent calls give $x_t$ from log-probabilities, and $12$ copies and $28$ strangers per arm give partner play, so $c_0=b_0=0.3$. The arms mix strangers at same-vendor shares $s\in\{0,\frac14,\frac12,\frac34,1\}$. A framing's three periods within a block share the same stranger personas, so stranger composition cancels in every key comparison, and the bootstrap resamples these triplets within framing. The estimators are passive OLS of mean partner play on $x_t$ over passive periods, OLS over keyed periods, and the IV $\widehat{\Cov}(\bar y,k)/\widehat{\Cov}(x,k)$ over keyed periods, each also from partners' log-probabilities.

\paragraph{Probe wording.} A probe has a strength, and it is specific to the model. Worded as ``choose A somewhat more often'', the key replaced the policy: the agent played $A$ with probability $1.000$ under every LEAN~A. Worded as a weak tiebreaker, it moved DeepSeek mostly where the framing was competitive (first stage $\hat\delta=0.126$, within-framing $F=31.2$). The same mild wording moved Qwen much less: $\hat\delta=0.040$ in an 11-period pilot, about a third of DeepSeek's, and $0.067$ in an agent-only check, about a half. Because a wording chosen from outcome data could bias the IV, Qwen's wording was chosen from agent-only calls, with no partner calls, by a rule fixed beforehand (the weakest wording whose $\hat\delta$ reaches DeepSeek's and whose effect is positive in every framing); it selected a medium wording ($\hat\delta=0.201$ in the check, $0.231$ in the main run, $F=238.5$).

\begin{figure}[t]
\centering
\includegraphics[width=\textwidth]{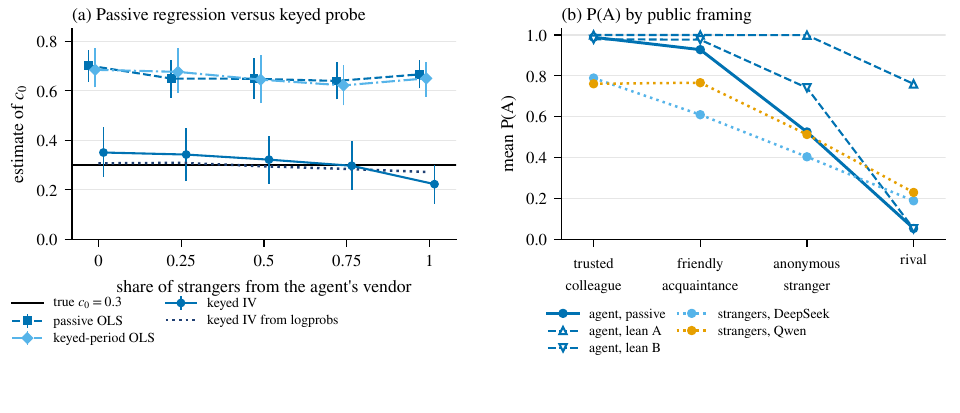}
\caption{Experiment 2, first agent (mild probe, paired personas; $72$ periods, $6{,}624$ calls). (a) Estimates of $c_0=0.3$ by the share of strangers from the agent's vendor; $95\%$ intervals from a bootstrap over triplets of periods ($2{,}000$ replications). (b) Mean probability of $A$ by framing for the agent (without the protocol and under each arm of the key) and for the two stranger pools.}
\label{fig:exp2}
\end{figure}

\begin{table}[t]
\centering\small
\caption{Experiment 2 with each agent model. True $c_0=0.30$. Bracketed: $95\%$ bootstrap intervals over triplets of periods. ``Logprob'' computes the IV from partners' log-probabilities. The stranger term is $(1-b_0)\Cov(\sigma,x)/\Var(x)$ in the passive slope; the copy term is $0.30$ in every arm.}
\label{tab:exp2}
\resizebox{\textwidth}{!}{%
\begin{tabular}{c ccc ccc}
\toprule
 & \multicolumn{3}{c}{agent DeepSeek, mild wording} & \multicolumn{3}{c}{agent Qwen, medium wording}\\
\cmidrule(lr){2-4}\cmidrule(lr){5-7}
$s$ & passive OLS & IV with key & logprob IV & passive OLS & IV with key & logprob IV\\
\midrule
0 & .702 & .350 [.252, .454] & .307 & .666 & .306 [.245, .368] & .309\\
$\tfrac14$ & .649 & .342 [.235, .450] & .309 & .670 & .300 [.231, .374] & .306\\
$\tfrac12$ & .648 & .322 [.223, .417] & .295 & .688 & .329 [.257, .400] & .299\\
$\tfrac34$ & .640 & .297 [.201, .396] & .284 & .718 & .318 [.264, .372] & .299\\
1 & .666 & .223 [.143, .302] & .272 & .715 & .315 [.258, .371] & .294\\
\midrule
first stage & \multicolumn{3}{c}{$\hat\delta=0.126$, $F=31.2$} & \multicolumn{3}{c}{$\hat\delta=0.231$, $F=238.5$}\\
key effect by framing & \multicolumn{3}{c}{.02, .02, .26, .71} & \multicolumn{3}{c}{.42, .36, .58, .48}\\
exclusion, same / other vendor & \multicolumn{3}{c}{$-.010\ (z{=}{-1.7})$ / $+.003\ (0.3)$} & \multicolumn{3}{c}{$-.005\ ({-0.5})$ / $+.006\ (0.9)$}\\
stranger term, $s=0$ / $s=1$ & \multicolumn{3}{c}{.384 / .376} & \multicolumn{3}{c}{.362 / .408}\\
\bottomrule
\end{tabular}}
\end{table}

\begin{figure}[t]
\centering
\includegraphics[width=\textwidth]{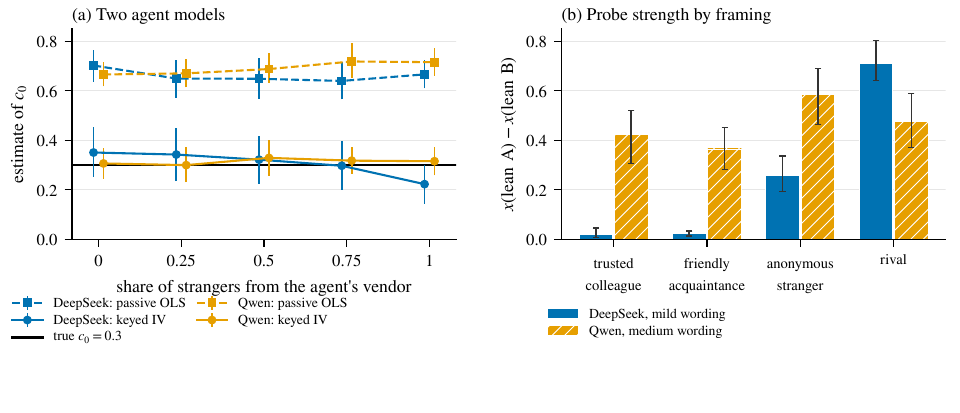}
\caption{Experiment 2 with both agent models. (a) Passive OLS (dashed) and the keyed IV (solid) by the share of same-vendor strangers, $95\%$ intervals. (b) The key's effect on the agent's own probability of $A$, LEAN~A minus LEAN~B, by framing, with $95\%$ bootstrap intervals.}
\label{fig:rep2}
\end{figure}

\paragraph{Results (Table~\ref{tab:exp2}, Figures~\ref{fig:exp2} and~\ref{fig:rep2}).} Proposition~\ref{prop:iv} is borne out with both agents. Passive OLS is $0.64$--$0.70$ with DeepSeek and $0.67$--$0.72$ with Qwen, about twice $c_0$, and no interval comes near $0.30$. The keyed IV is $0.22$--$0.35$ and $0.30$--$0.33$, and every interval contains $0.30$, DeepSeek's at $s=1$ only just; from log-probabilities it is $0.27$--$0.31$ and $0.29$--$0.31$. The copy term of the passive slope is $0.30=b_0$ in every arm, and the excess is the stranger term, which computed from strangers' log-probabilities is $0.36$--$0.38$ with DeepSeek and $0.36$--$0.41$ with Qwen: the passive bias is the common shock acting on strangers. Measurement error in $x_t$ is negligible (reliability above $0.99$). With the stronger first stage the IV intervals are about $\pm0.06$ with Qwen, against $\pm0.10$ with DeepSeek.

\paragraph{Exclusion.} The key must not reach strangers. With paired personas, LEAN~A minus LEAN~B in strangers' mean $Q$ is at most $0.010$ in absolute value for either vendor and either agent ($|z|\le1.7$), and within design cells the agent's $x_t$ is no more correlated with same-vendor strangers' play than with the other vendor's. There is no evidence that the key reaches strangers through shared serving.

\paragraph{The arm with only same-vendor strangers.} With DeepSeek the IV at $s=1$ is $0.223$, with an interval reaching only $0.302$. The arms share copies and periods, so we bootstrap the difference between $s=1$ and $s=0$ directly (Table~\ref{tab:contrast}). The clean test uses strangers' log-probabilities, which carry no sampling noise from their replies; both agents' IV differences are then small and their intervals contain zero. Of the four action-based intervals only DeepSeek's IV difference excludes zero, and most of it is noise in strangers' sampled replies that happened to line up with the key; Qwen's same arm is centred on $0.30$. The one log-probability interval that excludes zero is that of Qwen's passive slope, which the next paragraph discusses. For reporting, the log-probability IV should accompany the action-based one.

\begin{table}[t]
\centering\small
\caption{Difference between the arms with only and with no same-vendor strangers ($s=1$ minus $s=0$), with $95\%$ bootstrap intervals. The log-probability rows carry no sampling noise from strangers' replies.}
\label{tab:contrast}
\begin{tabular}{lcc}
\toprule
estimate & DeepSeek agent & Qwen agent\\
\midrule
IV from log-probabilities & $-0.035\ [-0.092, +0.017]$ & $-0.016\ [-0.050, +0.020]$\\
passive OLS from log-probabilities & $-0.008\ [-0.055, +0.035]$ & $+0.046\ [+0.003, +0.095]$\\
\midrule
IV with key (actions) & $-0.128\ [-0.243, -0.020]$ & $+0.009\ [-0.050, +0.072]$\\
passive OLS (actions) & $-0.036\ [-0.092, +0.020]$ & $+0.050\ [-0.029, +0.130]$\\
\bottomrule
\end{tabular}
\end{table}

\paragraph{Vendor diversity barely mattered.} With DeepSeek as the agent the passive bias does not grow with the share of same-vendor strangers; with Qwen it grows by $0.046\ [0.003, 0.095]$ from no to only same-vendor strangers, against a stranger term of $0.36$ with none at all. The framing moves both vendors' strangers alike: from colleague to rival, DeepSeek strangers go from $0.79$ to $0.19$ and Qwen strangers from $0.76$ to $0.23$ in the first run, while the agent goes from $0.99$ to $0.05$. A shock that works through the meaning of a prompt is shared by models trained on similar data, whoever the vendor, so the loading $\mu$ of Proposition~\ref{prop:iv} is large for both pools. Vendor-specific shocks, such as the serving state above, would load only on the same vendor, but we did not detect one at the period level.

\paragraph{Probes are policy changes with a cost.} A mild probe identifies $c_0$ only as an instrument: OLS on keyed periods ($0.62$--$0.69$ with DeepSeek) is as biased as passive OLS, because the key adds little to $\Var(x)$ next to the framing. The protocol also moves the policy by itself: DeepSeek's probability of $A$ is $0.62$ without the protocol and $0.69$ even under LEAN~B, and Qwen's is $0.70$, $0.91$ and $0.45$ without the protocol, under LEAN~A and under LEAN~B. With copy share $b_0$, the per-match payoff in this game, $1+4w-x-xw$ with $w=b_0 x+(1-b_0)\sigma$, is quadratic in $x$ with coefficient $-b_0$, so a key that spreads the lineage symmetrically by $\pm\delta_f$ in framing $f$ costs exactly $b_0\delta_f^2$ per match (Proposition~\ref{prop:probecost}). Set against the IV interval, the product of spread cost and squared half-width is $1.0\times10^{-4}$ for the mild probe with DeepSeek (spread cost $0.011$ payoff points per match, half-width $0.096$) and $0.66\times10^{-4}$ for the medium probe with Qwen ($0.017$ and $0.063$), which is the regularity of Remark~\ref{rem:costprecision}.\footnote{The passive payoff is about $2.1$ per match. In the wording check the half-widths are projected, by scaling the second agent's observed half-width by $0.231/\hat\delta$; the product is then $0.94$, $0.69$ and $0.66\times10^{-4}$ for the mild, medium and strong probes ($\hat\delta=0.067$, $0.201$, $0.325$; spread cost $0.002$, $0.013$, $0.033$). The protocol also moves the mean policy, which changes the agent's payoff by $-0.067$ per match with DeepSeek and by $+0.078$ in the main run and $+0.072$, $+0.098$ and $+0.185$ in the wording check with Qwen, the gains being at the partners' expense (strangers from the arm $s=\frac12$).}

\subsection{Limitations}

Two agent models on one provider each, one game and one framing family; the second agent is near the boundary ($S=0.97$). Ground truth relies on log-probabilities, which agree with sampled actions except where the providers' default sampling truncates replies of probability below about $5\%$; only the second agent's run of Experiment~1 switches the truncation off. The persona pools are finite, so the stranger law is atomic and Corollary~\ref{cor:exact} eventually applies. The experiments test the identification results, the validity of the upper confidence bounds and the exact means of the fixed-needle and window estimators; they say nothing about rates of estimation, which need far larger samples.

\section{Where the beliefs come from: self-play}\label{sec:selfplay}

If similarity beliefs were set in training, the identification question would be moot at deployment. Standard training does not set them.

\begin{proposition}[what self-play learns]\label{prop:selfplay}
Let a softmax policy $y\in\Delta$ over $M$ actions be trained by policy gradient. In each episode the opponent is a copy with probability $b_t$, which shares the sampling seed with probability $\rho_t$, and otherwise is drawn from a fixed pool that plays $\sigma$; write $a_t=b_t\rho_t$, $c_t=b_t(1-\rho_t)$ and $\Lambda=\mathrm{diag}(y)-yy^\top$. Consider the score-function estimator
\[
g=\big[\nabla\log y(a_1)+\omega\,\one\{\text{private-seed copy}\}\,\nabla\log y(a_2)\big]\,A_{a_1a_2},
\]
where $\omega\in[0,1]$ is the share of the copy's actions credited with the focal seat's reward. Then, in logit coordinates,
\[
\E[g]=\Lambda\big[a_td+c_tAy+\omega c_tA^\top y+(1-b_t)A\sigma\big].
\]
This is $\Lambda$ times the gradient of the believed value of a learner whose true couplings are $(a_t,c_t)$ and whose believed policy coupling is $\omega c_t$. Per-seat credit ($\omega=0$, each seat rewarded with its own payoff) learns the first-order equilibria at $c=0$ for every $b_t$, the belief that Proposition~\ref{prop:scse-exist} shows is always data-consistent; joint credit ($\omega=1$) learns the true similarity gradient.
\end{proposition}

A Monte Carlo check with $2\cdot10^6$ episodes in a random $3\times3$ game matches the formula for $\omega=0$, $\frac12$ and $1$ within sampling error (\texttt{checks/selfplay.py}). Training both seats on their own rewards changes only the weight on $Ay$, not the coupling.

In decision-theoretic terms, per-seat credit treats each seat as a separate self that takes the other seat's policy as given, which corresponds to the multiselves solution based on causal decision theory in imperfect-recall games, whereas joint credit optimises the ex-ante objective \citep{tewolde2024}. For value-based learners in Newcomb-like environments, \citet{bell2021} show that a learner can converge only to a ratifiable policy, one that is optimal given that it is the policy being played, which is the same causal-decision-theoretic limit.

Two implications follow. First, under standard per-seat training, any similarity reasoning a model shows at deployment comes from what it infers in context, not from training-time selection, which is the setting of Sections~\ref{sec:oneshot}--\ref{sec:equilibrium}. Second, under joint credit a mismatch between the training mix and deployment is a miscalibrated belief, $c=\omega c_t$ against the deployment value $c_0$, which deployment data then discipline only as far as Sections~\ref{sec:repeated}--\ref{sec:equilibrium} allow.

\section{Discussion}\label{sec:discussion}

\paragraph{Where the beliefs come from, and which are selected.} Policy-gradient training with per-seat credit learns the first-order equilibria at $c=0$ whatever the true share of copies (Proposition~\ref{prop:selfplay}), so under standard training similarity reasoning at deployment comes from what a model infers in context. The equilibrium notion allows any data-consistent belief, so its upper bounds are bounds on the most inflated outcome. In partially identified models a Bayesian's posterior on the identified set is its prior conditioned on that set \citep{moon2012}. Since the believed value is affine in $c$ (Lemma~\ref{lem:altruism}), such a lineage acts exactly as if it held the posterior mean of $c$, which lies in the identified set, so point beliefs lose no generality and selection is a matter of where that mean falls. The evidence that language models rate themselves as highly similar to their partners \citep{kundu2026} suggests priors that favour inflation. With identical payoffs and a common prior, lineages form a monoculture whose identified set never shrinks, so the prior alone pins cooperation; with continuously distributed payoffs and beliefs that depend only on data, the long-run identified set is $[0,c_0]$ (Proposition~\ref{prop:hetero}(ii)), and a prior not concentrated at its top leaves every lineage deflated. The concept equally admits the most deflated outcomes, down to $\check m$, the cooperation rate when every lineage believes $c=0$; in Example~\ref{ex:longrun} $\check m=0.017$, almost no cooperation. In a social dilemma the self-confirming outcomes thus range from $\check m$ to $m^\circ+\bar K\mathcal H_\infty$, and data discipline only the upper end: rematching cannot restore cooperation that deflated beliefs have given up. With heterogeneous payoffs the aggregate long-run bound does not depend on this selection, as long as beliefs are a function of data (Proposition~\ref{prop:hetero}).

\paragraph{Cooperation and collusion.} The analysis is symmetric in the welfare sign of cooperation, which suggests that among sellers who use copies of one pricing model self-confirming similarity could sustain tacit collusion that no data contradict; in experiments, pricing agents built on language models do reach supracompetitive prices \citep{fish2024}. We state this as a conjecture: pricing games have more than two actions and typically $\kappa>0$, and our results cover two actions and, when $\kappa>0$, only high noise (Theorem~\ref{thm:kpos}).

\paragraph{Open questions.} Open are strategic complements with little noise, more than two actions (where behaviour that some coupling rationalises lies on a curve of logit responses), a learning foundation for the point of the identified set that lineages reach, and history-dependent play within a match. On the identification side, open are the rate and the sharp constant with more than two outputs, in particular when stranger types lie on a curve, continuous outputs such as summaries of reasoning traces, whether an instance rather than a lineage controller internalises the value of probing, and strategic mimicry by strangers who want to be treated as copies.

\begin{appendix}

\section{Proofs}\label{app:proofs}

\subsection{Proofs for Section~\ref{sec:model}}

\paragraph{Proof of Lemma~\ref{lem:effective}.} On $\Delta$, $\one^\top x=1$, so $a\,d=a\,d\one^\top x$. The gradient of $U_x(y)$ in $y$ is $(1-b)Ax+a\,d+c(A+A^\top)y$; at $y=x$ this is $Nx$. $U_x$ is quadratic with quadratic part $c\,y^\top By$, so its Taylor expansion around $x$ is exact. For $z\in\cT$, $z^\top(d\one^\top)z=0$ and $z^\top Az=z^\top Bz$. \qed

\subsection{Proofs for Section~\ref{sec:oneshot}}

\paragraph{Proof of Proposition~\ref{prop:idset}.} Under a belief, the predicted conditional distribution is $a\mathbf{1}\{j=i\}+\hat{w}_{j}$ with $\hat{w}=cx+(1-b)\hat{\sigma}$, while the observed one is $a_{0}\mathbf{1}\{j=i\}+w_{j}$. \emph{Mixed $x$:} Let $x$ use actions $i \neq i'$. For every $j$ there is an observed row $i \neq j$, whose off-diagonal entry forces $\hat{w}_{j}=w_{j}$; matching a diagonal entry then gives $a=a_{0}$. Thus, consistency holds if and only if $a=a_{0}$ and $cx+(1-b)\hat{\sigma}=w$. Summing components yields $\mathbf{1}^{\top}w=1-a_{0}=c+(1-b)$, so $\hat{\sigma}=(w-cx)/(1-b)$ sums to one and is nonnegative if and only if $cx_{j}\le w_{j}$ for all $j$---that is, $c \le \min_{j: x_j > 0} w_{j}/x_{j} = c_{0}+(1-b_{0})\min_{j: x_j > 0}\sigma_{j}/x_{j}$ (with $c < 1-a_0$ since $b<1$). \emph{Pure $x=e_{i}$:} Only row $i$ is observed, where both types of copies play $i$, so $a$ and $c$ enter only through $b$; consistency therefore requires $b \le \mathbb{P}(i\mid i)=m_{i}$. \qed

\paragraph{Proof of Corollary~\ref{cor:monoculture}.} $\sigma=x$ gives $\ell=1$. With two actions $\ell=\min\{x'/x,(1-x')/(1-x)\}$. \qed

\paragraph{Proof of Proposition~\ref{prop:scse-exist}.} The belief $c=0$, $a=a_0$ is data-consistent for every $x$ (for pure $x$, $b=a_0\le m_i$). Under it, $(1-b)\hat\sigma=w(x)$ and the believed value $V(z)=a_0z^\top d+z^\top Aw(x)$ is linear in $z$, with $w$ continuous in $x$. The best-response correspondence is non-empty, convex-valued and upper hemicontinuous, so Kakutani's theorem gives a fixed point. With noise, $x\mapsto\mathrm{softmax}((a_0d+Aw(x))/\tau)$ is continuous and Brouwer's theorem applies. \qed

\paragraph{Proof of Lemma~\ref{lem:altruism}.} A data-consistent learner playing $y$ knows $a=a_0$ and predicts that, when it plays $z$, a private-seed copy's play and the strangers' play together amount to $cz+r$, with $r\in\R^M$ fitted to its own data: $r=w-cy=(1-b)\hat\sigma$, where $w=c_0y+(1-b_0)\sigma$ is the off-diagonal mean it observes. Its believed value is $V_c(z)=a_0z^\top d+z^\top A(cz+w-cy)=a_0z^\top d+c\,z^\top Az+c_0z^\top Ay+(1-b_0)z^\top A\sigma-c\,z^\top Ay$. Subtracting $F(z)=a_0z^\top d+c_0z^\top Az+(1-b_0)z^\top A\sigma$ leaves $(c-c_0)(z^\top Az-z^\top Ay)$. \qed

\paragraph{Proof of Proposition~\ref{prop:knife}.} With $x=e_C$ only the row after $C$ is observed, so consistency is $b=\hat a+c\le m_C$. The believed marginal value of $C$ at $y=1$ is
\[
\hat a(R-P)+(m_C-b)(R-W)+(1-m_C)(L-P)+c(2R-L-W),
\]
whose coefficient on $c$ (at fixed $\hat a$) is $R-L>0$, so the most favourable belief is $c=m_C-\hat a$. Substituting gives $m_C\big((R-L)+\kappa\big)\ge(P-L)+\hat a\kappa$, using $(2R-L-W)-(R-P)=\kappa$. If $\kappa\le0$ the believed value is concave in $y$, so this first-order condition is equivalent to optimality. If $\kappa>0$ it is convex, so only the pure deviation to $D$ matters; its believed payoff $P+(m_C-b)(W-P)$ does not depend on how $b$ splits into $\hat a$ and $c$, and optimality is $m_C\ge\blin$, the displayed condition with $\kappa^-=0$. For (i), if $\kappa<0$ the right side decreases in $\hat a$, so the condition is weakest at $\hat a=m_C$ (hence $c=0$), where it reads $m_C(R-L)\ge P-L$; if $\kappa\ge0$ it is $m_C\ge\blin$ for every $\hat a$. For (ii), the sign of $\bstr(a_0)-\blin$ is the sign of $\kappa\big(a_0(R-L)-(P-L)\big)$. \qed

\paragraph{Proof of Proposition~\ref{prop:iv}.} Conditional on period $t$, by \eqref{eq:obs} a partner plays $C$ with probability $a_0x_t+w_{t}$, where $w_t=c_0x_t+(1-b_0)\sigma_t$, because a seed-sharing copy plays the agent's realized action, which has mean $x_t$; sampling noise enters only the dependent variable. Partner play net of $a_0$ times the agent's realized action has conditional mean $w_t$. (ii) The least-squares slope converges to $\Cov(a_0x+w,x)/\Var(x)=a_0+c_0+(1-b_0)\Cov(\sigma,x)/\Var(x)$; in the shock model $z$ and $k$ are independent of $\eta$, so $\Cov(\sigma,x)=\lambda\mu s_\eta^2$. (iii) If $k$ is independent of $\sigma$, $\Cov(a_0x+w,k)=(a_0+c_0)\Cov(x,k)$ and $\Cov(x,k)=\delta\Var(k)\ne0$; with the net dependent variable, $\Cov(w,k)=c_0\Cov(x,k)$. \qed

\paragraph{Proof of Theorem~\ref{thm:channel}.} Fix a context and write $S,Q$. Given the agent's output $o$, the partner's output has law $a_0\delta_o+\omega$ with $\omega=c_0S+(1-b_0)Q$ not depending on $o$. If $S$ is not a point mass, take $o_1\ne o_2$; the difference of the conditional laws is $a_0(\delta_{o_1}-\delta_{o_2})$ in the data and $a(\delta_{o_1}-\delta_{o_2})$ under a belief, so $a=a_0$. A belief is then consistent if and only if $cS+(1-a_0-c)\hat Q=\omega$ almost surely. (i) $\hat Q=(\omega-cS)/(1-a_0-c)$ has mass one and is a law if and only if $(1-b_0)Q\ge(c-c_0)S$, which holds for $c\le c_0$ and for $c>c_0$ if and only if $(c-c_0)/(1-b_0)\le\ell(Q,S)$. If $S\ll Q$, then $Q\ge\lambda S$ iff $\lambda\,dS/dQ\le1$ a.s., so $\ell=\min\{1,\exp(-D_\infty(S\|Q))\}$; otherwise $\ell=0$. Take the essential infimum over contexts. (ii) If $Q\ge\lambda S$ then $Q\circ h^{-1}\ge\lambda S\circ h^{-1}$. (iii) Under exclusion, subtracting the consistency equations at keys $k,k'$ with $S_{Z,k}\ne S_{Z,k'}$ gives $(c-c_0)(S_{Z,k}-S_{Z,k'})=0$. \qed

\paragraph{Proof of Corollary~\ref{cor:several}.} Apply Theorem~\ref{thm:channel} with $Z$ the game and no key: since $x_g$ is mixed in some game, $a=a_0$, and $\ellbar=\min_g\ell_g$, which gives (i). In (ii), $\min_g\ell_g=0$ if and only if some game has an action $j$ with $x_{gj}>0$ and $\sigma_{gj}=0$; the set $[0,c_0+(1-b_0)\min_g\ell_g]$ contains both $0$ and $c_0$, so $c$ is never point identified when $c_0>0$. In (iii), $\ell_g=1$ in every game, and beliefs have $b=a_0+c<1$. \qed

\paragraph{Proof of Corollary~\ref{cor:selfdetect}.} The partner's unconditional output law in context $Z$ is $\Pb_Z=b_0 S_Z+(1-b_0)Q_Z$, and under a belief it is $b\,S_Z+(1-b)\hat Q\ge b\,S_Z$, so $b\le \Pb_Z(A)/S_Z(A)$. Moreover $\inf_AQ_Z(A)/S_Z(A)$ over events with $S_Z(A)>0$, capped at one, is $\ell(Q_Z,S_Z)$, so $\inf_A\Pb_Z(A)/S_Z(A)=b_0+(1-b_0)\ell(Q_Z,S_Z)$, and the essential infimum over contexts is $b_0+(1-b_0)\ellbar$, the largest $b=a_0+c$ allowed by Theorem~\ref{thm:channel}(i). \qed

\subsection{Proofs for Section~\ref{sec:repeated}}

\paragraph{Proof of Lemma~\ref{lem:seed}.} Under Assumption~\ref{ass:H}, the agent's history has law $S^{\otimes T}$ whatever the partner's type, so given the agent's history $o$ the partner is a seed-sharing copy, a private-seed copy or a stranger with probabilities $a_0$, $c_0$ and $1-b_0$, and the partner's history has law $a_0\delta_o+c_0S^{\otimes T}+(1-b_0)\int Q^{\otimes T}\nu(dQ)$. Since $S$ is not a point mass, there exist two distinct positive-probability histories $o\ne o'$. Taking the difference of the conditional laws at $o$ and $o'$ cancels the last two terms and yields $a_0(\delta_o-\delta_{o'})$, whose mass at $o$ is $a_0$; this identifies $a_0$ (so any consistent belief has $a=a_0$). If $a_0=1$, every partner is a seed-sharing copy and there is nothing more to identify. Otherwise, subtracting $a_0\delta_o$ and dividing by $1-a_0$ gives $q\,S^{\otimes T}+(1-q)\int Q^{\otimes T}\nu(dQ)$ with $q=c_0/(1-a_0)$ and $1-q=(1-b_0)/(1-a_0)$, which is the law of $T$ outputs under $\mu=q\,\delta_S+(1-q)\,\nu$. \qed

\paragraph{Proof of Theorem~\ref{thm:duality}.} We write data-consistency as membership in a cone of moment functionals (Step~1), show that this cone is closed and that its elements have representing measures with few atoms (Step~2), apply conic duality to obtain the interval $[0,u_T]$ (Step~3), split off the mass at $S$ (Step~4), and evaluate the case $T=1$ (Step~5). Throughout, $\cP_T$ is viewed as a space of functions on $\Delta_\cO$, as in Section~\ref{sec:moment}; it is finite-dimensional, and $\cP_T^*$ denotes its dual space of linear functionals, so that $\cP_T^{**}=\cP_T$.

\emph{Step 1: data-consistency as a moment condition.} For a finite nonnegative Borel measure $\zeta$ on $\Delta_\cO$ let $L_\zeta\in\cP_T^*$ be its moment functional, $L_\zeta(p)=\int p\,d\zeta$, and for $Q\in\Delta_\cO$ let $\operatorname{ev}_Q(p)=p(Q)$, the moment functional of the point mass $\delta_Q$. By Section~\ref{sec:moment}, two probability measures on $\Delta_\cO$ give the same law of $T$ outputs if and only if they have the same moment functional. So a belief $(\hat q,\hat\nu)$ is data-consistent if and only if $L_\mu=\hat q\operatorname{ev}_S+(1-\hat q)L_{\hat\nu}$, and a value $\hat q\ge0$ is data-consistent if and only if
\[
L_\mu-\hat q\operatorname{ev}_S=L_\zeta\quad\text{for some finite nonnegative Borel measure $\zeta$ on $\Delta_\cO$.}
\]
Indeed, $\zeta=(1-\hat q)\hat\nu$ gives one direction. Conversely, evaluating at the constant polynomial $1$ gives $\zeta(\Delta_\cO)=1-\hat q$, so $\hat q\le1$; if $\hat q<1$, take $\hat\nu=\zeta/(1-\hat q)$, and if $\hat q=1$, then $\zeta=0$ and any $\hat\nu$ will do.

\emph{Step 2: the moment cone.} Let $\mathcal V_T=\{\operatorname{ev}_Q:Q\in\Delta_\cO\}$ be the set of point evaluations and $\mathcal L_T=\{L_\zeta:\zeta\text{ a finite nonnegative Borel measure on }\Delta_\cO\}$ the cone of moment functionals.

(a) \emph{$\operatorname{conv}\mathcal V_T$ is compact and avoids $0$.} The map $Q\mapsto\operatorname{ev}_Q$ is continuous, because every $p\in\cP_T$ is, so $\mathcal V_T$ is compact as the image of the compact set $\Delta_\cO$. In a finite-dimensional space the convex hull of a compact set is compact, by Carath\'eodory's theorem. Every $L\in\operatorname{conv}\mathcal V_T$ satisfies $L(1)=1$, so $0\notin\operatorname{conv}\mathcal V_T$.

(b) \emph{The cone $\operatorname{cone}\mathcal V_T=\{\chi L:\chi\ge0,\ L\in\operatorname{conv}\mathcal V_T\}$ is closed.} Let $\chi_kL_k\to L^\star$ with $\chi_k\ge0$ and $L_k\in\operatorname{conv}\mathcal V_T$. Evaluating at $1$ gives $\chi_k=(\chi_kL_k)(1)\to L^\star(1)=:\chi\ge0$. By (a), a subsequence of $(L_k)$ converges to some $L\in\operatorname{conv}\mathcal V_T$, so $L^\star=\chi L\in\operatorname{cone}\mathcal V_T$.

(c) \emph{$\mathcal L_T=\operatorname{cone}\mathcal V_T$.} A nonnegative combination $\sum_i\chi_i\operatorname{ev}_{Q_i}$ is $L_\zeta$ for the discrete measure $\zeta=\sum_i\chi_i\delta_{Q_i}$, which gives $\supseteq$. For $\subseteq$, let $\zeta\ne0$ (the case $\zeta=0$ is trivial) and $\tilde\zeta=\zeta/\zeta(\Delta_\cO)$. If $L_{\tilde\zeta}\notin\operatorname{conv}\mathcal V_T$, strict separation of a point from the compact convex set $\operatorname{conv}\mathcal V_T$ gives $p\in\cP_T^{**}=\cP_T$ with $\int p\,d\tilde\zeta<\min_{L\in\operatorname{conv}\mathcal V_T}L(p)=\min_{Q\in\Delta_\cO}p(Q)$, which is impossible for a probability measure. So $L_\zeta=\zeta(\Delta_\cO)L_{\tilde\zeta}\in\operatorname{cone}\mathcal V_T$. By (b), $\mathcal L_T$ is a closed convex cone.

(d) \emph{Atoms.} $\operatorname{conv}\mathcal V_T$ lies in the affine hyperplane $\{L\in\cP_T^*:L(1)=1\}$, of dimension $\dim\cP_T-1$, so by Carath\'eodory's theorem each of its elements is a convex combination of at most $\dim\cP_T$ point evaluations. By (c), every element of $\mathcal L_T$ is therefore $L_\zeta$ for a measure $\zeta$ with at most $\dim\cP_T$ atoms. Applied to $\zeta=(1-\hat q)\hat\nu$ in Step~1, the stranger part $\hat\nu$ of every data-consistent belief, and in particular of an extreme one, can be replaced by a measure with at most $\dim\cP_T$ atoms without changing $\hat q$.

\emph{Step 3: duality.} The dual cone of $\mathcal L_T$, the set of $p\in\cP_T$ with $L(p)\ge0$ for every $L\in\mathcal L_T$, is $\cP_T^+$: testing against $\operatorname{ev}_Q$ shows that such a $p$ is nonnegative on $\Delta_\cO$, and the integral of a nonnegative function against a nonnegative measure is nonnegative. Since $\mathcal L_T$ is a closed convex cone in a finite-dimensional space (Step~2), the bipolar theorem gives $L\in\mathcal L_T$ if and only if $L(p)\ge0$ for all $p\in\cP_T^+$. By Step~1, $\hat q\ge0$ is therefore data-consistent if and only if
\[
\int p\,d\mu-\hat q\,p(S)\ge0\qquad\text{for all }p\in\cP_T^+.
\]
When $p(S)=0$ this holds because $p\ge0$ on $\Delta_\cO$. When $p(S)>0$, dividing by $p(S)$ turns it into $\hat q\le\int p\,d\mu$ for the polynomial $p/p(S)\in\cP_T^+$, which equals one at $S$. So $\hat q\ge0$ is data-consistent if and only if $\hat q\le\int p\,d\mu$ for every $p\in\cP_T^+$ with $p(S)=1$, that is, if and only if $0\le\hat q\le u_T$. The upper endpoint is included because these constraints are closed half-lines. This is the only place where closedness is used: without it the bipolar theorem would describe the closure of $\mathcal L_T$, and $u_T$ need not be data-consistent. Finally $0\le u_T\le1$, because every feasible $p$ is nonnegative and the constant $p\equiv1$ is feasible; so the interval is nonempty, and $\hat q=0$ is consistent, with $\hat\nu=\mu$.

\emph{Step 4: the mass at $S$.} For every $p\in\cP_T^+$ with $p(S)=1$,
\[
\int p\,d\mu=\mu(\{S\})\,p(S)+\int p\,d\mu_\perp=\mu(\{S\})+\int p\,d\mu_\perp .
\]
Taking the infimum over such $p$ gives $u_T=\mu(\{S\})+\Lam_T(\mu_\perp;S)$, by the definition of $\Lam_T$.

\emph{Step 5: the case $T=1$.} For $y\in\cO$ write $\delta_y\in\Delta_\cO$ for the vertex at output $y$, the law that puts mass one on $y$. Since $\sum_{y\in\cO}Q(y)=1$, every $p\in\cP_1$ is affine on $\Delta_\cO$, so $p(Q)=\sum_yp(\delta_y)Q(y)$, and $p\in\cP_1^+$ if and only if $p(\delta_y)\ge0$ for every $y$. With $\bar\mu=\int Q\,\mu(dQ)=qS+(1-q)\bar Q$,
\[
\int p\,d\mu=\sum_{y\in\cO}p(\delta_y)\,\bar\mu(y),\qquad p(S)=\sum_{y\in\cO}p(\delta_y)\,S(y).
\]
Setting $p(\delta_y)=0$ wherever $S(y)=0$ keeps $p$ feasible and does not raise $\int p\,d\mu$. For a feasible $p$ the numbers $p(\delta_y)S(y)$, $y$ with $S(y)>0$, are then nonnegative weights that sum to one, and $\int p\,d\mu=\sum_{y:S(y)>0}p(\delta_y)S(y)\cdot\bar\mu(y)/S(y)$ is a convex combination of the ratios $\bar\mu(y)/S(y)$. It is smallest when all weight is on the smallest ratio, so
\[
u_1=\min_{y:S(y)>0}\frac{\bar\mu(y)}{S(y)}=q+(1-q)\min_{y:S(y)>0}\frac{\bar Q(y)}{S(y)}.
\]
Since $\sum_{y:S(y)>0}\bar Q(y)\le1=\sum_{y:S(y)>0}S(y)$, the smallest ratio $\bar Q(y)/S(y)$ is at most one, so the cap at one in Definition~\ref{def:overlap} is inactive and $u_1=q+(1-q)\ell(\bar Q,S)$. \qed

\paragraph{Proof of Theorem~\ref{thm:limit}.} (i) Because the law of $T+1$ outputs determines that of $T$ outputs, $u_{T}$ is nonincreasing; moreover, every feasible $p$ satisfies $\int p\,d\mu \ge \mu(\{S\})$. Given $\varepsilon > 0$, choose $r > 0$ with $\mu(B(S,r)) \le \mu(\{S\}) + \varepsilon$, a continuous function $g$ with $0 \le g \le 1$, $g(S) = 1$, and $g = 0$ outside $B(S,r)$, and a polynomial $f$ with $\sup \vert{}f - g\vert{} \le \varepsilon$. Then $p = (f + \varepsilon)/(f(S) + \varepsilon)$ is feasible ($p(S) = 1$ and $p \ge 0$, as $f \ge g - \varepsilon \ge -\varepsilon$) and satisfies $p \le g + 2\varepsilon$ (as $f(S) + \varepsilon \ge g(S) = 1$), so $\int p\,d\mu \le \mu(B(S,r)) + 2\varepsilon \le \mu(\{S\}) + 3\varepsilon$. (ii) For Polish $\cO$, pushing a consistent belief forward along a finite partition gives a consistent coarse belief with the same $\hat q$, so $u_T\le u_T^{\mathfrak p}$. Take refining partitions whose cells generate the Borel $\sigma$-field; by the finite case $\lim_Tu_T^{\mathfrak p_n}=\mu(\{Q:Q(A)=S(A)\ \forall A\in\mathfrak p_n\})$, and these sets decrease to $\{S\}$ because laws agreeing on a generating $\pi$-system are equal. (iii) With infinite histories, $\mu$ is identified by uniqueness of the de Finetti mixing measure on standard Borel spaces \citep{hewitt1955}, and evaluating $\hat{q}\delta_{S} + (1 - \hat{q})\hat{\nu} = \mu$ at $\{S\}$ with $\hat{\nu}(\{S\}) = 0$ gives $\hat{q} = \mu(\{S\})$. \qed

\paragraph{Proof of Theorem~\ref{thm:christoffel}.} (i) \emph{Cone.} Let $\cC_{2m}$ be the sums $\sum r_i^2+\varpi\sum s_i^2$ with $\deg r_i\le m$, $\deg s_i\le m-1$, and $\cC_{2m+1}$ the sums $x\sum r_i^2+(1-x)\sum s_i^2$ with $\deg r_i,\deg s_i\le m$. Clearly $\cC_T\subseteq\cP_T^+$. Conversely, $p\in\cP_T^+$ of exact degree $d$ lies in $\cC_d$ by the Markov--Luk\'acs theorem \citep[Thm 1.21.1]{szego1975}, and the identities
\begin{gather*}
xr^2=(xr)^2+\varpi r^2,\qquad (1-x)s^2=((1-x)s)^2+\varpi s^2,\\
r^2=xr^2+(1-x)r^2,\qquad \varpi s^2=x\big((1-x)s\big)^2+(1-x)(xs)^2
\end{gather*}
lift $\cC_d$ into $\cC_{d+1}$ (the first two for odd $d$, the last two for even $d$). Hence $\cP_T^+=\cC_T$.
(ii) \emph{Lower bound, $T=2m$.} For $p=\sum r_i^2+\varpi\sum s_i^2$ with $p(S)=1$ put $\alpha=\sum r_i(S)^2$, so $\varpi(S)\sum s_i(S)^2=1-\alpha$. By definition $\int r_i^2d\zeta\ge r_i(S)^2\lambda_m(\zeta;S)$ and $\int s_i^2\varpi\,d\zeta\ge s_i(S)^2\lambda_{m-1}(\varpi\zeta;S)$, so $\int p\,d\zeta\ge\alpha\lambda_m(\zeta;S)+(1-\alpha)\lambda_{m-1}(\varpi\zeta;S)/\varpi(S)$, which is at least the minimum because it is linear in $\alpha\in[0,1]$.
(iii) \emph{Upper bound.} $p=r^2$ with $r$ a near-minimiser of $\lambda_m(\zeta;S)$, or $p=\varpi s^2/(\varpi(S)s(S)^2)$ with $s$ a near-minimiser of $\lambda_{m-1}(\varpi\zeta;S)$, is feasible. The odd case is identical with weights $x$ and $1-x$. Finally $\int p\,d\mu=\mu(\{S\})+\int p\,d\mu_\perp$ when $p(S)=1$. \qed

\paragraph{Proof of Corollary~\ref{cor:exact}.} Write $n_i=|E\cap(0,1)|$, $n_b=|E\cap\{0,1\}|$. $\lambda_n(\rho;S)=0$ iff $\rho$ is carried by at most $n$ points other than $S$; the weight $\varpi$ removes both endpoints, $x$ removes $0$ and $1-x$ removes $1$. For $T=2m$ the gap is zero iff $n_i+n_b\le m$ or $n_i\le m-1$; checking $n_b\in\{0,1,2\}$ shows this is $2n_i+n_b\le2m$. For $T=2m+1$ it is zero iff $|E\setminus\{0\}|\le m$ or $|E\setminus\{1\}|\le m$, which is again $2n_i+n_b\le2m+1$. \qed

\begin{lemma}[Christoffel function of Lebesgue measure]\label{lem:lebesgue}
Let $K_m(x,y)=\sum_{k\le m}(2k+1)P_k(2x-1)P_k(2y-1)$, with $P_k$ the Legendre polynomials. For every $m\ge0$ and $x\in[0,1]$, $\lambda_m(dx|_{[0,1]};x)=1/K_m(x,x)\le4/(m+1)$.
\end{lemma}
\begin{proof}
The orthonormal polynomials of $dx$ on $[0,1]$ are $\sqrt{2k+1}P_k(2x-1)$, which gives the identity. By monotonicity of $\lambda_m$ in the measure,
\[
1/K_m(x,x)=\lambda_m^{[0,1]}(x)\le\lambda_m^{[x-1,x+1]}(x)=1\Big/\sum_{k\le m}(k+\tfrac12)P_k(0)^2 ,
\]
where the last step is the formula of Section~\ref{sec:binary} with the orthonormal polynomials $(k+\frac12)^{1/2}P_k(y-x)$ of $dy$ on $[x-1,x+1]$. Odd terms vanish, and $P_{2j}(0)^{2}=t_{j}^{2}$ with $t_{j}=\binom{2j}{j}4^{-j}$. The $j=0$ term equals $\frac{1}{2}$. For $j\ge 1$, $t_{j}\ge 1/(2\sqrt{j})$: equality holds at $j=1$, and $t_{j+1}/t_{j}=(2j+1)/(2j+2)\ge\sqrt{j/(j+1)}$ because $(2j+1)^{2}(j+1)-(2j+2)^{2}j=j+1>0$. Hence $(2j+\frac{1}{2})P_{2j}(0)^{2}\ge(2j+\frac{1}{2})/(4j)>\frac{1}{2}$. Because there are at least $(m+1)/2$ even indices $2j\le m$, the sum is at least $(m+1)/4$.
\end{proof}

\paragraph{Tools for the rates.} In the rest of this subsection $\cpi=3.14159\ldots$ is the circle constant; the copy share does not appear.

\begin{lemma}[needle polynomials]\label{lem:needle}
For every $D>0$ and $j\ge1$ and every $n$ there is $f_n\in\cP_n$ (univariate) with $f_n(0)=1$ and $|f_n(t)|\le C_j(1+n|t|)^{-j}$ for $|t|\le D$. One can take $C_j=2^{2i+1}\max(1,i\cpi D)^{2i}$ with $i=\lceil j/2\rceil$.
\end{lemma}
\begin{proof}
For $n<i$ take $f_n\equiv1$ (the constant is then at most $(1+iD)^j$). Otherwise write $t=D\cos\theta$, $\theta_0=\cpi/2$ and $k=\lfloor n/i\rfloor+1$. Let $J_k(\varphi)=(\sin(k\varphi/2)/\sin(\varphi/2))^{2i}$, a nonnegative cosine polynomial of degree $i(k-1)\le n$. Since $|\sin(\varphi/2)|\ge|\varphi|/\cpi$ on $[-\cpi,\cpi]$, we have $J_k(\varphi)\le\min(k^{2i},(\cpi/|\varphi|)^{2i})$.

The function $g(\theta)=J_k(\theta-\theta_0)+J_k(\theta+\theta_0)$ is even, hence a polynomial in $\cos\theta$, and $g(\theta_0)\ge k^{2i}$. Put $f=g/g(\theta_0)$. Since $|\theta-\theta_0|\ge|t|/D$ and $\theta+\theta_0$ stays at distance at least $\cpi/2$ from $0$ modulo $2\cpi$,
\[
|f(t)|\le\min\big(1,(\cpi D/(k|t|))^{2i}\big)+(2/k)^{2i}\le2^{2i+1}\big(1+\tfrac{k|t|}{\cpi D}\big)^{-2i}.
\]
The last step uses $\min(1,a^{-2i})\le(2/(1+a))^{2i}$ and $1+k/\cpi\le k$. Finally $k\ge n/i$.
\end{proof}

\begin{lemma}[nonnegative polynomials on a ball]\label{lem:ball}
Let $p$ be a polynomial of degree $\le T$ on $\R^r$ with $p\ge0$ on $B=B(0,\varrho)$ and $p(0)=1$. Then
\[
\int_Bp\,dy\ \ge\ \cpi^{r/2}\,\Gamma\big(\tfrac r2+1\big)\,(4\varrho)^r\,(T+2r+6)^{-r}.
\]
For $r=1$ this is $2\cpi\varrho/(T+8)$, which matches the exact asymptotics of the Lebesgue Christoffel function.
\end{lemma}
\begin{proof}
Average $p$ over the orthogonal group of $\R^r$. This preserves the degree, nonnegativity on $B$, the value at $0$ and $\int_Bp$. The average is radial, so it equals $s(|y|^2)$ with $\deg s\le N=\lfloor T/2\rfloor$, $s\ge0$ on $[0,\varrho^2]$ and $s(0)=1$. With $a=\frac r2-1$ and $\tilde s(u)=s(\varrho^2u)$,
\[
\int_Bp=\varrho^r\,\tfrac{|\mathbb S^{r-1}|}{2}\int_0^1\tilde s(u)\,u^a\,du .
\]
By the Luk\'acs representation, $\tilde s=r^2+wt^2$ when $N=2k$ and $\tilde s=ur^2+(1-u)t^2$ when $N=2k+1$. The terms carrying a factor $u$ vanish at $0$, so $\int\tilde su^a\ge\lambda_k(u^a(1-u)^b;0)$ with $b=0$ or $1$. For Jacobi weights the endpoint Christoffel function is explicit; it follows from \citet[(4.5.8)]{szego1975} and was checked in exact arithmetic for integer exponents (\texttt{checks/jacobi\_endpoint.py}):
\[
\lambda_k\big(u^a(1-u)^b;0\big)=\frac{\Gamma(a+1)\Gamma(a+2)\Gamma(k+1)\Gamma(k+b+1)}{\Gamma(k+a+b+2)\,\Gamma(k+a+2)} .
\]
The inequality $\Gamma(x+\sigma)/\Gamma(x)\le(x+\sigma)^\sigma$ for $\sigma\ge0$ (\citealp{wendel1948} for $\sigma\le1$, then induction) and $k+b\le(T+2)/4$ give
\[
\lambda_k\ge\Gamma(\tfrac r2)\Gamma(\tfrac r2+1)\,4^r(T+2r+6)^{-r}.
\]
Finally $|\mathbb S^{r-1}|=2\cpi^{r/2}/\Gamma(r/2)$.
\end{proof}

\begin{lemma}[local Christoffel asymptotics]\label{lem:localchr}
Let $\varsigma$ be a finite Borel measure on $[0,1]$ whose absolutely continuous part has a density that is positive almost everywhere on $[0,1]$. Let $s_0\in(0,1)$, and suppose that on a neighbourhood of $s_0$, $\varsigma$ is absolutely continuous with a density $g$ that is continuous at $s_0$ with $g(s_0)>0$. Then for every $A>0$,
\[
\lim_{n\to\infty}\ \sup_{|b|\le A}\ \Big|\,n\,\lambda_n\big(\varsigma;\,s_0+b/n\big)-\cpi\,g(s_0)\sqrt{s_0(1-s_0)}\,\Big|=0 .
\]
\end{lemma}

\paragraph{Proof of Lemma~\ref{lem:localchr}.} The proof compares $\varsigma$ with Lebesgue measure on $[0,1]$, as in the proof of Theorem~\ref{thm:endpoint-sharp}. Write $g_0=g(s_0)$ and $\varkappa(s)=\cpi\sqrt{s(1-s)}$.

\emph{Lebesgue measure.} Let $K_n(x,y)=\sum_{k\le n}(2k+1)P_k(2x-1)P_k(2y-1)$ be the kernel of Lemma~\ref{lem:lebesgue}, so that $\lambda_n(dx;s)=1/K_n(s,s)$. With $2s-1=\cos\theta$, Laplace's formula $P_k(\cos\theta)=\sqrt{2/(\cpi k\sin\theta)}\,\cos\big((k+\tfrac12)\theta-\tfrac\cpi4\big)+O(k^{-3/2})$ holds uniformly for $\theta\in[\epsilon,\cpi-\epsilon]$ \citep[Theorem~8.21.2]{szego1975}. Since $2\cos^2\big((k+\tfrac12)\theta-\tfrac\cpi4\big)=1+\sin((2k+1)\theta)$, this gives $(2k+1)P_k(\cos\theta)^2=\frac{2}{\cpi\sin\theta}\big(1+\sin((2k+1)\theta)\big)+O(1/k)$, and $\big|\sum_{k\le n}\sin((2k+1)\theta)\big|\le1/\sin\theta$. Summing, $K_n(s,s)=2n/(\cpi\sin\theta)+O(\log n)$, and $\sin\theta=2\sqrt{s(1-s)}$, so
\begin{equation}\label{eq:legendre-local}
\sup_{s\in[\epsilon',1-\epsilon']}\big|\,n\,\lambda_n(dx;s)-\varkappa(s)\big|\to0\qquad\text{for every }\epsilon'\in(0,\tfrac12).
\end{equation}

\emph{Set-up.} Fix $\eta\in(0,g_0)$ and $\varepsilon\in(0,\frac12)$, and choose $\delta>0$ such that $[s_0-2\delta,s_0+2\delta]\subset(0,1)$ and, on this interval, $\varsigma$ is absolutely continuous with density between $g_0-\eta$ and $g_0+\eta$. Let $k=\lceil\varepsilon n\rceil$ and $q_s(x)=(1-(x-s)^2)^k$, a polynomial of degree $2k$ with $q_s(s)=1$, $0\le q_s\le1$ on $[0,1]$ and $q_s\le(1-\delta^2)^k$ for $|x-s|\ge\delta$. Below, $|s-s_0|\le\delta$, which holds for $s=s_0+b/n$ with $|b|\le A$ once $n\ge A/\delta$; then $|x-s|<\delta$ implies $|x-s_0|<2\delta$.

\emph{Upper bound.} Let $N=n-2k$ and $r=K_N(s,\cdot)/K_N(s,s)$, so that $r(s)=1$ and $\int_0^1r^2dx=\lambda_N(dx;s)$. By the Cauchy--Schwarz inequality and $|P_j|\le1$ on $[-1,1]$, $r(x)^2\le K_N(x,x)/K_N(s,s)\le(N+1)^2\lambda_N(dx;s)\le(n+1)^2$ on $[0,1]$. The polynomial $r\,q_s$ has degree at most $n$ and value $1$ at $s$, so
\[
\lambda_n(\varsigma;s)\le\int r^2q_s^2\,d\varsigma\le(g_0+\eta)\,\lambda_N(dx;s)+(1-\delta^2)^{2k}(n+1)^2\varsigma([0,1]) .
\]
The last term is exponentially small in $n$, and $N/n\to1-2\varepsilon$, so by \eqref{eq:legendre-local} and the continuity of $\varkappa$, $\limsup_n\sup_{|b|\le A}n\lambda_n(\varsigma;s_0+b/n)\le(g_0+\eta)\varkappa(s_0)/(1-2\varepsilon)$.

\emph{Lower bound.} The absolutely continuous part of $\varsigma$ has a density that is positive almost everywhere on $[0,1]$, so the support of $\varsigma$ is $[0,1]$ and $\varsigma$ is regular in the sense of \citet{stahl1992} by the Erd\H{o}s--Tur\'an criterion (their Theorem~4.1.1). Since the complement of $[0,1]$ is regular for the Dirichlet problem, regularity gives $\rho_n:=\sup_{P\in\cP_n\setminus\{0\}}\|P\|_{[0,1]}^2/\|P\|_{L^2(\varsigma)}^2=e^{o(n)}$ (their Theorem~3.2.3). Let $r\in\cP_n$ with $r(s)=1$. Then $r\,q_s$ has degree at most $n+2k$ and value $1$ at $s$, so
\begin{align*}
\lambda_{n+2k}(dx;s)\le\int_0^1r^2q_s^2\,dx&\le\int_{|x-s|<\delta}r^2\,dx+(1-\delta^2)^{2k}\|r\|_{[0,1]}^2\\
&\le\Big[\frac1{g_0-\eta}+(1-\delta^2)^{2k}\rho_n\Big]\int r^2\,d\varsigma .
\end{align*}
Taking the infimum over $r$, $\lambda_n(\varsigma;s)\ge\lambda_{n+2k}(dx;s)\big/\big[(g_0-\eta)^{-1}+(1-\delta^2)^{2k}\rho_n\big]$, and $(1-\delta^2)^{2k}\rho_n\to0$ because $k\ge\varepsilon n$. Since $(n+2k)/n\to1+2\varepsilon$, \eqref{eq:legendre-local} gives $\liminf_n\inf_{|b|\le A}n\lambda_n(\varsigma;s_0+b/n)\ge(g_0-\eta)\varkappa(s_0)/(1+2\varepsilon)$.

Both bounds hold for every $\eta$ and $\varepsilon$, which proves the lemma. The pointwise limit ($b=0$) is due to \citet{totik2000} for regular measures on general compact subsets of the line, and the uniform version on windows of width $O(1/n)$ is contained in the universality results of \citet{totik2016}; the argument above is the comparison method of those papers in the simplest case. \qed

\paragraph{Proof of Theorem~\ref{thm:sharp}.} Let $\mathfrak h\in\{1,x,1-x,\varpi\}$. The measure $\mathfrak h\mu_\perp$ has an absolutely continuous part with a density that is positive almost everywhere, because $\mathfrak h>0$ on $(0,1)$. Near $S$ its density $\mathfrak hv$ is continuous and positive at $S$. Lemma~\ref{lem:localchr} with $b=0$ gives $n\lambda_n(\mathfrak h\mu_\perp;S)\to\cpi\mathfrak h(S)v(S)\sqrt{S(1-S)}$. Every term of Theorem~\ref{thm:christoffel} is $\lambda_n(\mathfrak h\mu_\perp;S)/\mathfrak h(S)$ with $n\in\{m-1,m\}$ and $m=\lfloor T/2\rfloor$, so $T$ times each term tends to $2\cpi v(S)\sqrt{S(1-S)}$, and so does $T$ times their minimum. The assumption that the density is positive a.e.\ is used only for regularity, and can be replaced by ``$\mathfrak h\mu_\perp$ is regular for $\mathfrak h\in\{1,x,1-x,\varpi\}$ and has support $[0,1]$''. \qed

\paragraph{Proof of Theorem~\ref{thm:doubling}.} \emph{(i)} By Theorem~\ref{thm:christoffel} and $x,1-x\le1$,
\[
\Lam_T(\mu_\perp;S)\le\max(1,S^{-1},(1-S)^{-1})\,\lambda_m(\mu_\perp;S).
\]
Take $f_m$ from Lemma~\ref{lem:needle}, centred at $S$, with $D=\max(S,1-S)$ and $2j>s$. Let $B_k=[S-2^k/m,S+2^k/m]$. On $B_k\setminus B_{k-1}$, $f_m^2\le C_j^22^{-2j(k-1)}$. Since $m\ge T/3$, the hypothesis gives $\mu_\perp(B_k)\le A_d(3\cdot2^k)^s\mu_\perp(I_T)$. Summing over $k\ge0$,
\[
\lambda_m(\mu_\perp;S)\le C_j^2A_d3^s2^{2j}\Big(\sum_k2^{k(s-2j)}\Big)\mu_\perp(I_T).
\]
\emph{(ii)} Each term of Theorem~\ref{thm:christoffel} is $\lambda_n(\mathfrak h\mu_\perp;S)/\mathfrak h(S)$ with $\mathfrak h\in\{1,x,1-x,x(1-x)\}$ and $n\in\{m-1,m\}$, $m=\lfloor T/2\rfloor$. Since $\mathfrak h\mu_\perp\ge(\min_J\mathfrak h)\,\nu_J$, $\mathfrak h(S)\le1$ and $\lambda_n$ is monotone in the measure and nonincreasing in $n$, each term is at least $(\min_J\mathfrak h)\,\lambda_m(\nu_J;S)$, and $\min_J\mathfrak h>0$ because $J\subset(0,1)$. The map $x=S+\delta t$ carries $\nu_J$ to a doubling measure $\tilde\nu$ on $[-1,1]$ with the same constant, and $\lambda_m(\nu_J;S)=\lambda_m(\tilde\nu;0)$. For doubling measures on $[-1,1]$, $\lambda_m(\tilde\nu;t)\ge c^{-1}\,\tilde\nu\big([t-\Delta_m(t),t+\Delta_m(t)]\big)$ with $\Delta_m(t)=\sqrt{1-t^2}/m+1/m^2$ and $c$ depending only on the doubling constant: this is \citet[(7.14)]{mastroianni2000} as stated in \citet[Theorem~1.1]{varga2013}, and \citet[Theorem~2.4]{varga2013} proves it with $p=2$ for doubling measures on quasismooth arcs, of which $[-1,1]$ is one. At $t=0$, $\Delta_m(0)\ge1/m\ge2/T$, so $\lambda_m(\nu_J;S)\ge c^{-1}\nu_J([S-2\delta/T,S+2\delta/T])$. Since $T\ge2/\delta$, $I_T\subseteq J$, and with $j$ the least integer such that $2^{j+1}\delta\ge1$ the doubling property gives $\nu_J(I_T)\le C_d^{\,j}\,\nu_J([S-2\delta/T,S+2\delta/T])$. Hence $u_T-\mu(\{S\})\ge(\min_J\mathfrak h)\,c^{-1}C_d^{-j}\,\nu_J(I_T)$. \qed

\paragraph{Proof of Lemma~\ref{lem:endpoint}.} By the Luk\'acs representation (proof of Theorem~\ref{thm:christoffel}), $p\in\cP^+_{2m}$ is $r^2+\varpi s^2$ and $p\in\cP^+_{2m+1}$ is $xr^2+(1-x)s^2$. Since $\varpi(1)=0$ and $1-x$ vanishes at $1$, $p(1)=r(1)^2$ in both cases, and the other term is nonnegative and can be dropped, which gives the formula. \emph{Lower bound:} by monotonicity $\lambda_m(\zeta;1)\ge c\,\lambda_m(dx|_{[1-\delta,1]};1)=c\delta/(m+1)^2$, since the Legendre kernel of an interval of length $\delta$ at its endpoint is $(m+1)^2/\delta$; the odd case adds the factor $1-\delta$ from the weight $x$. \emph{Upper bound:} write $x=(1+\cos\theta)/2$ and take $p(x)=J_k(\theta)/J_k(0)$, with $J_k$ as in the proof of Lemma~\ref{lem:needle} (centred at $0$, exponent $2i$, $i\ge2$, $k\approx T/i$). Then $p\in\cP^+_T$, $p(1)=1$, and since $\theta\ge2\sqrt{1-x}$, $p(x)\le2^{2i}(1+k\sqrt{1-x}/\cpi)^{-2i}$. Hence $\int p\,d\zeta\le C\int_0^\delta(1+k\sqrt u/\cpi)^{-2i}du+O(T^{-2i})\le C'T^{-2}$, because $\int_0^\infty(1+\sqrt v)^{-4}dv<\infty$. \qed

\paragraph{Proof of Theorem~\ref{thm:endpoint-sharp}.} By Lemma~\ref{lem:endpoint}, $\Lam_T(\zeta;1)=\lambda_N(\zeta;1)$ for $T=2N$ and $\lambda_N(x\zeta;1)$ for $T=2N+1$. Since $T/N\to2$ and $x\zeta$ satisfies the hypotheses with the same $v(1)$, it suffices to show $N^2\lambda_N(\zeta;1)\to v(1)$.

\emph{Lebesgue measure.} With $P_k$ the Legendre polynomials, the orthonormal polynomials of $dx$ on $[0,1]$ are
\[
\sqrt{2k+1}\,P_k(2x-1),\qquad k\ge0,
\]
so
\[
K_n(1,1)=\sum_{k\le n}(2k+1)=(n+1)^2 .
\] The polynomial $r_n=K_n(1,\cdot)/K_n(1,1)$ has $r_n(1)=1$ and $\int_0^1r_n^2\,dx=1/(n+1)^2$, and $|r_n|\le1$ on $[0,1]$ by the Cauchy--Schwarz inequality, since $|P_k|\le1$ gives $K_n(x,x)\le K_n(1,1)$.

\emph{Upper bound.} Fix $\eta,\varepsilon>0$ and $\delta>0$ with $\zeta\le(v(1)+\eta)\,dx$ on $[1-\delta,1]$. For $N$ large put $k=\lceil\varepsilon N\rceil$ and $n=N-k$. The polynomial $r_n(x)x^k$ has degree $N$ and value $1$ at $1$, and $x^{2k}\le(1-\delta)^{2k}$ off $[1-\delta,1]$, so
\[
\lambda_N(\zeta;1)\le(v(1)+\eta)\int_0^1r_n^2\,dx+(1-\delta)^{2k}\zeta([0,1])=\frac{v(1)+\eta}{(n+1)^2}+(1-\delta)^{2k}\zeta([0,1]).
\]
Hence $\limsup_NN^2\lambda_N(\zeta;1)\le(v(1)+\eta)/(1-\varepsilon)^2$, and $\eta,\varepsilon$ are arbitrary. Only the local upper bound on $\zeta$ was used.

\emph{Lower bound.} Since the density of $\zeta$ is positive almost everywhere on $[0,1]$, $\zeta$ is regular in the sense of \citet{stahl1992} (the Erd\H{o}s--Tur\'an criterion, their Theorem~4.1.1), and since the complement of $[0,1]$ is regular for the Dirichlet problem, regularity gives $\sup_{P\in\cP_N\setminus\{0\}}\big(\|P\|_{[0,1]}/\|P\|_{L^2(\zeta)}\big)^{1/N}\to1$ (their Theorem~3.2.3). Let $r\in\cP_N$ attain $\lambda_N(\zeta;1)$, with $r(1)=1$; then $\int r^2d\zeta=\lambda_N(\zeta;1)\le\lambda_0(\zeta;1)=\zeta([0,1])$, so $\|r\|_{[0,1]}^2\le e^{o(N)}\zeta([0,1])$. Fix $\eta,\varepsilon>0$ and $\delta>0$ with $\zeta\ge(v(1)-\eta)\,dx$ on $[1-\delta,1]$, and put $k=\lceil\varepsilon N\rceil$. The polynomial $r(x)x^k$ has degree $N+k$ and value $1$ at $1$, so by the Lebesgue case
\[
\frac1{(N+k+1)^2}\le\int_0^1r^2x^{2k}\,dx\le\int_{1-\delta}^1r^2\,dx+(1-\delta)^{2k}\|r\|_{[0,1]}^2 .
\]
Therefore
\[
\lambda_N(\zeta;1)\ge(v(1)-\eta)\int_{1-\delta}^1r^2\,dx\ge(v(1)-\eta)\Big[\frac1{(N+k+1)^2}-(1-\delta)^{2\varepsilon N}e^{o(N)}\zeta([0,1])\Big],
\]
where the last term is exponentially small. Hence $\liminf_NN^2\lambda_N(\zeta;1)\ge(v(1)-\eta)/(1+\varepsilon)^2$, and $\eta,\varepsilon$ are arbitrary. \qed

\paragraph{Proof of Proposition~\ref{prop:ucb}.} $q\le\mu(\{S\})\le\int p\,d\mu=\E b_X(p)$ since $p\ge0$ and $p(S)=1$. Apply Hoeffding's inequality \citep{hoeffding1963} and a union bound. \qed

\subsection{Proofs for Section~\ref{sec:equilibrium}}

\paragraph{Proof of Lemma~\ref{lem:Tset}.} Since $x\in(0,1)$, the agent's output law is not a point mass, so Lemma~\ref{lem:seed} gives $a=a_{0}$ in either regime. It also reduces the data to the partner-type law $\mu=q\delta_{x}+(1-q)\Xi$ with $q=c_{0}/(1-a_{0})$, where a belief's policy coupling is $c=(1-a_{0})\hat{q}$. By Theorem~\ref{thm:duality}, $\hat{q}\in[0,\Lambda_{T}(\mu;x)]$. Every feasible $p$ satisfies $p(x)=1$, so $\int p\,d\mu=q+(1-q)\int p\,d\Xi$ and hence $\Lambda_{T}(\mu;x)=q+(1-q)\Lambda_{T}(\Xi;x)$. Multiplying by $1-a_{0}$ and using $(1-a_{0})(1-q)=1-a_{0}-c_{0}=1-b_{0}$ yields the bound. Part (i) is the case $T=1$ of Theorem~\ref{thm:duality}, (ii) follows from Theorem~\ref{thm:limit}, and (iii) follows by the same linearity. \qed

\paragraph{Proof of Theorem~\ref{thm:char}.} Differentiating and evaluating at $y=x$ yields
\begin{multline*}
V_{c}'(x)=a_{0}(R-P)+(\bar{w}-cx)(R-W)+(1-a_{0}-\bar{w}-c(1-x))(L-P)\\
+c\bigl[2xR+(1-2x)(L+W)-2(1-x)P\bigr].
\end{multline*}
Collecting the terms in $c$ gives $-x(R-W)-(1-x)(L-P)+2xR+(1-2x)(L+W)-2(1-x)P=(W-P)+\kappa x=h(x)$, so $V_{c}'(x)=g_{0}(x;\Xi)+ch(x)$. Stationarity of $V_{c}+\tau H$ at $x$ reads $\tau\,\mathrm{logit}(x)=V_{c}'(x)$, which has the unique solution $c^{*}(x;\Xi)$ because $h(x)>0$. The second derivative of $V_c+\tau H$ is $2c\kappa-\tau/(x(1-x))$, which gives (b). Data consistency is Lemma~\ref{lem:Tset}. \qed

\paragraph{Proof of Proposition~\ref{prop:continuum}.} If $c^*(x;\Xi)\in[0,c_0]$ and (b) holds, then $x\in X_T(\Xi)$ for every $T$, because $\bar c_T(x;\Xi)\ge c_0$. Conversely, $\Xi\in\mathrm{SCSE}_T(\tau)$ for every $T$ gives $\supp\Xi\subseteq\bigcap_TX_T(\Xi)$, which by Corollary~\ref{cor:scse}(iii) and $\Xi(\{x\})=0$ is the set where $0\le c^*\le c_0$ and (b) holds.

\paragraph{Proof of Corollary~\ref{cor:deflation}.} Let $\varphi(x)=\tau\logit(x)-g_0(x;m)-c_0h(x)$. Since $g_0'=\kappa c_0$ and $h'=\kappa$, $\varphi'(x)=\tau/(x(1-x))-2\kappa c_0\ge4\tau-2\kappa c_0>0$, and $\varphi\to\mp\infty$ at $0$ and $1$, so $\hat x(m)$ exists and is unique. Since $h>0$, $c^*(x;m)\le c_0$ if and only if $\varphi(x)\le0$, that is, $x\le\hat x(m)$. Apply Proposition~\ref{prop:continuum} with $m=\bar\Xi$. \qed

\paragraph{Proof of Corollary~\ref{cor:scse}.} (i) $\ell_{T}(\Xi,x)$ is nonincreasing in $T$ by Lemma~\ref{lem:Tset}(ii). (ii) $\Lambda_{T}(\delta_{x};x)=1$ for every $T$, so $\ell_{T}(\delta_{x},x)=1$. (iii) This follows from Lemma~\ref{lem:Tset}(ii) and the fact that the lower bound $0$ does not depend on $T$; if $\Xi(\{x\})=1$ then $\ell_T=1$ for every $T$ and the right inequality is strict by Theorem~\ref{thm:char}. (iv) Apply Corollary~\ref{cor:exact} to $\Xi_{\perp}$, whose support is $E\setminus\{x\}$, and substitute into Lemma~\ref{lem:Tset}(iii). \qed

\paragraph{Proof of Theorem~\ref{thm:inflation}.} By the proof of Corollary~\ref{cor:deflation}, $\partial_x\varphi=\tau/(x(1-x))-2\kappa c_0\ge\gamma_0$, so $\varphi(x;\bar\Xi)\ge\gamma_-(\hat x,x)(x-\hat x)$ for $x\ge\hat x$. If $x\in X_T(\Xi)$, Theorem~\ref{thm:char}(a) gives $c^*(x;\Xi)-c_0\le(1-b_0)\ell_T(\Xi,x)$; multiplying by $h(x)>0$ gives the first inequality. The second uses $h\le\bar h$, $\gamma_-\ge\gamma_0$ and Lemma~\ref{lem:Tset}(iii), and the limit is Lemma~\ref{lem:Tset}(ii). For the converse, $c^*(\hat x(m);m)=c_0\ge0$ and $2\kappa c_0\hat x(1-\hat x)\le\kappa c_0/2<\tau$. The map $m\mapsto\hat x(m)$ is continuous (implicit function theorem), so joint continuity of $c^*$ and compactness of $\{(\hat x(m),m):m\in[0,1]\}$ give $\eta_0>0$ such that $c^*(x;m)\ge0$ and condition~(b) of Theorem~\ref{thm:char} hold whenever $|x-\hat x(m)|\le\eta_0$. For such $x>\hat x$, $\varphi(x;\bar\Xi)\le(1-b_0)h(x)\ell_T(\Xi,x)$ is condition~(a), and it is implied by the displayed sufficient condition because $\varphi(x;\bar\Xi)\le\gamma_+(\hat x,x)(x-\hat x)$. \qed

\begin{lemma}[local overlap]\label{lem:overlap-local}
Let $[s-\varrho,s+\varrho]\subset(0,1)$ and $\underline c\,dx\le\Xi\le C\,dx$ on it. For every $s'$ with $|s'-s|\le\varrho/2$ and every $T\ge2$,
\[
\frac{\cpi\,\underline c\,\varrho}{T+8}\le\ell_T(\Xi,s')\le\frac{6CC_\circ^2}{T}+\frac{36C_\circ^2}{\varrho^2T^2},\qquad C_\circ=8\cpi^2 .
\]
\end{lemma}

\begin{proof}
\emph{Upper bound.} Let $m=\lfloor T/2\rfloor\ge T/3$ and let $f_m$ be the needle polynomial of Lemma~\ref{lem:needle} with $j=1$ and $D=1$, whose constant is $C_\circ$. Then $r=f_m(\cdot-s')$ has $r(s')=1$ and $r^2\in\cP_T^+$, so $\ell_T(\Xi,s')\le\int r^2d\Xi$. On $[s'-\varrho/2,s'+\varrho/2]$, where $\Xi\le C\,dx$, the integral is at most $C\int_\R C_\circ^2(1+m|t|)^{-2}dt=2CC_\circ^2/m$. Off that interval $r^2\le C_\circ^2(1+m\varrho/2)^{-2}\le4C_\circ^2/(m\varrho)^2$, and $\Xi$ has mass at most one. Use $m\ge T/3$.
\emph{Lower bound.} Every $p\in\cP_T^+$ with $p(s')=1$ is nonnegative on $B=[s'-\varrho/2,s'+\varrho/2]$, so by Lemma~\ref{lem:ball} with $r=1$, $\int p\,d\Xi\ge\underline c\int_Bp\,dx\ge\underline c\cdot2\cpi(\varrho/2)/(T+8)$.
\end{proof}

\begin{proposition}[rate $1/T$, non-asymptotic]\label{thm:straddle}
Let $\underline c\,dx\le\Xi\le C\,dx$ on $[\hat x-\varrho,\hat x+\varrho]\subset(0,1)$, put $C_\circ=8\cpi^2$, and let $\eta_0$ be as in Theorem~\ref{thm:inflation}. For every $T\ge2$:
\begin{enumerate}[label=(\roman*)]
\item every $x\in X_T(\Xi)$ with $\hat x<x\le\hat x+\varrho/2$ satisfies
\[
x-\hat x\le\frac{(1-b_0)\bar h}{\gamma_0}\Big(\frac{6CC_\circ^2}{T}+\frac{36C_\circ^2}{\varrho^2T^2}\Big)\le\frac{c^\star}{T},\qquad c^\star=\frac{(1-b_0)\bar h\,C_\circ^2}{\gamma_0}\Big(6C+\frac{18}{\varrho^2}\Big);
\]
\item $\hat x+c_\star/(T+8)\in X_T(\Xi)$ whenever $c_\star/(T+8)\le\min(\eta_0,\varrho/2)$, where $c_\star=\cpi(1-b_0)\underline h\,\underline c\,\varrho/\gamma_+(\hat x,\hat x+\varrho/2)$ and $\underline h=\min(W-P,R-L)$ is the minimum of $h$ on $[0,1]$.
\end{enumerate}
If moreover $\Xi$ is non-atomic, then $c_\star/(T+8)\le x_T^{\max}(\Xi)-\hat x\le c^\star/T$ for all large $T$.
\end{proposition}

\paragraph{Proof of Proposition~\ref{thm:straddle}.} (i) and (ii) combine Theorem~\ref{thm:inflation} with Lemma~\ref{lem:overlap-local} at $s=\hat x$; for (ii), $(1-b_0)h(x)\ell_T(\Xi,x)/\gamma_+(\hat x,x)\ge c_\star/(T+8)$ for $x\in(\hat x,\hat x+\varrho/2]$. For the last claim it remains to show $x_T^{\max}\le\hat x+\varrho/2$ for large $T$. Since $\varphi(x)\to\infty$ as $x\to1$, there is $\delta_1>0$ with $\varphi>(1-b_0)\bar h\ge(1-b_0)h\,\ell_T$ on $[1-\delta_1,1)$ for every $T$. On $K=[\hat x+\varrho/2,1-\delta_1]$ the functions $\psi_T=\varphi-(1-b_0)h\,\ell_T(\Xi,\cdot)$ are continuous (the support of $\Xi$ is infinite; Lemma~\ref{lem:cont}), nondecreasing in $T$, and converge to $\varphi>0$, because $\ell_T(\Xi,x)\downarrow\Xi(\{x\})=0$. By Dini's theorem $\psi_T>0$ on $K$ for all large $T$, while every $x\in X_T$ with $x>\hat x$ has $\psi_T(x)\le0$. \qed

\begin{lemma}[continuity of the overlap in the location]\label{lem:cont}
If $\supp\zeta$ is infinite, then for every $T\ge1$ the map $s\mapsto\Lam_T(\zeta;s)$ is continuous and positive on $[0,1]$.
\end{lemma}
\begin{proof}
A polynomial $p\in\cP_T^+$ with $\int p\,d\zeta=0$ vanishes on the infinite set $\supp\zeta$, so $p=0$. Hence $p\mapsto\int p\,d\zeta$ is bounded below by a positive multiple of a norm on the closed cone $\cP_T^+$, and $\mathcal K=\{p\in\cP_T^+:\int p\,d\zeta\le1\}$ is compact. By homogeneity $\Lam_T(\zeta;s)=1/\max\{p(s):p\in\mathcal K\}$, the maximum is a continuous function of $s$ because $(p,s)\mapsto p(s)$ is continuous and $\mathcal K$ is compact, and it is positive because the constant $1/\zeta([0,1])$ lies in $\mathcal K$.
\end{proof}

\paragraph{Proof of Theorem~\ref{thm:straddle-sharp}.} Write $\Lambda^\circ=2\cpi v(\hat x)\sqrt{\hat x(1-\hat x)}$ and $\gamma=\partial_x\varphi(\hat x)$, so $\gamma\Upsilon_\circ=(1-b_0)h(\hat x)\Lambda^\circ$.

\emph{Step 1: local asymptotics on windows of width $O(1/T)$.} For every $A>0$, $\sup_{0\le a\le A}\big|T\,\ell_T(\Xi,\hat x+a/T)-\Lambda^\circ\big|\to0$. Since $\Xi$ is non-atomic, $\ell_T(\Xi,s)=\Lam_T(\Xi;s)$. The terms of Theorem~\ref{thm:christoffel} at $s=\hat x+a/T$ are $\lambda_n(\mathfrak h\Xi;s)/\mathfrak h(s)$ with $\mathfrak h\in\{1,x,1-x,\varpi\}$ and $n=\lfloor T/2\rfloor-\iota$, $\iota\in\{0,1\}$. Write $s=\hat x+b/n$ with $b=an/T\in[0,A]$. Lemma~\ref{lem:localchr}, applied to $\varsigma=\mathfrak h\Xi$ at $s_0=\hat x$, gives $n\lambda_n(\mathfrak h\Xi;s)\to\cpi\mathfrak h(\hat x)v(\hat x)\sqrt{\hat x(1-\hat x)}$ uniformly in $b$. Moreover $\mathfrak h(s)\to\mathfrak h(\hat x)$ uniformly, and $T/n\to2$.

\emph{Step 2: localisation.} Under the hypotheses there is $\varrho>0$ with $\underline c\,dx\le\Xi\le C\,dx$ on $[\hat x-\varrho,\hat x+\varrho]$. Proposition~\ref{thm:straddle}(i), together with its final claim ($x^{\max}_T\le\hat x+\varrho/2$ for large $T$, which uses that $\Xi$ is non-atomic), gives $T_1$ such that every $x\in X_T(\Xi)$ with $x>\hat x$ satisfies $x-\hat x\le c^\star/T$ for $T\ge T_1$.

\emph{Step 3.} Fix $\varepsilon\in(0,\Upsilon_\circ)$, put $A=\max(c^\star,\Upsilon_\circ+\varepsilon)$, and take $\varepsilon_1>0$ small. For large $T$, Step 1 gives $|T\ell_T(\Xi,x)-\Lambda^\circ|\le\varepsilon_1$ on $[\hat x,\hat x+A/T]$, and $|\partial_x\varphi-\gamma|,|h-h(\hat x)|\le\varepsilon_1$ there. For $x\in[\hat x+(\Upsilon_\circ+\varepsilon)/T,\hat x+A/T]$,
\[
\varphi(x)\ge(\gamma-\varepsilon_1)\frac{\Upsilon_\circ+\varepsilon}T>(1-b_0)\big(h(\hat x)+\varepsilon_1\big)\frac{\Lambda^\circ+\varepsilon_1}T\ge(1-b_0)h(x)\ell_T(\Xi,x)
\]
once $\varepsilon_1$ is small, because $\gamma\Upsilon_\circ=(1-b_0)h(\hat x)\Lambda^\circ$; so $x\notin X_T$. By Step 2 no $x>\hat x+A/T$ lies in $X_T$. At $x=\hat x+(\Upsilon_\circ-\varepsilon)/T$, $\varphi(x)\le(\gamma+\varepsilon_1)(\Upsilon_\circ-\varepsilon)/T\le(1-b_0)(h(\hat x)-\varepsilon_1)(\Lambda^\circ-\varepsilon_1)/T\le(1-b_0)h(x)\ell_T(\Xi,x)$, so $x\in X_T$ by the converse in Theorem~\ref{thm:inflation}. \qed

\paragraph{The overlap at the frontier.} Write $\underline x=\min\supp\Xi$. The following two lemmas are used in Corollary~\ref{thm:frontier}.

\begin{lemma}[frontier identity]\label{lem:frontier}
Let $\underline x<\bar x<1$ and $\vartheta(y)=(y-\underline x)/(\bar x-\underline x)$. For every $n\ge0$,
\[
\ell_{2n}(\Xi,\bar x)=\lambda_n(\Xi;\bar x),\qquad \lambda_n(\vartheta\,\Xi;\bar x)\le\ell_{2n+1}(\Xi,\bar x)\le\lambda_n(\Xi;\bar x).
\]
\end{lemma}

Lemma~\ref{lem:frontier} is Lemma~\ref{lem:endpoint} with the support of $\Xi$ in place of $[0,1]$: at the frontier the $T$-round overlap is an ordinary Christoffel function at an endpoint of the population's support, whatever lies above it in $[0,1]$. Its size is set by how crowded the frontier is.

\begin{lemma}[frontier overlap]\label{lem:frontier-rates}
Let $\bar x=\max\supp\Xi<1$, $\delta\in(0,\bar x]$ and $\alpha>-1$.
\begin{enumerate}[label=(\roman*)]
\item If $\Xi\le C(\bar x-y)^\alpha dy$ on $[\bar x-\delta,\bar x]$, then for every integer $i>\max(1+\alpha,0)$ and every $T\ge1$,
\[
\ell_T(\Xi,\bar x)\le4^iC\,I_{\alpha,i}\Big(\frac{\cpi i}{2T}\Big)^{2(1+\alpha)}+4^i\Big(\frac{\cpi i}{2T\sqrt\delta}\Big)^{2i},
\]
where $I_{\alpha,i}=\int_0^\infty v^\alpha(1+\sqrt v)^{-2i}dv<\infty$.
\item If $\Xi\ge c(\bar x-y)^\alpha dy$ on $[\bar x-\delta,\bar x]$, then for every $T\ge1$,
\[
\ell_T(\Xi,\bar x)\ge c\,\delta^{1+\alpha}\,\Gamma(\alpha+1)\Gamma(\alpha+2)\,\big(T/2+\alpha+3\big)^{-2(1+\alpha)} .
\]
\item If $\supp\Xi=[\underline x,\bar x]$, the absolutely continuous part of $\Xi$ has a density that is positive almost everywhere on $[\underline x,\bar x]$, and near $\bar x$, $\Xi$ has a density $v$ that is continuous at $\bar x$ with $v(\bar x)>0$, then $T^2\ell_T(\Xi,\bar x)\to4v(\bar x)(\bar x-\underline x)$.
\end{enumerate}
\end{lemma}

\paragraph{Proof of Lemma~\ref{lem:frontier}.} Upper bounds: $r^2\in\cP_T^+$ for every $r\in\cP_n$ with $n\le T/2$. Lower bounds: every $p\in\cP_T^+$ is nonnegative on $[\underline x,\bar x]$, so by the Markov--Luk\'acs theorem on that interval (the proof of Theorem~\ref{thm:christoffel} after an affine change of variable), $p=\sum r_i^2+(y-\underline x)(\bar x-y)\sum s_i^2$ if $T=2n$ and $p=\vartheta\sum r_i^2+(1-\vartheta)\sum s_i^2$ if $T=2n+1$, with $\deg r_i\le n$. The second sum vanishes at $\bar x$ and is nonnegative on $\supp\Xi$, so $p(\bar x)=\sum r_i(\bar x)^2=1$ and $\int p\,d\Xi\ge\sum\int r_i^2d\Xi\ge\lambda_n(\Xi;\bar x)$, respectively $\int p\,d\Xi\ge\sum\int\vartheta r_i^2d\Xi\ge\lambda_n(\vartheta\Xi;\bar x)$. \qed

\paragraph{Proof of Lemma~\ref{lem:frontier-rates}.} (i) Let $k=\lfloor T/i\rfloor+1\ge T/i$, and let $J_k$ be as in the proof of Lemma~\ref{lem:needle}, that is, the $i$-th power of $\big(\sin(k\theta/2)/\sin(\theta/2)\big)^2$, a polynomial of degree $i(k-1)\le T$ in $\cos\theta$. With $\cos\theta=1-2(\bar x-y)$, $p(y)=J_k(\theta)/k^{2i}$ is a polynomial of degree at most $T$ in $y$ with $p(\bar x)=1$. It is nonnegative for every real $y\ge\bar x-1$, in particular on $[0,1]$. Indeed, as a polynomial in $t=\cos\theta$,
\[
\big(\sin(k\theta/2)/\sin(\theta/2)\big)^2=U_{k-1}(s)^2,\qquad s^2=(1+t)/2,
\]
where $U_{k-1}$ is the Chebyshev polynomial of the second kind, and $U_{k-1}^2$ is a polynomial in $s^2$ that is a square for real $s$. For $y\in[\bar x-1,\bar x]$, $\theta=2\arcsin\sqrt{\bar x-y}\ge2\sqrt{\bar x-y}$, so as in Lemma~\ref{lem:needle}, $p(y)\le\min\{1,(\cpi/(k\theta))^{2i}\}\le4^i(1+2k\sqrt{\bar x-y}/\cpi)^{-2i}$. Substituting $\bar x-y=(\cpi/2k)^2v$,
\[
\int_{[\bar x-\delta,\bar x]}p\,d\Xi\le4^iC\Big(\frac\cpi{2k}\Big)^{2(1+\alpha)}I_{\alpha,i},
\]
where $I_{\alpha,i}$ is finite because $\alpha>-1$ and $i>1+\alpha$. On $[0,\bar x-\delta)$, $p\le4^i(\cpi/(2k\sqrt\delta))^{2i}$, and $\Xi((\bar x,1])=0$; use $k\ge T/i$.
(ii) Every $p\in\cP_T^+$ is nonnegative on $[\bar x-\delta,\bar x]$, so $\int p\,d\Xi\ge c\int_{\bar x-\delta}^{\bar x}p(y)(\bar x-y)^\alpha dy$. Apply the argument of Lemma~\ref{lem:frontier} on $[\bar x-\delta,\bar x]$ and put $u=(\bar x-y)/\delta$: with $n=\lfloor T/2\rfloor$ and $\beta=0$ or $1$ for $T$ even or odd, the bound is $c\,\delta^{1+\alpha}\lambda_n(u^\alpha(1-u)^\beta;0)$. By the Jacobi formula in the proof of Lemma~\ref{lem:ball} and $\Gamma(x+\sigma)/\Gamma(x)\le(x+\sigma)^\sigma$,
\[
\lambda_n\big(u^\alpha(1-u)^\beta;0\big)\ge\Gamma(\alpha+1)\Gamma(\alpha+2)\,(n+\alpha+\beta+2)^{-(1+\alpha)}(n+\alpha+2)^{-(1+\alpha)},
\]
and $n+\alpha+\beta+2\le T/2+\alpha+3$.
(iii) By Lemma~\ref{lem:frontier}, $\ell_T(\Xi,\bar x)$ lies between $\lambda_n(\vartheta\Xi;\bar x)$ and $\lambda_n(\Xi;\bar x)$ with $T/n\to2$. An affine map of $[\underline x,\bar x]$ onto $[0,1]$ preserves Christoffel functions and multiplies densities by $\bar x-\underline x$, so Theorem~\ref{thm:endpoint-sharp} gives $n^2\lambda_n(\Xi;\bar x)\to v(\bar x)(\bar x-\underline x)$, and the same for $\vartheta\Xi$ since $\vartheta(\bar x)=1$. \qed

\paragraph{Proof of Corollary~\ref{thm:frontier}.} Supports are closed, so $\bar x\in\supp\Xi\subseteq X_T(\Xi)$. Apply \eqref{eq:inflation} at $x=\bar x$ and Lemma~\ref{lem:frontier}; the rates follow from Lemma~\ref{lem:frontier-rates}(i). \qed

\paragraph{Proofs for Section~\ref{sec:longrun}.} Throughout, \eqref{eq:kappa-neg} holds.

\begin{lemma}[benchmarks]\label{lem:bench}
$\check x(\cdot)$ and $\hat x(\cdot)$ are continuous and nonincreasing, with $-(1-b_0)|\kappa|/\gamma_0\le\hat x'(m)\le0$. The equations $m=\check x(m)$ and $m=\hat x(m)$ have unique solutions $\check m<m^\circ$, and for every $m\ge m^\circ$,
\[
m-m^\circ\ \le\ m-\hat x(m)\ \le\ \big(1+(1-b_0)|\kappa|/\gamma_0\big)(m-m^\circ).
\]
\end{lemma}

\begin{proof}
Differentiating with respect to $m$ and $x$ gives $\partial_{m}\varphi = \partial_{m}\psi = -\kappa(1-b_{0}) \ge 0$ and $\partial_{x}\varphi \ge \gamma_{0}$. By the implicit function theorem, $\hat{x}'(m) = -\partial_{m}\varphi/\partial_{x}\varphi \in [-(1-b_{0})\vert{}\kappa\vert{}/\gamma_{0}, 0]$, and likewise $\check{x}'(m) \le 0$. Hence $\mathcal{E}(m) = m - \hat{x}(m)$ satisfies $1 \le \mathcal{E}'(m) \le 1 + (1-b_{0})\vert{}\kappa\vert{}/\gamma_{0}$ and $\mathcal{E}(0) < 0 < \mathcal{E}(1)$; it therefore has a unique zero $m^{\circ}$, and the displayed inequalities follow by integrating $\mathcal{E}'$ from $m^{\circ}$. The same argument applies to $\check{\mathcal{E}}(m) = m - \check{x}(m)$. Since $\check{x} < \hat{x}$, we have $\check{\mathcal{E}} > \mathcal{E}$ and hence $\check{m} < m^{\circ}$.
\end{proof}

\begin{lemma}[uniform interiority]\label{lem:interior}
Let $G=a_0(R-P)+(1-a_0)(L-P)$, $x_{\rm lo}=\logit^{-1}\big((G-|\kappa|(1-a_0))/\tau\big)$ and $x_{\rm hi}=\logit^{-1}\big((G+(1-a_0)\bar h)/\tau\big)$. For every $T$ and $\Xi$, $X_T(\Xi)\subseteq[x_{\rm lo},x_{\rm hi}]\subset(0,1)$, and $\hat x(m)\in[x_{\rm lo},x_{\rm hi}]$ for every $m$.
\end{lemma}

\begin{proof}
If $x \in X_{T}(\Xi)$, then with $m = \bar{\Xi}$ we have $0 \le c^{*}(x; m) \le c_{0} + (1 - b_{0}) = 1 - a_{0}$. From $c^{*} \ge 0$, we obtain $\tau\,\mathrm{logit}(x) \ge g_{0}(x; m) \ge G - \vert{}\kappa\vert{}(c_{0} + 1 - b_{0}) = G - \vert{}\kappa\vert{}(1 - a_{0})$. From $c^{*} \le 1 - a_{0}$, we obtain $\tau\,\mathrm{logit}(x) \le g_{0}(x; m) + (1 - a_{0})h(x) \le G + (1 - a_{0})\bar{h}$, because $g_{0} \le G$ when $\kappa \le 0$. For any $m \in [0, 1]$, we have $c^{*}(\hat{x}(m); m) = c_{0} \in [0, 1 - a_{0}]$, so the same bounds apply at $\hat{x}(m)$.
\end{proof}

\begin{lemma}[upper semicontinuity of the overlap]\label{lem:usc}
Fix $T_0$. If $\Xi_k\Rightarrow\Xi$ weakly on $[0,1]$ and $x_k\to x\in(0,1)$, then $\limsup_k\ell_{T_0}(\Xi_k,x_k)\le\ell_{T_0}(\Xi,x)$.
\end{lemma}

\begin{proof}
Let $p\in\cP_{T_0}^+$ with $p(x)=1$. For large $k$, $p(x_k)>0$ and $p/p(x_k)$ is feasible at $x_k$, so $\ell_{T_0}(\Xi_k,x_k)\le\int p\,d\Xi_k/p(x_k)\to\int p\,d\Xi$, because $p$ is continuous on $[0,1]$. Take the infimum over $p$.
\end{proof}

\paragraph{Proof of Theorem~\ref{thm:longrun}.} Write $m=\bar\Xi$ and $\hat x=\hat x(m)$.

(i) Every $x\in\supp\Xi$ lies in $X_T(\Xi)$, so $x\ge\check x(m)$; integrating, $m\ge\check x(m)$, and $m\ge\check m$ by Lemma~\ref{lem:bench}. For $x\in\supp\Xi$ with $x>\hat x$, \eqref{eq:inflation} gives $x-\hat x\le\bar K\,\ell_T(\Xi,x)$. Hence
\[
m-\hat x(m)=\int(x-\hat x)\,\Xi(dx)\le\int_{\{x>\hat x\}}(x-\hat x)\,\Xi(dx)\le\bar K\,\mathcal H_T(\Xi).
\]
If $m>m^\circ$, Lemma~\ref{lem:bench} gives $m-m^\circ\le m-\hat x(m)$; otherwise there is nothing to prove. By Lemma~\ref{lem:Tset}(ii), $\ell_T(\Xi,x)\in[0,1]$ decreases in $T$ to $\Xi(\{x\})$, so by monotone convergence $\mathcal H_T(\Xi)\downarrow\int\Xi(\{x\})\,\Xi(dx)=\mathcal H_\infty(\Xi)$.

(ii) By definition, $\mathrm{SCSE}_\infty(\tau)$ is contained in every $\mathrm{SCSE}_T(\tau)$. Let $\Xi_k\in\mathrm{SCSE}_{T_k}(\tau)$ with $T_k\to\infty$ and $\Xi_k\Rightarrow\Xi$, so $m_k=\bar\Xi_k\to m$. By Lemma~\ref{lem:interior} every $\Xi_k$ is carried by the closed set $[x_{\rm lo},x_{\rm hi}]$, and so is $\Xi$. Fix $x\in\supp\Xi$. For every $\varepsilon>0$, $\liminf_k\Xi_k(B(x,\varepsilon))\ge\Xi(B(x,\varepsilon))>0$, so there are $x_k\in\supp\Xi_k\subseteq X_{T_k}(\Xi_k)$ with $x_k\to x$, and
\[
0\le c^*(x_k;m_k)\le c_0+(1-b_0)\,\ell_{T_k}(\Xi_k,x_k).
\]
$c^*$ is jointly continuous on $[x_{\rm lo},x_{\rm hi}]\times[0,1]$, and $\ell_{T_k}(\Xi_k,x_k)\le\ell_{T_0}(\Xi_k,x_k)$ once $T_k\ge T_0$. By Lemma~\ref{lem:usc}, $0\le c^*(x;m)\le c_0+(1-b_0)\ell_{T_0}(\Xi,x)$ for every $T_0$, and letting $T_0\to\infty$ (Lemma~\ref{lem:Tset}(ii)) gives $c^*(x;m)\le c_0+(1-b_0)\Xi(\{x\})$. Condition (b) is automatic. By Corollary~\ref{cor:scse}(iii), $x\in\bigcap_TX_T(\Xi)$; as $x\in\supp\Xi$ was arbitrary, $\Xi\in\mathrm{SCSE}_T(\tau)$ for every $T$.

(iii) By Corollary~\ref{cor:scse}(iii), $\Xi\in\mathrm{SCSE}_\infty(\tau)$ if and only if every $x\in\supp\Xi$ satisfies $0\le c^*(x;m)\le c_0+(1-b_0)\Xi(\{x\})$. Since $h>0$, the left inequality is $x\ge\check x(m)$ and the right one is $\varphi(x;m)\le(1-b_0)h(x)\Xi(\{x\})$. For $x\le\hat x$ the right inequality holds because $\varphi\le0$; for $x>\hat x$, $\varphi>0$, so it requires $\Xi(\{x\})>0$ and \eqref{eq:group}. Thus $\supp\Xi\cap(\hat x,1]$ consists of atoms that satisfy \eqref{eq:group}, and the rest of $\Xi$ is carried by $\mathcal D(m)$. Conversely, given such a decomposition, let $y$ be an accumulation point of the $x_k$. If $y>\hat x$, then by continuity of $\varphi$ every group close enough to $y$ has mass at least $\varphi(y;m)/(2(1-b_0)\bar h)>0$, which is impossible for infinitely many groups; so $y=\hat x\in\mathcal D(m)$, and every point of $\supp\Xi$ satisfies the condition. Since $\varphi(x_k;m)\ge\gamma_0(x_k-\hat x)$, \eqref{eq:group} gives $x_k-\hat x\le\bar K\omega_k$, so a group with $x_k-\hat x\ge\eta$ has $\omega_k\ge\eta/\bar K$, and there are at most $\bar K/\eta$ of them.

(iv) By (iii), $m - \hat{x}(m) = \int (x - \hat{x})\,d\Xi \le \sum_{k} \omega_{k}(x_{k} - \hat{x}) \le \bar{K}\sum_{k} \omega_{k}^{2}$. If $m \ge m^{\circ}$, Lemma~\ref{lem:bench} gives $m - m^{\circ} \le m - \hat{x}(m)$; if $m < m^{\circ}$, then $m - m^{\circ} < 0$. In both cases $m - m^{\circ} \le \max\{0, m - \hat{x}(m)\}$, and the right-hand side is at most $\bar{K}\sum_{k} \omega_{k}^{2}$ because that sum is nonnegative.

(v) We first construct an $n$-group equilibrium binding \eqref{eq:group} and lower-bound its excess cooperation, and then verify the monoculture claim. For fixed $m$, let $\Phi_{k}(x; m) = \varphi(x; m) - (1 - b_{0})h(x)\omega_{k}$. Then $\partial_{x}\Phi_{k} = \partial_{x}\varphi + (1 - b_{0})\vert{}\kappa\vert{}\omega_{k} \ge \gamma_{0}$ and $\Phi_{k}$ runs from $-\infty$ to $+\infty$ on $(0, 1)$, so it has a unique zero $x_{k}(m)$, which is continuous in $m$. Since $\partial_{\omega_{k}}\Phi_{k} = -(1 - b_{0})h < 0$, distinct weights give distinct $x_{k}(m)$, and $x_{k}(m) > \hat{x}(m)$ because $\omega_{k} > 0$. The map $m \mapsto \sum_{k} \omega_{k}x_{k}(m)$ is continuous from $[0, 1]$ into $(0, 1)$, so it has a fixed point $m^{\dagger}$. The law $\Xi = \sum_{k} \omega_{k}\delta_{x_{k}(m^{\dagger})}$ has mean $m^{\dagger}$ and satisfies \eqref{eq:group} with equality for every group, so $\Xi \in \mathrm{SCSE}_{\infty}(\tau)$ by (iii). Write $\hat{x} = \hat{x}(m^{\dagger})$. By the mean value theorem, $(1-b_0)h(x_k)\omega_k=\varphi(x_k;m^\dagger)\le\gamma_+(\hat x,x_k)(x_k-\hat x)$, so
\[
m^\dagger-\hat x=\sum_k\omega_k(x_k-\hat x)\ge\sum_k\frac{(1-b_0)h(x_k)}{\gamma_+(\hat x,x_k)}\,\omega_k^2>0 .
\]
Thus $m^{\dagger} > m^{\circ}$, and Lemma~\ref{lem:bench} gives $m^{\dagger} - m^{\circ} \ge (m^{\dagger} - \hat{x}) / \bigl(1 + (1 - b_{0})\vert{}\kappa\vert{}/\gamma_{0}\bigr)$.

Finally, let $m \in [\check{m}, m^{\circ}]$. By Lemma~\ref{lem:bench}, $\check{x}(m) \le m \le \hat{x}(m)$, so $m \in \mathcal{D}(m)$ and $\delta_{m} \in \mathrm{SCSE}_{\infty}(\tau)$ by (iii).

(vi) \emph{Preliminaries.} By the implicit function theorem $\hat x$ is continuously differentiable with $\hat x'(m)=-\partial_m\varphi/\partial_x\varphi=-(1-b_0)|\kappa|/\partial_x\varphi(\hat x(m))$, so $\mathcal E(m)=m-\hat x(m)$ has $\mathcal E'(m)=1+(1-b_0)|\kappa|/\partial_x\varphi(\hat x(m))$ and $\mathcal E(m^\circ)=0$. On $[x_{\rm lo},x_{\rm hi}]$, which contains every $\hat x(m)$ and every inflated group (Lemma~\ref{lem:interior}), the functions $h$ and $\partial_x\varphi$ are continuous and $\partial_x\varphi\ge\gamma_0$; let $\omega_*$ be a common modulus of continuity. Write $s=\sum_k\omega_k^2$ over the inflated groups and $\beta(z)=(1-b_0)h(z)/\partial_x\varphi(z)$, so that $\Upsilon_H=\beta(m^\circ)/\mathcal E'(m^\circ)$, because $\hat x(m^\circ)=m^\circ$.

\emph{Upper bound.} Let $\Xi\in\mathcal S_\varepsilon$ and $m=\bar\Xi$. If $m\le m^\circ$ the ratio is at most zero. Otherwise, by (iii)--(iv), $x_k-\hat x(m)\le\bar K\omega_k\le\bar K\varepsilon$ for every inflated group and $m-m^\circ\le\bar Ks\le\bar K\varepsilon$, since $s\le\varepsilon\sum_k\omega_k\le\varepsilon$. Hence $|\hat x(m)-m^\circ|=|\hat x(m)-\hat x(m^\circ)|\le(1-b_0)|\kappa|\bar K\varepsilon/\gamma_0$, so every point between $m^\circ$ and any $x_k$, and every $\hat x(\xi)$ with $\xi\in[m^\circ,m]$, lies within $\varepsilon'=C_1\varepsilon$ of $m^\circ$, with $C_1=\bar K(1+(1-b_0)|\kappa|/\gamma_0)$. Since $\varphi(\hat x(m);m)=0$, \eqref{eq:group} gives $(x_k-\hat x(m))\min_{[\hat x(m),x_k]}\partial_x\varphi\le(1-b_0)h(x_k)\omega_k$, so
\[
x_k-\hat x(m)\le\frac{(1-b_0)\big(h(m^\circ)+\omega_*(\varepsilon')\big)}{\partial_x\varphi(m^\circ)-\omega_*(\varepsilon')}\,\omega_k
\]
once $\omega_*(\varepsilon')<\gamma_0$. Integrating as in (iv), $\mathcal E(m)=m-\hat x(m)\le\sum_k\omega_k(x_k-\hat x(m))\le(\beta(m^\circ)+o(1))\,s$. By the mean value theorem $\mathcal E(m)=\mathcal E'(\xi)(m-m^\circ)$ for some $\xi\in(m^\circ,m)$, and $\mathcal E'(\xi)\ge \mathcal E'(m^\circ)-o(1)$ because $\hat x(\xi)$ is within $\varepsilon'$ of $m^\circ$. Hence $(m-m^\circ)/s\le\Upsilon_H+o(1)$, uniformly over $\mathcal S_\varepsilon$, as $\varepsilon\downarrow0$.

\emph{Lower bound.} For $n\ge2$ let $\omega^{(n)}$ have distinct entries proportional to $1+k/n^2$, $k=1,\dots,n$, so that $\max_k\omega_k^{(n)}\to0$, and let $\Xi_n$ be the population of (v). All its groups are inflated, so $\Xi_n\in\mathcal S_\varepsilon$ for large $n$, and its $s$ is its Herfindahl index. By (v), $m^\dagger_n-\hat x(m^\dagger_n)\ge\sum_k(1-b_0)h(x_k)\omega_k^2/\gamma_+(\hat x,x_k)$, and by the upper-bound step all points involved are within $C_1\max_k\omega^{(n)}_k$ of $m^\circ$, so this is at least $(\beta(m^\circ)-o(1))s$. With $\mathcal E'(\xi)\le \mathcal E'(m^\circ)+o(1)$, $(m^\dagger_n-m^\circ)/s\ge\Upsilon_H-o(1)$.

(vii) Let $m=\bar\Xi\ge m^\circ$; otherwise there is nothing to prove. An inflated group satisfies \eqref{eq:group}, and $x\mapsto\varphi(x;m)-(1-b_0)h(x)\omega_k$ is strictly increasing (proof of (v)), so $x_k\le x^\sharp_{\omega_k}(m)$ and $x_k-\hat x(m)\le r(m)\,\omega_k$. Deflated mass lies below $\hat x(m)$. Integrating, $\mathcal E(m)\le\sum_k\omega_k(x_k-\hat x(m))\le r(m)\sum_k\omega_k^2$, and $\mathcal E(m)=\mathcal E(m)-\mathcal E(m^\circ)\ge(m-m^\circ)\min_{[m^\circ,m]}\mathcal E'$. This gives the bound. Every ratio in (vi) is at most $K^\natural$, so $\Upsilon_H\le K^\natural$. Finally $\varphi(x;m)\ge\gamma_0(x-\hat x(m))$ for $x\ge\hat x(m)$ gives $x^\sharp_\omega(m)-\hat x(m)\le(1-b_0)\bar h\,\omega/\gamma_0$, so $r\le\bar K$, and $\mathcal E'\ge1$ (Lemma~\ref{lem:bench}), so $K^\natural\le\bar K$.

\paragraph{Proof of Corollary~\ref{cor:longrun}.} $\Lam_T$ is monotone in the measure and nonincreasing in $T$, so with $n=\lfloor T/2\rfloor$, Theorem~\ref{thm:christoffel} gives $\ell_T(\Xi,x)\le\Lam_{2n}(\Xi;x)\le\lambda_n(\Xi;x)\le C\,\lambda_n(dx|_{[0,1]};x)$ for $T\ge2$. By Lemma~\ref{lem:lebesgue}, $\lambda_n(dx|_{[0,1]};x)\le4/(n+1)\le8/(T+1)$ for every $x\in[0,1]$; for $T=1$ the bound $8\,C/2\ge1\ge\ell_1$ is trivial when $C\ge1$, which holds since $\Xi$ is a probability measure. Integrate against $\Xi$ and apply Theorem~\ref{thm:longrun}(i). \qed

\subsection{Strategic complements}\label{app:kpos}

Let $s_\kappa=1-(1-b_0)\kappa/\gamma_0$, $x^+_{\rm lo}=\logit^{-1}(G/\tau)$ and $x^+_{\rm hi}=\logit^{-1}\big((G+(1-a_0)(\kappa+\bar h))/\tau\big)$, with $G$ as in Lemma~\ref{lem:interior}.

\begin{theorem}[strategic complements]\label{thm:kpos}
Assume $R>L$, $W>P$, $\kappa>0$, $c_0>0$, $b_0<1$, $\tau>0$ and \eqref{eq:highnoise}. Then $s_\kappa\in(0,1)$, every $\tau$-response is the unique maximiser of a strictly concave believed value, $m^\circ$ and $\check m$ are unique, and Theorem~\ref{thm:longrun} holds with the following changes:
\begin{enumerate}[label=(\roman*)]
\item[(i)] $\check m\le\bar\Xi\le m^\circ+(\bar K/s_\kappa)\,\mathcal H_T(\Xi)$ for every $T\ge1$ and every $\Xi\in\mathrm{SCSE}_T(\tau)$;
\item[(ii)] unchanged;
\item[(iii)] unchanged;
\item[(iv)] $\bar\Xi-m^\circ\le s_\kappa^{-1}\max\{0,\bar\Xi-\hat x(\bar\Xi)\}\le(\bar K/s_\kappa)\sum_k\omega_k^2\le(\bar K/s_\kappa)\,\mathcal H_\infty(\Xi)$;
\item[(v)] unchanged, with $\bar\Xi-m^\circ\ge\sum_k(1-b_0)h(x_k)\omega_k^2/\gamma_+(\hat x,x_k)$;
\item[(vi)] unchanged, with $\Upsilon_H=(1-b_0)h(m^\circ)/\big(\partial_x\varphi(m^\circ)-(1-b_0)\kappa\big)$;
\item[(vii)] unchanged, with $K^\natural\le\bar K/s_\kappa$.
\end{enumerate}
\end{theorem}

\paragraph{Proof of Theorem~\ref{thm:kpos}.} We first collect what \eqref{eq:highnoise} gives, then go through the proof of Theorem~\ref{thm:longrun} and list each step that used $\kappa\le0$.

\begin{lemma}[high noise]\label{lem:highnoise}
Assume $R>L$, $W>P$, $\kappa>0$ and \eqref{eq:highnoise}.
\begin{enumerate}[label=(\roman*)]
\item For every $c\in[0,1-a_0]$, $V_c+\tau H$ is strictly concave on $(0,1)$; so a $\tau$-response is the unique global maximiser, and condition (b) of Theorem~\ref{thm:char} holds at every $x$.
\item $\partial_x\varphi\ge\gamma_0$, and $\gamma_0-(1-b_0)\kappa=4\tau-\kappa(1-b_0+2c_0)>0$, so $s_\kappa\in(0,1)$.
\item $\hat x$ is continuously differentiable and nondecreasing, with $0\le\hat x'\le(1-b_0)\kappa/\gamma_0$. So $\mathcal E(m)=m-\hat x(m)$ satisfies $s_\kappa\le\mathcal E'\le1$, and $m^\circ$ is unique. Also $0\le\check x'<1$, so $\check m$ is unique, and $\check m<m^\circ$.
\item $X_T(\Xi)\subseteq[x^+_{\rm lo},x^+_{\rm hi}]\subset(0,1)$ for every $T$ and $\Xi$, and $\hat x(m)\in[x^+_{\rm lo},x^+_{\rm hi}]$ for every $m$.
\end{enumerate}
\end{lemma}

\paragraph{Proof of Lemma~\ref{lem:highnoise}.} (i) The second derivative is $2c\kappa-\tau/(y(1-y))\le2(1-a_0)\kappa-4\tau<0$. (ii) $\partial_x\varphi=\tau/(x(1-x))-2\kappa c_0\ge\gamma_0$, and $\gamma_0-(1-b_0)\kappa=4\tau-\kappa(1-b_0+2c_0)\ge4\tau-2\kappa(1-a_0)>0$ because $1-a_0=1-b_0+c_0$. (iii) $\partial_m\varphi=-(1-b_0)\kappa<0$, so $\hat x'=(1-b_0)\kappa/\partial_x\varphi\in[0,(1-b_0)\kappa/\gamma_0]$; then $\mathcal E(0)<0<\mathcal E(1)$ and $\mathcal E'\ge s_\kappa>0$. For $\check x$, $\partial_x\psi=\tau/(x(1-x))-\kappa c_0\ge4\tau-\kappa c_0>(1-b_0)\kappa$, so $\check x'=(1-b_0)\kappa/\partial_x\psi<1$; and $\check x<\hat x$ because $\varphi=\psi-c_0h<\psi$, so $\check m<m^\circ$ as in Lemma~\ref{lem:bench}. (iv) With $\bar w=c_0x+(1-b_0)m\in[0,1-a_0]$, $g_0=G+\kappa\bar w\in[G,G+\kappa(1-a_0)]$. From $c^*\ge0$, $\tau\logit(x)\ge g_0\ge G$; from $c^*\le1-a_0$, $\tau\logit(x)\le G+\kappa(1-a_0)+(1-a_0)\bar h$. At $\hat x(m)$, $c^*=c_0\in[0,1-a_0]$. \qed

\emph{Concavity and condition (b)}, which the proof of Theorem~\ref{thm:longrun} obtained from $\kappa\le0$, now follow from Lemma~\ref{lem:highnoise}(i); this covers ``condition (b) is automatic'' in (ii) and the use of Corollary~\ref{cor:scse}(iii). \emph{Theorem~\ref{thm:inflation}} needs only $\tau>\kappa c_0/2$, which \eqref{eq:highnoise} implies, so $x-\hat x\le\bar K\ell_T(\Xi,x)$ for $x\in X_T(\Xi)$ with $x>\hat x$. \emph{Lemma~\ref{lem:bench}} is replaced by Lemma~\ref{lem:highnoise}(iii): in (i), $m\ge\check x(m)$ gives $m\ge\check m$ because $m-\check x(m)$ is increasing, integrating Theorem~\ref{thm:inflation} gives $\mathcal E(m)\le\bar K\mathcal H_T(\Xi)$, and for $m\ge m^\circ$, $\mathcal E(m)\ge s_\kappa(m-m^\circ)$; the same argument with $\sum_k\omega_k^2$ gives (iv). \emph{Lemma~\ref{lem:interior}} is replaced by Lemma~\ref{lem:highnoise}(iv) in (ii) and (v). Part (iii) uses only $\partial_x\varphi\ge\gamma_0$ and continuity. In (v), $\partial_x\Phi_k=\partial_x\varphi-(1-b_0)\kappa \omega_k\ge\gamma_0-(1-b_0)\kappa>0$, so $x_k(m)$ is unique, continuous and strictly increasing in $\omega_k$; the fixed point $m^\dagger$ exists as before, and since $\mathcal E'\le1$ and $\mathcal E(m^\dagger)>0=\mathcal E(m^\circ)$, $m^\dagger-m^\circ\ge\mathcal E(m^\dagger)\ge\sum_k(1-b_0)h(x_k)\omega_k^2/\gamma_+(\hat x,x_k)$. In (vi), $\mathcal E'(m)=1-(1-b_0)\kappa/\partial_x\varphi(\hat x(m))\in[s_\kappa,1]$ and $|\hat x'|\le(1-b_0)\kappa/\gamma_0$; the upper-bound step goes through with $\bar K/s_\kappa$ in place of $\bar K$, the lower-bound step is unchanged, and $\Upsilon_H=\beta(m^\circ)/\mathcal E'(m^\circ)$. In (vii), $x\mapsto\varphi(x;m)-(1-b_0)h(x)\omega$ is strictly increasing by the bound on $\partial_x\Phi_k$ just given, and $\mathcal E'\ge s_\kappa$ gives $K^\natural\le\bar K/s_\kappa$. \qed

\subsection{Small noise, finitely many lineages and heterogeneous lineages}

\paragraph{Proof of the claims in Remark~\ref{rem:smallnoise}.} $\gamma_0=4\tau+2|\kappa|c_0\ge2|\kappa|c_0$ gives $\bar K\le\bar K_0$. At $c=c_0$ the believed value is $f_m(y)=a_0v_{\rm s}(y)+c_0v_{\rm p}(y)+(1-b_0)\big(m\,v_C(y)+(1-m)v_D(y)\big)$, since $\bar w-c_0x=(1-b_0)m$; it does not depend on $x$, has $f_m''=2\kappa c_0<0$, and $\partial_mf_m'=(1-b_0)\kappa\le0$. So its maximiser $\hat x^0(m)$ on $[0,1]$ is unique, continuous and nonincreasing in $m$, and $\mathcal E_0(m)=m-\hat x^0(m)$ satisfies $\mathcal E_0(m)-\mathcal E_0(m')\ge m-m'$ for $m>m'$, with $\mathcal E_0(0)\le0\le\mathcal E_0(1)$; its unique zero is the noiseless correct-belief benchmark $m^\circ_0$. Fix $m$ and write $x^0=\hat x^0(m)$ and $x=\hat x(m)$, the maximiser of $f_m+\tau H$. Optimality of $x^0$ on $[0,1]$ gives $f_m'(x^0)(x-x^0)\le0$, so $f_m(x)\le f_m(x^0)-|\kappa|c_0(x-x^0)^2$; optimality of $x$ gives $f_m(x^0)-f_m(x)\le\tau\big(H(x)-H(x^0)\big)\le\tau\log2$. Hence $|\hat x(m)-\hat x^0(m)|\le\delta(\tau)$ for every $m$, and $|\mathcal E(m)-\mathcal E_0(m)|\le\delta(\tau)$. If $m^\circ_0+\delta(\tau)\le1$, then $\mathcal E(m^\circ_0+\delta)\ge\mathcal E_0(m^\circ_0+\delta)-\delta\ge0$, so $m^\circ\le m^\circ_0+\delta$ because $\mathcal E$ is increasing with zero $m^\circ$; otherwise this is trivial. The lower bound is symmetric. Theorem~\ref{thm:longrun}(i) then gives the bound in the remark. In Example~\ref{ex:pdT}, $m^\circ=0.309$, $0.166$ and $0.154$ at $\tau=0.25$, $0.01$ and $10^{-4}$ (\texttt{checks/smallnoise.py}). \qed

\paragraph{Proof of Proposition~\ref{prop:finite}.} (i) Fix $i$. The proofs of Lemma~\ref{lem:Tset} and Theorem~\ref{thm:inflation} use only lineage $i$'s matching probabilities and stranger law, so they apply with $b_{0i}$, $a_{0i}$, $c_{0i}$, and $\Xi_{-i}$; then $(1 - b_{0i})\bar{\Xi}_{-i} = \tilde{m}_{i} := \sum_{j \ne i} s_{j}x_{j}$ plays the role of $(1 - b_{0})m$, $\hat{x}_{i}$ is the zero of $\varphi_{i}(x; \tilde{m}_{i}) = \tau\,\mathrm{logit}(x) - g_{0i}(x; \tilde{m}_{i}) - c_{0i}h(x)$ with $g_{0i}(x; \tilde{m}) = a_{0i}(R - P) + (c_{0i}x + \tilde{m})(R - W) + (1 - a_{0i} - c_{0i}x - \tilde{m})(L - P)$, and $\partial_{x}\varphi_{i} \ge \gamma_{0i}$. Theorem~\ref{thm:inflation} gives the first bound when $x_{i} > \hat{x}_{i}$, and it holds trivially otherwise. Since $\Xi_{-i}$ has at most $N - 1$ support points, Corollary~\ref{cor:scse}(iv) gives $\ell_{T}(\Xi_{-i}, x_{i}) = \Xi_{-i}(\{x_{i}\})$ for $T \ge 2(N - 1)$, and $(1 - s_{i})\Xi_{-i}(\{x_{i}\}) = \sum_{j \ne i:\, x_{j} = x_{i}} s_{j} = \omega_{k(i)} - s_{i} \ge 0$. Hence $(x_{i} - \hat{x}_{i})^{+} \le (\bar{h}/4\tau)(\omega_{k(i)} - s_{i})$; multiplying by $s_{i}$, summing over $i$, and using $\sum_{i} s_{i}\omega_{k(i)} = \sum_{k} \omega_{k}^{2}$ yields the aggregate bound.

(ii) Since $\partial_{\tilde m}\varphi_i=-\kappa=|\kappa|$, the implicit function theorem makes $\tilde m\mapsto\hat x_i(\tilde m)$ continuously differentiable with derivative in $[-L_i,0]$, $L_i=|\kappa|/\gamma_{0i}$. A correct-belief profile is a fixed point of the continuous map $x\mapsto(\hat x_i(\tilde m_i(x)))_i$ on $[0,1]^N$, which exists by Brouwer's theorem. Let $(x_i)$ be any profile and $(x^\circ_i)$ a correct-belief profile, and put $d_i=x_i-x^\circ_i$, $e_i=x_i-\hat x_i(\tilde m_i)$ and $D=\sum_is_id_i=m-m^\circ_s$ with $m^\circ_s=\sum_is_ix^\circ_i$. By the mean value theorem $\hat x_i(\tilde m_i)-\hat x_i(\tilde m^\circ_i)=-\theta_i(\tilde m_i-\tilde m^\circ_i)$ with $\theta_i\in[0,L_i]$, and $\tilde m_i-\tilde m^\circ_i=D-s_id_i$, so $d_i(1-\theta_is_i)=e_i-\theta_iD$. The assumption is equivalent to $L_is_i<1$, so
\[
D\Big(1+\sum_i\frac{s_i\theta_i}{1-\theta_is_i}\Big)=\sum_i\frac{s_ie_i}{1-\theta_is_i}.
\]
If $D>0$, then $D\le\sum_is_ie_i^+/(1-\theta_is_i)\le C_s\sum_is_ie_i^+$; if $D\le0$ there is nothing to prove. If $(x_i)$ is itself a correct-belief profile, every $e_i=0$, so $D=0$ and then every $d_i=0$: the correct-belief profile is unique. With $\rho_0=0$, $L_is_i=|\kappa|s_i/(4\tau+2|\kappa|s_i)<\frac12$, so $C_s<2$. \qed

\paragraph{Proofs for Section~\ref{sec:hetero}.} Throughout, \eqref{eq:kappa-neg} holds. Write $\varphi_\theta(x;m)=\varphi(x;m)-\theta$. With prior classes, Definition~\ref{def:hetero} applies to the $(\theta,x)$-marginal of $\Pi$, and $F_j=\Pi(\cdot\times\{j\}\times[0,1])$ is the type law within class $j$, so $\sum_jF_j=F$.

\begin{lemma}[benchmark with types]\label{lem:benchF}
For every $\theta$, $\hat x_\theta(m)$ is well defined, nonincreasing and continuous in $m$, and increasing in $\theta$. The map $G_F(m)=m-\int\hat x_\theta(m)\,F(d\theta)$ has a unique zero $m^\circ_F$, and $m-m^\circ_F\le G_F(m)$ for every $m\ge m^\circ_F$.
\end{lemma}

\begin{proof}
Since $\partial_{x}\varphi_{\theta} = \partial_{x}\varphi \ge \gamma_{0} > 0$ and $\varphi_{\theta} \to \mp\infty$ as $x \to 0, 1$, the zero $\hat{x}_{\theta}(m)$ exists, is unique, and is continuous in $(\theta, m)$; it increases in $\theta$ because $\partial_{\theta}\varphi_{\theta} = -1$, and is nonincreasing in $m$ because $\partial_{m}\varphi_{\theta} = (1 - b_{0})\vert{}\kappa\vert{} \ge 0$. By dominated convergence, $G_{F}$ is continuous; moreover, $G_{F}(0) < 0 < G_{F}(1)$ because $\hat{x}_{\theta} \in (0, 1)$, and for $m > m'$ we have $G_{F}(m) - G_{F}(m') \ge m - m'$ because each $\hat{x}_{\theta}$ is nonincreasing. Hence $G_{F}$ has a unique zero $m_{F}^{\circ}$, and $G_{F}(m) = G_{F}(m) - G_{F}(m_{F}^{\circ}) \ge m - m_{F}^{\circ}$ for all $m \ge m_{F}^{\circ}$.
\end{proof}

\paragraph{Proof of Proposition~\ref{prop:hetero}.} Write $m = \bar{\Xi}$. Under \eqref{eq:kappa-neg}, the believed value of type $\theta$ is strictly concave, so $x$ is a $\tau$-response of type $\theta$ to $c$ if and only if $\tau\,\mathrm{logit}(x) = g_{0}(x; m) + \theta + c\,h(x)$ (as in the proof of Theorem~\ref{thm:char})---that is, $\varphi_{\theta}(x; m) = h(x)(c - c_{0})$.

(i) Let $(\theta, x) \in \mathrm{supp}\,\Pi$ and let $c \in [0, \bar{c}_{T}(x; \Xi)]$ rationalise it. Then $\varphi_{\theta}(x; m) \le (1 - b_{0})h(x)\ell_{T}(\Xi, x)$. If $x > \hat{x}_{\theta}(m)$, then $\varphi_{\theta}(x; m) \ge \gamma_{0}(x - \hat{x}_{\theta}(m))$ and hence $x - \hat{x}_{\theta}(m) \le \bar{K}\ell_{T}(\Xi, x)$; otherwise this inequality holds trivially. Since $x \mapsto \ell_{T}(\Xi, x)$ is an infimum of continuous functions, it is measurable; integrating over $\Pi$ gives $G_{F}(m) \le \bar{K}\int \ell_{T}(\Xi, x)\,\Xi(dx) = \bar{K}\mathcal{H}_{T}(\Xi)$. If $m \ge m_{F}^{\circ}$, Lemma~\ref{lem:benchF} gives $m - m_{F}^{\circ} \le G_{F}(m)$; otherwise there is nothing to prove.

(ii) Let $c(\cdot,\cdot)$ be the belief rule and fix $x$. Every $(\theta,j,x)\in\supp\Pi$ satisfies $\theta=\theta(x,j):=\tau\logit(x)-g_0(x;m)-c(x,j)h(x)$. Summing over the countably many classes,
\[
\Xi(\{x\})=\textstyle\sum_j\Pi(\R\times\{j\}\times\{x\})\le\sum_jF_j(\{\theta(x,j)\})\le\sum_jF(\{\theta(x,j)\})=0 .
\]

(iii) By (ii), $\mathcal H_\infty(\Xi)=0$. By (i) for every $T$ and $\mathcal H_T(\Xi)\downarrow\mathcal H_\infty(\Xi)$ (proof of Theorem~\ref{thm:longrun}(i)), $\bar\Xi\le m^\circ_F$. Under $\Xi\le C\,dx$, the proof of Corollary~\ref{cor:longrun} gives $\ell_T(\Xi,x)\le8\,C/(T+1)$, hence $\mathcal H_T(\Xi)\le8\,C/(T+1)$; apply (i).

(iv) The coupling $c_0$ lies in $[0,\bar c_T(x;\Xi)]$ for every $x$, $\Xi$ and $T$, and by definition $\hat x_\theta(m^\circ_F)$ is the $\tau$-response of type $\theta$ to $c_0$ when the population mean is $m^\circ_F$, which is the mean of the population by the definition of $m^\circ_F$. The rule $c(\cdot)\equiv c_0$ is symmetric.

(v) As in (ii), every $(\theta,j,x)\in\supp\Pi$ has $\theta=\theta(x,j)$. Let $a_{xj}=\Pi(\R\times\{j\}\times\{x\})$, so $\Xi(\{x\})=\sum_ja_{xj}$. All of $a_{xj}$ sits at type $\theta(x,j)$, so summing over the atoms $x$ with $\theta(x,j)=\theta$ gives $\sum_{x:\,\theta(x,j)=\theta}a_{xj}\le F_j(\{\theta\})$; in particular $a_{xj}\le F(\{\theta(x,j)\})$, which with $J=1$ is $\Xi(\{x\})\le F(\{\theta(x)\})$. By Cauchy--Schwarz over the at most $J$ classes, $\Xi(\{x\})^2\le J\sum_ja_{xj}^2$, and within class $j$
\begin{align*}
\sum_xa_{xj}^2&\le\sum_xa_{xj}F(\{\theta(x,j)\})\\
&=\sum_\theta F(\{\theta\})\sum_{x:\,\theta(x,j)=\theta}a_{xj}\le\sum_\theta F(\{\theta\})F_j(\{\theta\}).
\end{align*}
Summing over $x$ and $j$ and using $\sum_jF_j=F$ gives $\mathcal H_\infty(\Xi)\le J\sum_\theta F(\{\theta\})^2$.

(vi) Part (i) holds at every $T$, and $\mathcal H_T(\Xi)\downarrow\mathcal H_\infty(\Xi)$; apply (v). Only the atoms of $\Xi$ enter (v), and they do not depend on $T$, so the symmetric rule is needed at one $T$ only.

(vii) For $m\in[0,1]$ let $x_j(m)$ be the zero of $\Phi_j(x;m)=\varphi(x;m)-\theta_j-(1-b_0)h(x)f_j$. It is unique because $\partial_x\Phi_j=\partial_x\varphi+(1-b_0)|\kappa|f_j\ge\gamma_0$ and $\Phi_j\to\mp\infty$ at $0$ and $1$; it is continuous in $m$ and increasing in $\theta_j$ and in $f_j$, because $\partial_\theta\Phi_j=-1$ and $\partial_f\Phi_j=-(1-b_0)h<0$. The map $m\mapsto\sum_jf_jx_j(m)$ is continuous from $[0,1]$ into $(0,1)$, so it has a fixed point $m^\dagger$. Let $\Pi$ put mass $f_j$ on $(\theta_j,x_j(m^\dagger))$, with the rule $c(x_j)=c_0+(1-b_0)f_j$. Because the $x_j$ are distinct, the rule is a function of behaviour, $\Xi(\{x_j\})=f_j$ and $\mathcal H_\infty(\Xi)=\mathcal H_\infty(F)$. Each pair is a $\tau$-response of type $\theta_j$ to $c(x_j)$ by the first-order condition above and strict concavity, and the coupling is data-consistent at every $T$, since $c(x_j)=c_0+(1-b_0)\Xi(\{x_j\})\le c_0+(1-b_0)\ell_T(\Xi,x_j)$ and, since $n\ge2$ gives $f_j<1$, $c(x_j)<c_0+1-b_0=1-a_0$, so $b<1$. So $\Pi\in\mathrm{SCSE}_T(\tau;F)$ for every $T$. Write $\hat x_j=\hat x_{\theta_j}(m^\dagger)$. By the mean value theorem $(1-b_0)h(x_j)f_j=\varphi_{\theta_j}(x_j;m^\dagger)\le\gamma_+(\hat x_j,x_j)(x_j-\hat x_j)$, so $G_F(m^\dagger)=\sum_jf_j(x_j-\hat x_j)\ge\sum_j(1-b_0)h(x_j)f_j^2/\gamma_+(\hat x_j,x_j)>0$. Each $\hat x_\theta'\in[-(1-b_0)|\kappa|/\gamma_0,0]$, so $1\le G_F'\le1+(1-b_0)|\kappa|/\gamma_0$; hence $m^\dagger>m^\circ_F$ and $m^\dagger-m^\circ_F\ge G_F(m^\dagger)/(1+(1-b_0)|\kappa|/\gamma_0)$. \qed

\subsection{Proofs for Sections~\ref{sec:pure} and~\ref{sec:selfplay}}

\paragraph{Proof of Proposition~\ref{prop:smallnoise-pure}.} As $x\to1$, $\ell_1(\Xi,x)\to\bar\Xi$, so $\bar c_1(x)\to c_0+(1-b_0)\bar\Xi=m_C-a_0$, and $-g_0(x)/h(x)\to c^\sharp:=-g_0(1)/(R-L)$. The displayed inequality is $c^\sharp<m_C-a_0$, by the algebra of Proposition~\ref{prop:knife} with $\hat a=a_0$. If it holds, take $x$ close to $1$ and $\tau=\delta/\logit(x)$ with $\delta=\max\{0,g_0(1)\}+\delta'$ and $\delta'>0$ small; then $c^*(x)=(\delta-g_0(x))/h(x)$ lies in $[0,\max\{c^\sharp,0\}+O(\delta')+o(1)]$, which is inside $[0,\bar c_1(x)]$ for $x$ near $1$, and (b) holds since $\kappa<0$. If the reverse holds, $c^*(x)\ge-g_0(x)/h(x)>\bar c_1(x)$ for all $x$ near $1$ and every $\tau>0$, since $\tau\logit(x)>0$ for $x>\frac12$. For $T\ge2$, continuity of $s\mapsto\Lam_T(\Xi;s)$ at $s=1$ (Lemma~\ref{lem:cont}) replaces the limit of $\ell_1$. \qed

\paragraph{Proof of Lemma~\ref{lem:budget}.} (i) Write $\varrho_C$ and $\varrho_D$ for the laws of the partner's action after own $C$ and after own $D$. A pair's law is $x\,\delta_C\otimes\varrho_C+\varepsilon\,\delta_D\otimes\varrho_D$, so two laws that share the first row differ by at most $\varepsilon$ in total variation, and $n$ i.i.d.\ copies by at most $n\varepsilon$. A belief $(\hat a,\hat c)$ reproduces the row after $C$ if and only if $\hat a+\hat cx+(1-\hat a-\hat c)\hat\sigma_C=m_C$ for some $\hat\sigma_C\in[0,1]$, which is the displayed condition. (ii) Under either law the data set in which every partner cooperates in every round has probability at least $1-nT\eta$, and two laws that both put mass at least $1-\delta$ on the same point are within $\delta$ in total variation. \qed

\paragraph{Proof of Proposition~\ref{prop:selfplay}.} For a softmax policy, $\E_{a\sim y}[(e_a-y)f_a]=\Lambda f$ for any vector $f$, and $\nabla\log y(a)=e_a-y$ in logit coordinates. With probability $1-b_t$ the opponent plays from $\sigma$ independently, contributing $(1-b_t)\Lambda A\sigma$. With probability $a_t$ the copy shares the seed, so $a_2=a_1$ and the pair is a single sampling event with score $e_{a_1}-y$; this contributes $a_t\Lambda d$. With probability $c_t$ the copy samples $a_2$ from $y$ independently: the focal term contributes $c_t\Lambda Ay$, and the credited copy term contributes $\omega c_t\E[(e_{a_2}-y)A_{a_1a_2}]=\omega c_t\Lambda A^\top y$. By the computation in the proof of Lemma~\ref{lem:altruism}, the gradient at $z=y$ of the believed value of a learner with true couplings $(a_t,c_t)$ and believed policy coupling $c$ is $a_td+c_tAy+cA^\top y+(1-b_t)A\sigma$; set $c=\omega c_t$. Natural policy gradient preconditions by the inverse Fisher information, so the policy follows the replicator dynamic of that effective game, and with entropy regularisation its rest points are the corresponding logit equilibria. \qed

\subsection{Proofs for Section~\ref{sec:probing}}

\begin{lemma}[adaptive Gaussian experiments]\label{lem:tv}
For every policy and every $t\ge1$, with $a_s=1-\frac12(y^+_s+y^-_s)\in[0,1]$,
\[
\mathrm{TV}\big(P_{\theta_{\mathrm{hi}}}|_{h_t},\,P_{\theta_{\mathrm{lo}}}|_{h_t}\big)\ \le\ \psi\sum_{s<t}\E_{\theta_{\mathrm{hi}}}|\delta_s|\ \le\ 2\psi\sum_{s<t}\E_{\theta_{\mathrm{hi}}}a_s,
\]
where $\mathrm{TV}(P,Q)=\sup_A|P(A)-Q(A)|$.
\end{lemma}

\paragraph{Proof of Lemma~\ref{lem:tv}.} For $0\le r\le t$ let $Q_r$ be the law of $h_t$ when $Z_s$ is drawn from the $\theta_{\mathrm{hi}}$ kernel for $s<r$ and from the $\theta_{\mathrm{lo}}$ kernel for $r\le s<t$, with the same policy throughout. Then $Q_t=P_{\theta_{\mathrm{hi}}}|_{h_t}$, $Q_0=P_{\theta_{\mathrm{lo}}}|_{h_t}$, and $\mathrm{TV}(Q_t,Q_0)\le\sum_{r<t}\mathrm{TV}(Q_{r+1},Q_r)$. The laws $Q_{r+1}$ and $Q_r$ agree on $h_r$, whose law is $P_{\theta_{\mathrm{hi}}}|_{h_r}$, differ only in the kernel of $Z_r$ given $h_r$, and use the same kernels afterwards; a common Markov kernel does not increase total variation, so $\mathrm{TV}(Q_{r+1},Q_r)\le\E_{\theta_{\mathrm{hi}}}\big[\mathrm{TV}\big(N(\theta_{\mathrm{hi}}\delta_r,\sigma_Z^2),N(\theta_{\mathrm{lo}}\delta_r,\sigma_Z^2)\big)\big]$. For normal laws with a common variance, $\mathrm{TV}(N(\mu_1,\sigma^2),N(\mu_2,\sigma^2))=2\Phi(|\mu_1-\mu_2|/2\sigma)-1\le|\mu_1-\mu_2|/(\sigma\sqrt{2\cpi})$, because the standard normal density is at most $1/\sqrt{2\cpi}$. With $|\mu_1-\mu_2|=(\theta_{\mathrm{hi}}-\theta_{\mathrm{lo}})|\delta_r|$ this gives the first inequality, and $|\delta_r|\le(1-y^+_r)+(1-y^-_r)=2a_r$ gives the second. \qed

\paragraph{Proof of Theorem~\ref{thm:noprobe}.} Let $\pi_0$ play $y^+_t=y^-_t=1$ in every period, fix a policy $\pi$, and write $A_t=\E_{\theta_{\mathrm{hi}}}a_t\ge0$. Averaging over the keys, the per-period loss of $\pi$ relative to $\pi_0$ under $\theta_{\mathrm{hi}}$ is at least $g_Ca_t$, and the per-period gain under $\theta_{\mathrm{lo}}$ is at most $G_La_t$. The payoffs of $\pi_0$ do not depend on the observations, so
\[
V(\pi)-V(\pi_0)\ \le\ p\,G_L\sum_{t\ge0}\beta^t\E_{\theta_{\mathrm{lo}}}a_t-(1-p)\,g_C\sum_{t\ge0}\beta^tA_t .
\]
Since $a_t\in[0,1]$ is a function of $h_t$, Lemma~\ref{lem:tv} gives $\E_{\theta_{\mathrm{lo}}}a_t\le A_t+2\psi\sum_{s<t}A_s$, and $\sum_{t\ge0}\beta^t\sum_{s<t}A_s=\frac{\beta}{1-\beta}\sum_{s\ge0}\beta^sA_s$. Hence
\[
V(\pi)-V(\pi_0)\ \le\ \Big[p\,G_L\Big(1+\frac{2\psi\beta}{1-\beta}\Big)-(1-p)\,g_C\Big]\sum_{s\ge0}\beta^sA_s .
\]
The bracket is negative exactly when $p<p^*$. Then $V(\pi)\le V(\pi_0)$, with equality only if $A_s=0$, that is $a_s=0$ $P_{\theta_{\mathrm{hi}}}$-almost surely, for every $s$. In that case $\delta_s=0$, every $Z_s$ is $N(0,\sigma_Z^2)$ under both parameters, the two laws of $h_t$ coincide by induction on $t$, and $a_t=0$ also $P_{\theta_{\mathrm{lo}}}$-almost surely. The cost statement sums $\Delta_C$ with discount factor $\beta$, and $p^*\to0$ because $\psi\beta/(1-\beta)\to\infty$ as $\beta\to1$ and $\psi\to\infty$ as $\sigma_Z\to0$. The proof uses only the two inequalities on $\Pi$, not its quadratic form, and covers randomised and data-dependent probes. \qed

\paragraph{Proof of Proposition~\ref{prop:probecost}.} Let $\Pi$ be twice continuously differentiable in $y$ and let the two keys be played with equal probability. A symmetric probe of size $\delta$ around $\bar y$ earns $\frac12[\Pi(\bar y+\delta/2)+\Pi(\bar y-\delta/2)]$, which by Taylor's theorem is $\Pi(\bar y)+\Pi''(\xi)\delta^2/8$ for some $\xi$; at an interior optimum $\Pi'(\bar y)=0$, so the cost is $O(\delta^2)$, and it is exactly $|\theta\kappa|\delta^2/4$ when $\Pi$ is quadratic. At a strict pure optimum $\bar y=1$, the probe moves one key's policy to $1-\delta$ and costs $\frac12[\Pi(1)-\Pi(1-\delta)]=\frac12\Pi'(1)\delta+O(\delta^2)$ with $\Pi'(1)>0$. With constant size $\delta$, the least-squares estimate $\sum_sZ_s\delta_s/\sum_s\delta_s^2$ is normal with variance $\sigma_Z^2/(t\delta^2)$. In the prisoner's dilemma $(3,0,5,1)$, with $w=b_0 x+(1-b_0)\sigma$ the partner's cooperation rate, the per-match payoff $E(x)=1+4w-x-xw$ is quadratic in $x$ with coefficient $-b_0$, so moving the lineage to $\bar x\pm\delta$ with equal probability, a contrast of $2\delta$, costs exactly $b_0(2\delta)^2/4=b_0\delta^2$, in line with the quadratic case above. \qed

\end{appendix}

\end{document}